\documentclass[11pt]{article}

\usepackage[final]{acl}

\usepackage{times}
\usepackage{latexsym}
\usepackage{amsmath}
\usepackage[T1]{fontenc}

\usepackage[utf8]{inputenc}

\usepackage{microtype}

\usepackage{inconsolata}

\usepackage{graphicx}

\title{
When ``We'' talk about ``Them'':
\\ 
Linguistic framing of social groups 
on Twitter
}

\author{
  \textbf{Tabia Tanzin Prama\textsuperscript{1,2,3,6}},
  \textbf{Julia Witte Zimmerman\textsuperscript{1,2,4}},
  \textbf{Michael V. Arnold\textsuperscript{1,2}},
\\
  \textbf{Christopher M. Danforth\textsuperscript{1,2,3,5}},
  \textbf{Peter Sheridan Dodds\textsuperscript{1,2,3,6,7,8}}
\\
\\
  \textsuperscript{1}Computational Story Lab,
  \textsuperscript{2}Vermont Complex Systems Institute,
\\
  \textsuperscript{3}Vermont Advanced Computing Center,
  \textsuperscript{4}Computational Ethics Lab,
\\
  \textsuperscript{5}Department of Mathematics and Statistics,
  \textsuperscript{6}Department of Computer Science,
\\
  University of Vermont, Burlington, VT 05405, USA
\\
  \textsuperscript{7}Santa Fe Institute,
  Santa Fe, NM 87501, USA,
\\
  \textsuperscript{8}Complexity Science Hub,
  Vienna, Austria
\\
\\
  \small{
    \textbf{Correspondence:}
    \href{mailto:tprama@uvm.edu}{tprama@uvm.edu}
  }
}

\begin{document}
\maketitle

\begin{abstract}
Language about social groups reflects broader
social and political narratives. We examine
the linguistic framing of eight social groups---
Muslims, Liberals, Conservatives, Immigrants,
Jews, LGBTQ+ individuals, Black Americans,
and Refugees---on Twitter (X) from 2012 to 2022.
Combining LLM-assisted annotation, temporal
modeling, 
semantic projections, and
thematic clustering, we investigate linguistic
variation across identities and over time.
We find nonlinear, event-associated patterns
of group-referencing posts, with
discriminatory framing more prevalent than
supportive or neutral framing. All eight
group-referencing corpora exhibit lower lexical
happiness than general Twitter posts,
with conflict-, discrimination-, and
violence-related vocabulary contributing to
these differences. Natural language processing
reveals substantial lexical diversity across
groups, including distinct political, religious,
racial, and migration-related associations.
Ousiometric analyses reveal shifts toward
greater Power, Danger, and Aggression in
political posts around 2015--2016, with
four significant Liberal--Conservative
differences. Baseline semantic projections
associate Conservatives with Power,
Liberals with Danger, Muslims with Goodness,
and Refugees, Immigrants, and Black Americans
with Weakness. Thematic analysis reveals
strong group--topic associations
(Cram\'er's $V=0.599$) and significant
differences in lexical happiness across
themes after controlling for group and year.
Together, these findings describe how
negativity, linguistic associations, and
thematic framing differ across social
identities in online discourse.
\end{abstract}

\section{Introduction}
\label{sec:papertag.introduction}

\textit{Why does it matter how we think about the groups that people belong to?}
Globalization has increasingly exposed people to diversity~\cite{May2017GlobalIA,Crisp2012AdaptingTA,Craig2018ThePA}, in part through greater digital interconnectedness. As a result, how individuals perceive and interact with different social groups becomes ever more relevant. However, well-established and pervasive psychological biases manifest on the basis of group membership and perceived similarity~\cite{Caporael1997TheEO,Byrne1961InterpersonalAA,Tajfel1979AnIT}. Such biases can undermine trust and social cohesion~\cite{Putnam2007EPU}.

Moreover, unequal treatment across social groups contributes to persistent disparities in outcomes~\cite{Devine1989StereotypesAP,Bernhard2006GroupAA} across various sectors~\cite{Bertrand2003AreEA,TamayoSarver2003RacialAE,Latner2007AssessmentOO}. Although these disparities manifest at the group level, they are often rooted in everyday behaviors toward individual group members~\cite{Bernhard2006GroupAA}. According to \citet{simmel2016stranger}, people encounter others partly through socially shared categories rather than purely as individuals.\footnote{``... [S]trangers are not conceived of as individuals, but rather as a particular instance of the Other.''} Such categorization shapes how individuals interpret unfamiliar others, establish expectations, and negotiate social boundaries.

For social categories to function in everyday interaction, people need shared ways of recognizing and interpreting them. Specifically, to coordinate life between and among strangers, often members of different groups, people develop shared sets of norms, or interaction orders~\citep{goffman1983interaction}. These interaction orders are expressed, encoded, and understood partly through linguistic associations---or multi-level indices---informed by beliefs, attitudes, and judgments that people draw upon when encountering words associated with particular groups~\citep{Agha2003sociallife,eckert2008variation,silverstein2003indexical,Peirce1931}. Such linguistic associations can shift over time as social identities become entangled with political events, cultural narratives, and changing social relationships. Variation in these socioindices can be observed through patterns of word frequency and co-occurrence. Treating linguistic data as traces of the social meanings attached to groups thus offers a way to connect natural language processing (NLP) with social science theories of indexicality, group identity, interaction orders, and \textit{us-versus-them} bias, providing a limited but informative quantitative window into the social construction of meaning.

The mechanisms influencing people's behavior toward members
of different social groups have been studied through multiple
theoretical frameworks~\cite{Dovidio2010TheSH,Fehr1998ATO,
Greenwald1995ImplicitSC}. Yet understanding how the linguistic
representations of these groups evolve, particularly during
periods of political polarization and social conflict,
remains an important challenge~\cite{Hamilton2016Diachronic, garg2018word, hebbelstrup2023event}.
Online discourse provides an opportunity to examine these
changing representations at scale~\cite{yardi2010dynamic, bestvater2023sentiment}, while also raising questions about how
linguistic patterns should be interpreted. A rise in discussion
about a particular group does not necessarily imply increased
hostility, nor does negative affective language necessarily
indicate discrimination toward that group~\cite{bestvater2023sentiment}.
Likewise, different social identities may be associated with
distinct combinations of affective and semantic meanings
that cannot be adequately captured by a single measure
of negativity~\cite{Caliskan2017Semantics,
garg2018word}. Therefore, describing linguistic patterns that could theoretically or practically be tied to actions, beliefs, policies, media representation, or other social artifacts and behaviours, remains a useful pursuit.

In this study, we investigate the linguistic
framing of eight social groups---Muslims,
Liberals, Conservatives, Immigrants, Jews,
LGBTQ+ individuals, Black Americans, and
Refugees---in Twitter (X) discourse from
2012 to 2022. These groups are recurrent
subjects of political and social debate,
providing a comparative perspective on
how social identities are discussed across
different contexts
~\citep{Inglehart2016TrumpBA,Mudde2004ThePZ}.
Drawing on social identity research and
computational approaches to affect, lexical
variation, and semantic meaning
~\citep{Dodds2011TemporalPO,Dodds2021OusiometricsAT}, 
we address four interrelated research questions:

\noindent RQ1: How do the prevalence
and evaluative framing of discourse referencing
these social groups change over time?

\noindent RQ2: How do the affective
and multidimensional linguistic characteristics
of discourse about these groups differ across
identities and evolve over time?

\noindent RQ3: How do lexical choices
and semantic associations distinguish the
linguistic representations of these
social groups?

\noindent RQ4: How do thematic contexts
vary across these social groups, and how are these
contexts associated with expressed lexical happiness?

Although these RQs are contextualized by the time period, specific groups we focused on, our methodology for finding posts about those groups and for analyzing the properties of those posts, and the specific platform the posts occur within, and therefore our results do not generalize, we think the comparison across groups can nevertheless be useful for inductive hypothesis generation beyond this work's context.

Our findings reveal nonlinear, event-associated
patterns of social-group discourse, with
discriminatory framing prevalent in the
analyzed corpus and lower lexical happiness
than general Twitter discourse. Word shifts
and allotaxonometry reveal distinct lexical
associations across identities, while
ousiometrics and semantic projections
characterize differences in evaluative
and semantic framing. Thematic analysis
further identifies strong group-specific
topic associations and differences in
lexical happiness across contexts.
Together, these findings highlight how
negativity and linguistic framing can vary
across social identities on Twitter.

\section{Related Work}
\label{sec:relatedworks}

\textbf{Social Identity and Intergroup Discourse on Social Media.}
Social identity theory establishes that group membership and perceived similarity influence social categorization, evaluation, and intergroup behavior~\cite{Tajfel1979AnIT,Devine1989StereotypesAP,Dovidio2010TheSH}. Sociolinguistic theories of indexicality explain how linguistic expressions acquire social meanings through associations with identities, attitudes, and interactional contexts~\cite{Agha2003sociallife,eckert2008variation,silverstein2003indexical}. Computational sociolinguistics extends these perspectives to large-scale textual data, examining relationships between language, identity, and social interaction~\cite{nguyen2016computational}. Social media provides a setting where group identities are continually invoked and contested through public communication.

Prior research has examined intergroup dynamics in online political discourse. \citet{yardi2010dynamic} investigated how interactions between opposing political groups on Twitter reinforce polarization, while \citet{barbera2015tweeting} demonstrated that ideological segregation varies across issues and events. Moral-emotional language facilitates diffusion within ideological networks~\cite{Brady2017EmotionST}, and expressions of out-group animosity are associated with increased engagement~\cite{Rathje2021OutgroupAD}. These dynamics also respond to offline developments: \citet{hebbelstrup2023event} documented event-driven fluctuations in political hostility. Such findings align with research on populism, which characterizes political discourse through antagonistic distinctions between in-groups and out-groups~\cite{Mudde2004ThePZ,Aslanidis2016IsPA}.

Identity-based discourse extends beyond partisan divisions. Studies of racism and hate speech highlight how online hostility intersects with race, religion, gender, and migration status within broader sociopolitical contexts~\cite{matamoros2021racism}. \citet{elsherief2018hate} identified linguistic differences between attacks on individuals and generalized hostility toward social categories, while \citet{ribeiro2018characterizing} examined the linguistic and network characteristics of hateful users. Research on multilingual hate speech has also considered attacks based on gender and immigration status~\cite{basile2019semeval}. These studies suggest that online intergroup discourse encompasses multiple identities whose representations cannot be understood exclusively through political polarization.

\textbf{Sentiment, Stance, and Group-Directed Negativity.}
Sentiment analysis has been widely employed to characterize evaluative language, from supervised classification~\cite{pang2002thumbs} to lexicon-based social media approaches~\cite{hutto2014vader}. However, overall sentiment does not necessarily capture an author's position toward a particular group. Research on stance detection distinguishes linguistic polarity from attitudes toward specific targets~\cite{mohammad2016semeval,sobhani2016detecting,bestvater2023sentiment}. Negative language may express hostility, condemn discrimination, or describe adverse events without endorsing a negative evaluation of the referenced identity.

Related challenges arise in distinguishing hate speech from other negative or offensive expressions. Early studies developed Twitter datasets for identifying racist and sexist language~\cite{talat2016hateful}, while \citet{davidson2017automated} emphasized separating hate speech from offensive language. Subsequent research examined ambiguities in abusive-language categories and the value of fine-grained distinctions between forms and targets of hostility~\cite{founta2018large,vidgen2021learning}. Annotation procedures can also reproduce social biases: \citet{sap2019risk} documented racial disparities in offensive-language identification, and \citet{dixon2018measuring} investigated toxicity-classifier biases associated with demographic terms. These findings caution against interpreting automated labels as direct measures of discriminatory attitudes.

Beyond categorical classification, lexical approaches provide continuous measures of affective language. Hedonometrics characterizes temporal fluctuations in happiness-related vocabulary~\cite{Dodds2011TemporalPO}, while broader analyses identify a positivity bias in human language~\cite{dodds2015positivity}. Ousiometrics extends this perspective by representing lexical meaning through Goodness, Aggression, Structure, Power, and Danger~\cite{Dodds2021OusiometricsAT}. These approaches show that discourse with similar overall sentiment may differ in its underlying affective and evaluative characteristics.

\textbf{Lexical Variation, Social Meaning, and Semantic Representations.}
Aggregate affective measures can conceal differences in the vocabulary used to describe social identities. Word-shift analyses identify lexical contributions to differences between corpora~\cite{Gallagher2021}. Such approaches are relevant to computational sociolinguistics, where lexical choice and co-occurrence patterns can reflect social meanings beyond sentiment polarity~\cite{nguyen2016computational,Agha2003sociallife,eckert2008variation}.

Distributional semantic representations provide another approach to studying social associations in language. \citet{Caliskan2017Semantics} demonstrated that word embeddings encode associations resembling human social biases, while \citet{garg2018word} used historical embeddings to examine changing gender and ethnic stereotypes. Similarly, \citet{Hamilton2016Diachronic} demonstrated that distributional representations can capture semantic change over time. \citet{kozlowski2019geometry} further examined how embedding-space directions can represent cultural dimensions. These studies establish the potential of distributional methods to characterize associations between social identities and additional semantic and social concepts.

However, the reliability of embedding-based associations remains an important concern. \citet{antoniak2018evaluating} demonstrated that word-similarity estimates can vary across corpus samples, emphasizing the importance of embedding stability. Semantic associations also depend on corpus composition, identity-term selection, and the construction of reference axes~\cite{Caliskan2017Semantics,garg2018word,kozlowski2019geometry}. These considerations are particularly relevant when comparing groups, where apparent differences may reflect modeling decisions rather than consistent linguistic patterns.

Taken together, prior research connects social identity, online negativity, and linguistic meaning, but these dimensions are often examined separately. A comparative longitudinal perspective can distinguish changes in how frequently groups are referenced, how they are evaluated, and which lexical and semantic associations characterize their representation over time.

\section{Description of Data Sets}
\label{sec:papertag.data}

\textbf{Data Source.} Twitter (renamed X in July 2023~\cite{TwitterRenameX2023}) is a social media platform, launched in 2006, on which users publish short public messages~\cite{kwak2010twitter}. These messages, called \textit{tweets}, were originally limited to 140 characters (280 from 2017~\cite{Rosen2017MoreCharacters}) and may include links, images, and mentions of other users. Users can follow one another, so a tweet appears in the feeds of its author's followers. A \textit{retweet} is a platform-specific mechanism by which a user re-shares another user's tweet with their own followers, with the original author credited; a retweet may be posted verbatim or with added commentary~\cite{boyd2010tweet}. We include both tweets and retweets as our units of analysis because tweets capture how users originate language about social groups, while retweets capture which of that language is amplified and circulated beyond its original audience.

\textbf{Data Collection.}
To investigate how social identities are linguistically represented in online discourse, we collected tweets and retweets referencing eight social groups---Muslims, Liberals, Conservatives, Immigrants, Jews, LGBTQ+ individuals, Black Americans, and Refugees---between January 2012 and December 2022. These groups were selected because of their prominence in political and social debates, particularly those involving intergroup conflict, identity, and populist rhetoric~\cite{Inglehart2016TrumpBA,Mudde2004ThePZ}. Their inclusion enables a comparative examination of how references to different political, religious, racial, and other social identities vary over time. Our analysis focuses on the linguistic framing of these groups rather than directly inferring the attitudes or beliefs of individual users.

We obtained the data from DataMountain, a large-scale archive of Twitter messages maintained by the Computational Story Lab~\cite{Alshaabi2020StorywranglerAM}. The underlying archive contains a random 10\% sample of all public tweets, more than 100 billion messages collected between 2008 and 2023. We retrieved candidate posts using predefined group-specific keywords and expressions, followed by an LLM-based filtering process to identify references relevant to the eight identities. A separate sample of general Twitter discourse from the same observation period served as a reference corpus for examining lexical differences. This platform provides a longitudinal record of public communication in which political events, social identities, and competing narratives are frequently discussed~\cite{Dodds2011TemporalPO,Prama2025PoliticalBO}. The subsequent filtering and annotation procedures are described below.

\begin{figure}
    \centering
    \includegraphics[width=0.9\linewidth]{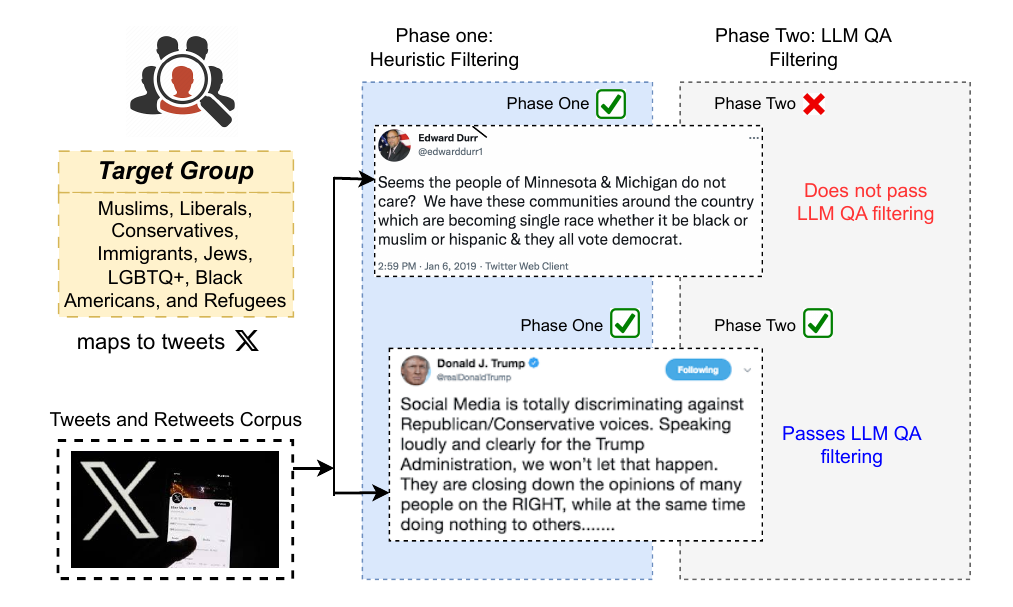}
    \caption{Examples of two tweets from our dataset analyzed as candidates linked to the target group $⟨ CONSERVATIVES ⟩$. In Phase 1, matched keywords are underlined from $K_{group}$ = {Muslims, Liberals, Conservatives, Immigrants, Jews, LGBTQ+, Black Americans, Refugees}. LLM Quality Assurance prompt: ``Does the tweet target any of the target groups?''}
    \label{fig:annotation}
\end{figure}

\textbf{Data Annotation.} To identify and characterize discourse referencing the eight social groups, we employed a two-stage pipeline combining heuristic keyword retrieval with LLM-based classification (Figure~\ref{fig:annotation}). The first stage prioritized the retrieval of potentially relevant tweets, while the second stage refined group identification and assigned evaluative labels.


\textbf{Phase 1: Heuristic Filtering.}
We identified candidate tweets using predefined keywords and expressions associated with each target group, including political, religious, racial, and other social identity terms. Tweets were retained if they fell within the study period and matched at least one group-specific expression. This stage prioritized broad candidate retrieval, allowing potentially irrelevant posts to pass through for subsequent validation. The complete keyword list is provided in Appendix\ref{appendix:keywords}.

\textbf{Phase 2: LLM-Based Filtering and Annotation.} We used Llama-3.1-8B-Instant to determine whether each candidate tweet referred to one of the eight target groups. The model assigned a label from \textit{Immigrants, Refugees, Muslims, Jews, Liberals, LGBTQ+, Black Americans, Conservatives}, or \textit{None}. Tweets classified as \textit{None} were excluded from further analysis. Retained tweets were subsequently classified into three comment types: \textit{Discriminatory}, \textit{Supportive}, and \textit{Neutral}, based on the evaluative language directed toward the referenced group. The annotation prompts and category definitions are provided in Appendix~\ref{appendix:LanguageType}.

 

\textbf{Annotation Reliability.} To evaluate annotation reliability, we randomly selected 200 tweets for independent annotation by two human annotators, who assigned target-group and comment-type labels following the same annotation guidelines. Inter-annotator agreement was substantial (Cohen's $\kappa=0.74$). Disagreements were subsequently resolved through discussion to establish a consensus-based gold-standard dataset. Using these adjudicated labels, we evaluated five open-weight language models: Llama-3.1-8B-Instant~\cite{grattafiori2024llama}, Qwen2.5-7B-Instruct~\cite{hui2024qwen2}, Gemma-3-12B-IT~\cite{team2025gemma}, Mistral-7B-Instruct-v0.3~\cite{jiang2023mistral7b}, and DeepSeek-R1-Distill-Qwen-7B~\cite{guo2025deepseek}. Model predictions were compared against the gold-standard annotations for both target-group identification and comment-type classification. Among the evaluated models, Llama-3.1-8B-Instant achieved the highest F1 score and was therefore selected for annotating the full dataset. Detailed model-wise evaluation results are reported in Table~\ref{tab:llm_annotation_evaluation}.

\begin{table}[t]
\centering
\small
\setlength{\tabcolsep}{8pt}
\begin{tabular}{lcc}
\hline
\textbf{Model}
& \textbf{Target Group }
& \textbf{Comment Type} \\
\hline

Llama-3.1
& \textbf{0.62}
& \textbf{0.77} \\

Qwen2.5
& 0.60
&  0.71\\

Gemma-3
& 0.53
& 0.70 \\

Mistral-7B
& 0.51 
& 0.66\\

DeepSeek-R1
& 0.56
& 0.65\\

\hline
\end{tabular}
\caption{Weighted F1 scores for five open-weight models against consensus labels from two annotators (200 tweets). Bold formatting indicates the best score per dimension.}
\label{tab:llm_annotation_evaluation}
\end{table}

\section{Findings}

\textbf{RQ1: Temporal Patterns and Prevalence of Social-Group Discourse}
\label{sec:rq1}

\begin{figure*}[t]
    \centering
    \includegraphics[width=0.98\linewidth]
    {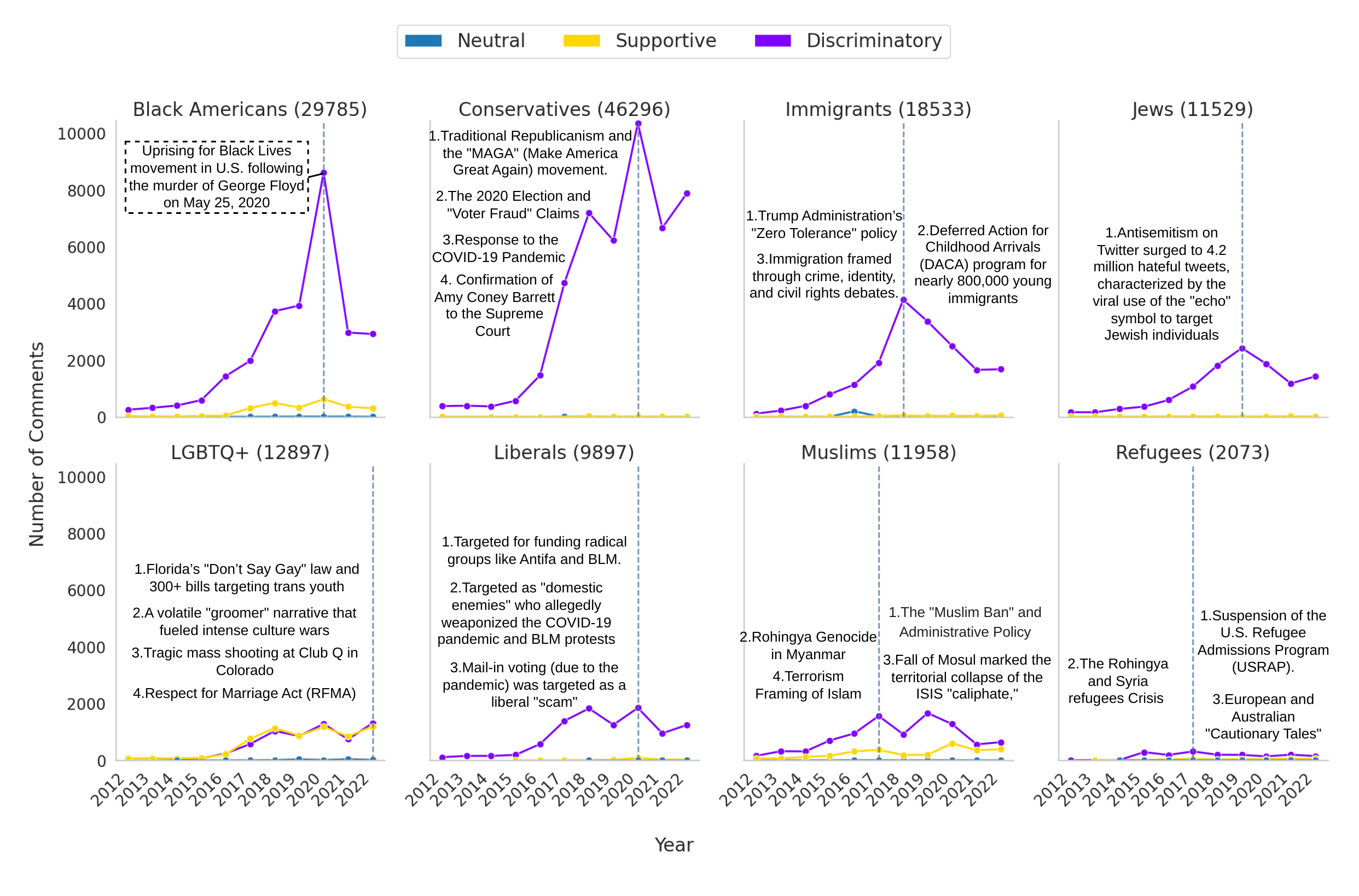}
    \caption{\textbf{Temporal patterns of social-group-referencing discourse (2012--2022).}
    Yearly counts of tweets classified as Discriminatory,
    Supportive, or Neutral across eight social groups.
    Panel titles indicate the total number of annotated
    observations for each group. Representative tweets
    and event annotations contextualize selected peaks.
    Counts are not adjusted for changes in overall
    sampled Twitter activity.}
    \label{fig:time_series}
\end{figure*}

\textbf{Temporal Patterns in Social-Group Discourse} Figure~\ref{fig:time_series} shows substantial
temporal variation in the volume and evaluative composition
of tweets referencing the eight social groups. Across the
retrieved corpus, tweets classified as Discriminatory
consistently outnumber Supportive and Neutral observations,
although their relative prevalence and temporal trajectories
vary across identities. Group-referencing activity is
comparatively limited during 2012--2015, followed by
pronounced increases and episodic peaks in subsequent years.
These patterns coincide with periods of heightened political
and social attention globally, consistent with research showing that
negative and moral-emotional content can receive greater
engagement and diffusion in online environments
\cite{Dodds2014HumanLR,Brady2017EmotionST,
Rathje2021OutgroupAD,Schne2021NegativitySM,
Berger2012WhatMO,Li2020EffectOA}.

Among the eight identities, Conservative-referencing posts account for
the largest number of annotated observations
($n=46,296$), with prominent peaks around the 2020
U.S.\ presidential election, MAGA-related political
narratives, and COVID-19 controversies. Liberal-referencing posts ($n=9,897$) similarly exhibit increased
activity during periods of intensified partisan
conflict. These patterns are consistent with previous
research on political polarization and antagonistic
engagement in online communication
\cite{Grover2019PolarizationAA,Badaan2023IdeologicalAI}.

As expected, temporal peaks also differ across nonpartisan identities.
Black American-referencing posts ($n=29,785$)
exhibits a pronounced increase in 2020, coinciding
with the murder of George Floyd and subsequent
Black Lives Matter protests
\cite{anderson2020blm,Larson2023TemporalAS}.
Immigrant-referencing posts ($n=18,533$) shows
elevated activity during immigration-policy debates,
including Deferred Action for Childhood Arrivals
(DACA) and the ``Zero Tolerance'' policy
\cite{Nguyen2025ADO}.
Jewish-referencing posts ($n=11,529$) includes
periods marked by antisemitic rhetoric and harassment
references~\cite{tishby2024socialmediaantisemitism},
while LGBTQ+-referencing posts ($n=12,897$)
increases during later policy controversies
surrounding LGBTQ+ rights
\cite{FISHER2024108194}.
Muslim-referencing posts ($n=11,958$) exhibits
peaks associated with immigration restrictions,
security-related narratives, and Islamophobia
\cite{Salami2025IslamophobiaEP}.
Refugee-referencing posts ($n=2,073$) has
the smallest observed volume, with peaks
corresponding to humanitarian crises
and asylum-related political debates
\cite{Aldamen2023XenophobiaAH}. Overall, the descriptive patterns indicate that
social-group discourse follows heterogeneous
and event-associated trajectories rather than
uniform growth across identities.
Additional changes in the relative composition
of annotated comment types are presented
in Appendix~\ref{sec:odd_ratio},
Figure~\ref{fig:odd_Ratio_time_Series}.

\textbf{Modeling Changes in Group-Reference Prevalence}
\noindent\textbf{Methodology.}
Raw group-reference counts may be influenced by
changes in overall sampled Twitter activity.
To account for this variation, we modeled
monthly counts of tweets referencing each
social group using negative binomial regression.
For group $g$ and month $t$, we assumed

\begin{equation}
Y_{g,t}\sim\operatorname{NB}(\mu_{g,t},\theta),
\end{equation}

with the log-link specification

\begin{equation}
\log(\mu_{g,t})=
\log(N_t)+\alpha_g+f_g(t)+\gamma_{m(t)},
\label{eq:rq1_nb}
\end{equation}

where $Y_{g,t}$ denotes the observed
group-reference count, $N_t$ represents
the total eligible sampled Twitter volume
in month $t$, $\alpha_g$ is the group-specific
intercept, $f_g(t)$ is a group-specific
cubic spline function of time, and
$\gamma_{m(t)}$ captures calendar-month
effects. The term $\log(N_t)$ serves
as an offset, allowing changes in
group-reference prevalence to be
estimated relative to the overall
sampled activity.

The model included 1,056 group-month
observations, corresponding to eight
groups across 132 months between January
2012 and December 2022. We used cubic
splines with five degrees of freedom
to accommodate nonlinear trajectories
and compared model fit against a
linear-time specification.

To quantify temporal changes, we estimated
incidence rate ratios (IRRs) for June 2019
relative to June 2015 and June 2022
relative to June 2019. These comparisons
use the same calendar month to hold
seasonal effects constant. We calculated
95\% confidence intervals and adjusted
$p$-values across the 16 planned
comparisons using the Benjamini--Hochberg
false-discovery-rate procedure.

\noindent\textbf{Results.}
The nonlinear model substantially outperformed the linear-time specification (AIC $\approx 9{,}753$ versus $10{,}943$), indicating that group-reference prevalence followed nonlinear temporal trajectories (Appendix Figure~\ref{fig:normalized_prevalence_spline}).

As shown in Table~\ref{tab:rq1_nb_results}, all eight groups exhibited significant increases in normalized prevalence between June 2015 and June 2019, but the magnitude varied considerably. Posts referencing Conservatives and LGBTQ+ individuals experienced the largest relative increases, followed by those referencing Black Americans, indicating that the expansion in group-referencing posts extended beyond partisan identities. In contrast, references to Muslims and Refugees grew more modestly, with Refugees exhibiting the smallest increase. These differences suggest that the prominence of social identities on Twitter varied across groups.

Between June 2019 and June 2022, this pattern largely reversed, with significant declines in prevalence for seven of the eight groups. Notably, posts referencing Black Americans and Immigrants experienced the steepest proportional reductions, whereas LGBTQ+-referencing posts declined less sharply despite their substantial earlier increase. Refugee-referencing posts remained the only group without a statistically detectable change, distinguishing their trajectory from the others. Thus, the earlier expansion in group-related posts did not translate into sustained increases in prevalence, and the magnitude of the subsequent decline differed across identities.

To examine temporal robustness, we additionally fitted a negative binomial model for Conservative-referencing tweets using heteroskedasticity- and autocorrelation-consistent (HAC) standard errors with a 12-month lag. Both the earlier increase (IRR $=18.10$, 95\% CI $[10.64,30.78]$) and subsequent decrease (IRR $=0.61$, 95\% CI $[0.41,0.90]$) remained statistically significant. Although the confidence intervals widened, the direction and magnitude of the estimates were consistent with the primary model. This sensitivity analysis supports the Conservative-specific findings; equivalent autocorrelation-robust inference has not yet been established for the remaining groups.

\begin{table*}[h!]
\centering
\small
\setlength{\tabcolsep}{6pt}
\begin{tabular}{lcccc}
\hline
\textbf{Target group}
& \multicolumn{2}{c}
{\textbf{June 2019 vs. June 2015}}
& \multicolumn{2}{c}
{\textbf{June 2022 vs. June 2019}} \\
\cline{2-5}
& \textbf{IRR (95\% CI)}
& \textbf{FDR $p$}
& \textbf{IRR (95\% CI)}
& \textbf{FDR $p$} \\
\hline

Black Americans
& 10.60 [8.36, 13.42]
& $<.001$
& 0.47 [0.37, 0.60]
& $<.001$ \\

Conservatives
& 18.36 [14.28, 23.61]
& $<.001$
& 0.60 [0.47, 0.77]
& $<.001$ \\

Immigrants
& 5.58 [4.43, 7.03]
& $<.001$
& 0.47 [0.37, 0.60]
& $<.001$ \\

Jews
& 7.94 [6.28, 10.05]
& $<.001$
& 0.50 [0.39, 0.64]
& $<.001$ \\

LGBTQ+
& 16.56 [12.74, 21.53]
& $<.001$
& 0.72 [0.56, 0.93]
& $.013$ \\

Liberals
& 8.90 [6.85, 11.57]
& $<.001$
& 0.49 [0.38, 0.64]
& $<.001$ \\

Muslims
& 2.51 [1.99, 3.18]
& $<.001$
& 0.49 [0.38, 0.63]
& $<.001$ \\

Refugees
& 1.31 [1.01, 1.71]
& $.045$
& 1.01 [0.76, 1.35]
& $.921$ \\

\hline
\end{tabular}

\caption{Model-estimated changes in social-group reference prevalence between June 2015, 2019, and 2022. Incidence rate ratios (IRRs) are derived from negative binomial regression with group-specific cubic splines, adjusted for sampled Twitter volume and seasonality. Results include 95\% confidence intervals and FDR-adjusted $p$-values.}

\label{tab:rq1_nb_results}
\end{table*}

\section*{RQ2: Affective and Semantic Framing of Social Groups}
\label{sec:rq2}

\subsection*{Temporal Dynamics of Lexical Happiness}

\noindent\textbf{Methodology.}
We employed the hedonometer~\cite{Dodds2011TemporalPO}
to quantify the affective tone of tweets referencing
each social group. The labMT lexicon assigns happiness
scores to English words on a scale from 1 (least happy)
to 9 (most happy). We tokenized tweets, matched words
to the lexicon, and calculated corpus-level happiness
as the frequency-weighted mean of matched word scores,
excluding neutral words with scores between 4 and 6.
Tweets without eligible matches were excluded.
For temporal analysis, we pooled tweets into
two-month windows and computed happiness scores
for each group and window.

To evaluate longer-term changes, we compared
average two-month happiness scores across
three periods: 2012--2015, 2016--2019, and
2020--2022. Period differences were estimated
using regression with heteroskedasticity- and
autocorrelation-consistent (HAC) standard errors.
We applied the Benjamini--Hochberg procedure
to control the false discovery rate across
16 planned comparisons.

We further investigated whether changes in
lexical happiness reflected shifts in sentiment
composition or vocabulary within sentiment classes.
Using negative, positive, and neutral sentiment
categories, we performed a symmetric decomposition
of period-level happiness, weighting each category
by its contribution of labMT-matched tokens.
Uncertainty was estimated using a moving-block
bootstrap with FDR correction.

\begin{figure}
    \centering
    \includegraphics[width=\linewidth]{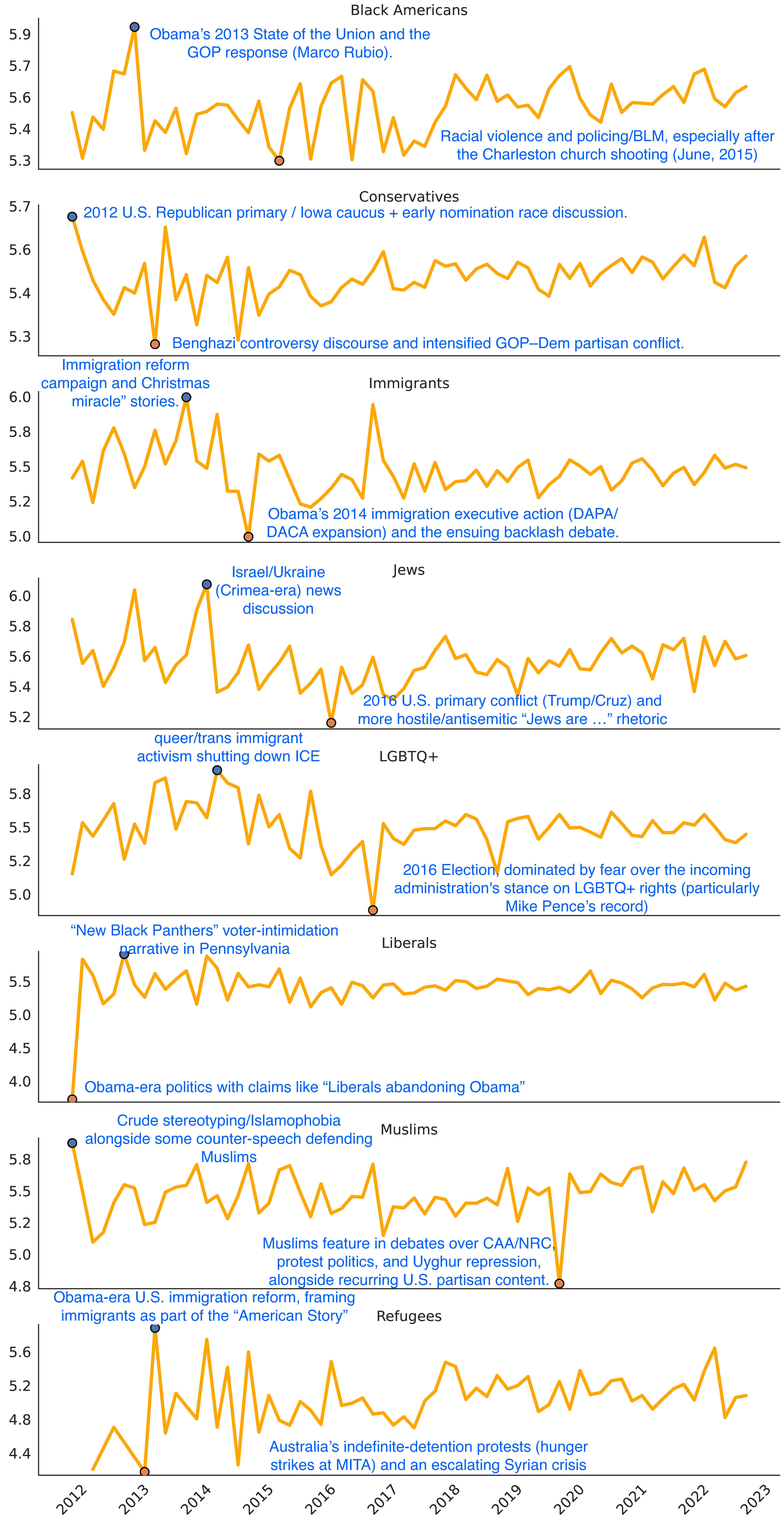}
    \caption{Happiness time series for tweets targeting Black Americans, Conservatives, Immigrants, Jews, LGBTQ+, Liberals, Muslims, and Refugees (2012--2022). Each timeseries shows $h_{\text{avg}}$ computed on the merged corpus of all tweets within each two-month window; annotations mark the highest- and lowest-happiness windows with representative tweet text to contextualize event-driven shifts.}
    \label{fig:happiness_time_series}
\end{figure}

\noindent\textbf{Results.}
Figure~\ref{fig:happiness_time_series} illustrates
substantial variation in lexical happiness across
the eight social groups between 2012 and 2022.
Across the full observation period,
Jewish-referencing posts exhibits the highest
mean happiness ($\bar{h}=5.56$), followed by
Black Americans ($\bar{h}=5.53$), whereas
Refugee-referencing posts has the lowest
($\bar{h}=5.08$). However, these aggregate
differences conceal considerable temporal
fluctuations, with the highest- and lowest-happiness
periods often coinciding with major political
developments and social controversies.

For Black Americans, happiness peaks around
Obama's 2013 State of the Union address and the
Republican response, but declines during discussions
of policing and racial violence in 2015.
Conservative-referencing posts reaches its
highest happiness during the 2012 Republican
primary and Iowa caucuses, with lower scores
during Benghazi-related partisan controversies.
Immigrant-referencing posts peaks during
debates surrounding immigration reform but
declines amid opposition to the 2014 DAPA/DACA
expansion. Jewish-referencing posts exhibits
higher happiness during discussions surrounding
Israel, Ukraine, and the Crimea crisis, while
lower scores coincide with the 2016 presidential
primary and antisemitic rhetoric.

Similarly, LGBTQ+-referencing posts shows
higher happiness during queer and transgender
immigrant activism but declines around the
2016 election amid uncertainty over LGBTQ+
rights. Liberal-referencing posts exhibits
a peak during discussions involving the
``New Black Panthers'' voter-intimidation
narrative and a trough during earlier
Obama-era political controversies.
Muslim-referencing posts fluctuates
between periods containing Islamophobic
stereotyping and counter-speech, with lower
happiness during discussions of CAA/NRC
and Uyghur repression. Refugee-referencing
posts peaks during more optimistic
``American Story'' narratives but declines
amid Australian immigration-detention
protests and the Syrian refugee crisis.
These descriptive patterns suggest that
the affective vocabulary associated with
social identities varies alongside changes
in the surrounding sociopolitical posts.


\begin{table*}[t]
\centering
\small
\setlength{\tabcolsep}{5pt}
\begin{tabular}{lcccc}
\hline
\textbf{Target group}
& \multicolumn{2}{c}{\textbf{2016--2019 vs. 2012--2015}}
& \multicolumn{2}{c}{\textbf{2020--2022 vs. 2016--2019}} \\
\cline{2-5}
& $\boldsymbol{\Delta h}$ \textbf{(95\% CI)}
& \textbf{FDR $p$}
& $\boldsymbol{\Delta h}$ \textbf{(95\% CI)}
& \textbf{FDR $p$} \\
\hline

Black Americans
& $0.047$ $[-0.038,0.133]$
& $.361$
& $0.028$ $[-0.034,0.091]$
& $.400$ \\

Conservatives
& $0.024$ $[-0.015,0.063]$
& $.361$
& $0.036$ $[0.009,0.063]$
& $.053$ \\

Immigrants
& $-0.055$ $[-0.161,0.051]$
& $.361$
& $0.035$ $[-0.023,0.094]$
& $.361$ \\

Jews
& $-0.104$ $[-0.198,-0.011]$
& $.093$
& $\mathbf{0.115}$ $\mathbf{[0.048,0.181]}$
& $\mathbf{.006}$ \\

LGBTQ+
& $-0.149$ $[-0.280,-0.018]$
& $.093$
& $0.075$ $[-0.013,0.164]$
& $.216$ \\

Liberals
& $-0.007$ $[-0.143,0.129]$
& $.922$
& $0.025$ $[-0.024,0.075]$
& $.361$ \\

Muslims
& $-0.066$ $[-0.155,0.022]$
& $.285$
& $\mathbf{0.146}$ $\mathbf{[0.082,0.211]}$
& $\mathbf{<.001}$ \\

Refugees
& $0.165$ $[-0.021,0.352]$
& $.216$
& $0.088$ $[-0.062,0.238]$
& $.361$ \\

\hline
\end{tabular}

\caption{Changes in lexical happiness across eight
social groups (2012--2022), estimated using
two-month labMT scores with HAC standard errors.
Neutral words (scores 4--6) were excluded.
Results report 95\% confidence intervals and
FDR-adjusted $p$-values across 16 comparisons.
Bold indicates statistical significance ($p<.05$).}
\label{tab:happiness_period_comparison}
\end{table*}

The statistical comparisons in
Table~\ref{tab:happiness_period_comparison}
reveal that these temporal fluctuations
did not translate into uniformly significant
changes across historical periods.
Between 2012--2015 and 2016--2019,
none of the eight groups exhibited a
statistically significant change after
multiple-testing correction. Although
Jewish- and LGBTQ+-referencing posts
showed negative estimated changes, neither
remained significant after FDR adjustment.

In contrast, the 2016--2019 to 2020--2022
comparison identifies significant increases
in lexical happiness for Muslims
($\Delta h=0.146$, FDR-adjusted $p<.001$)
and Jews ($\Delta h=0.115$, FDR-adjusted
$p=.006$). The remaining groups show no
statistically significant changes after
correction, including Conservatives,
whose positive estimate falls just
outside the adjusted significance
threshold ($p=.053$). Thus, despite
widespread short-term fluctuations,
the evidence for sustained period-level
changes is concentrated in Muslim-
and Jewish-referencing posts.

To better understand the increase in
Muslim-referencing lexical happiness,
we decomposed the period-level change
into differences in sentiment composition
and changes in affective vocabulary
within sentiment categories.
Unlike the preceding comparisons of
equally weighted two-month observations,
this analysis pooled labMT-matched
tokens within each historical period.
The decomposition included 135,551
tweet--group records and 876,134
matched tokens across the eight identities.

For Muslim-referencing posts,
pooled lexical happiness increased
by $0.207$ points between 2016--2019
and 2020--2022. Of this increase,
$0.166$ points (80.0\%) were explained
by changes in vocabulary within
sentiment categories, compared with
$0.041$ points (20.0\%) attributable
to changes in sentiment composition.
The within-category component was
statistically significant
(95\% bootstrap CI $[0.062,0.286]$,
FDR-adjusted $p=.010$), whereas
the composition component did not
remain significant after correction
(FDR-adjusted $p=.136$).
The estimated within-category share
had a bootstrap 95\% confidence interval
of $[52.6\%,97.8\%]$.

The findings were robust to excluding
the sparse neutral-sentiment category,
which comprised only 500 tweet--group
records (0.37\% of the retained dataset).
Under this alternative specification,
the total increase remained $0.208$
points, with within-category vocabulary
changes accounting for $0.166$ points
(79.9\%; FDR-adjusted $p=.006$).
This consistency indicates that the
observed increase was not driven by
the small neutral category.

Overall, the results suggest that
changes in lexical happiness can
reflect shifts in the affective
vocabulary used within existing
sentiment categories, rather than
changes in the relative frequency
of those categories.

\subsection*{Ousiometric Framing of Social Identities}
\label{sec:rq2_ousiometrics}

\noindent\textbf{Methodology.}
To examine the multidimensional affective framing of
social identities, we applied the ousiometrics
framework~\cite{Dodds2021OusiometricsAT}.
We extracted lexicon-covered unigrams from tweets
referencing each social group and calculated
frequency-weighted lexical scores for each
dimension. For a corpus $\Omega$ and lexicon $L$,
the average score is defined as

\begin{equation}
M_{\mathrm{avg}}(\Omega;L)
=
\sum_{\tau\in R_L(\Omega)}
p_{\tau}M_{\tau},
\end{equation}

where $R_L(\Omega)$ denotes the lexicon-covered
tokens, $p_{\tau}$ is the normalized token
frequency among those tokens, and $M_{\tau}$
represents the corresponding lexical score.
We calculated yearly profiles to examine
temporal trajectories, focusing on
Conservative- and Liberal-referencing posts.

To assess systematic differences between these
political identities, we additionally computed
lexical scores across 66 paired two-month windows
spanning 2012--2022. For each dimension, we
estimated the mean Liberal--Conservative difference
using heteroskedasticity- and autocorrelation-
consistent (HAC) standard errors. Statistical
significance was evaluated using 95\% confidence
intervals and Benjamini--Hochberg false-discovery-
rate correction. We further fitted segmented
regressions to the paired difference series,
estimating pre-2016 trends, an immediate level
change at January 2016, and subsequent
changes in temporal slope.

\begin{figure*}[t]
    \centering
    \includegraphics[width=0.95\textwidth]
    {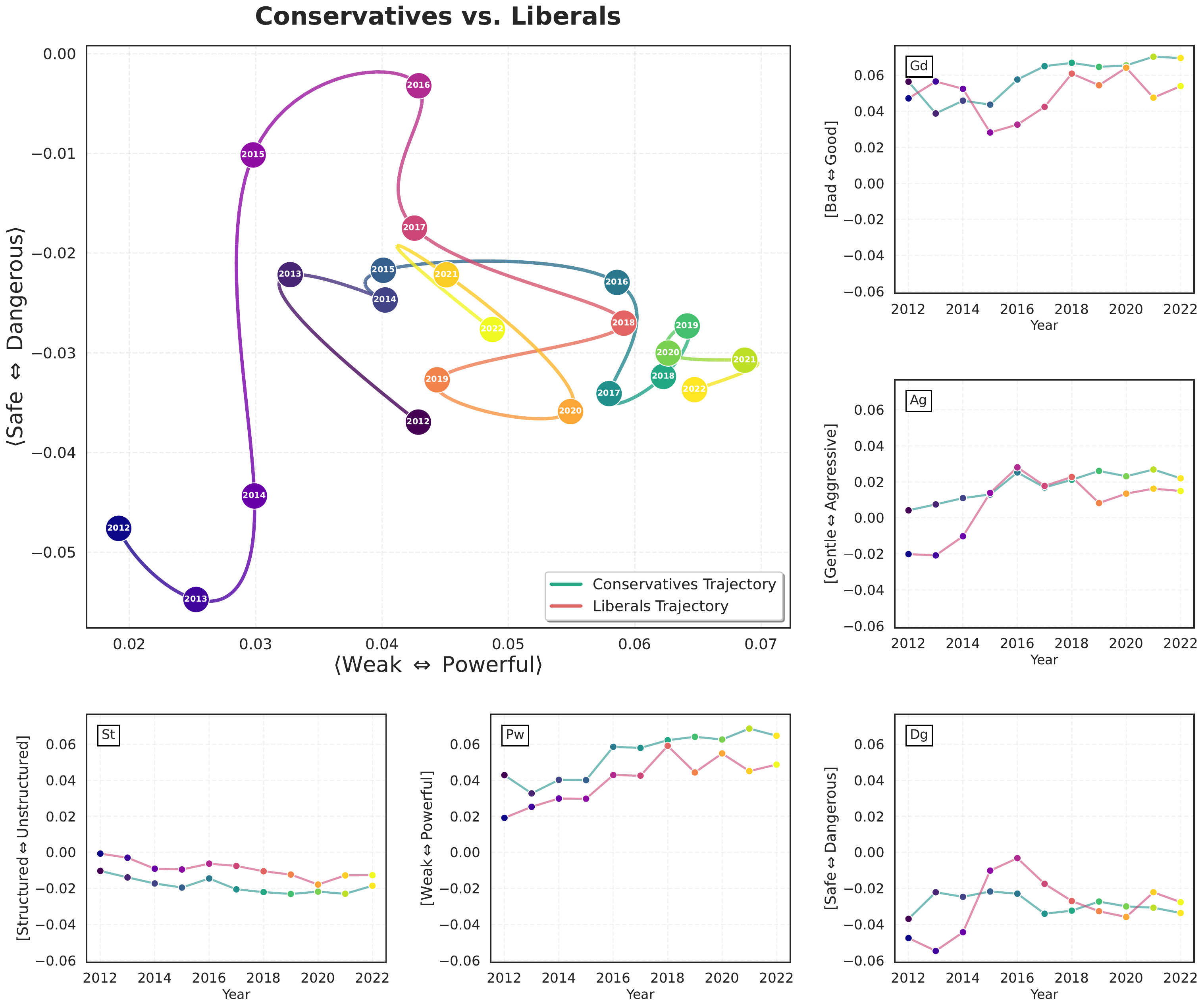}
    \caption{Ousiometric trajectories of
    Conservative- and Liberal-referencing
    posts (2012--2022). The main panel
    shows yearly changes in the Power--Danger
    plane, while accompanying panels present
    Goodness, Aggression, Structure, Power,
    and Danger scores over time.}
    \label{fig:ousiometry}
\end{figure*}

\textbf{Results.} Figure~\ref{fig:ousiometry} illustrates the
evolution of ousiometric profiles for
Conservative- and Liberal-referencing posts.
Both groups exhibit broadly similar temporal
movements, although differences in the magnitude
of their lexical scores suggest that their
representations are not identical.
A pronounced descriptive shift occurs around
2015--2016, when both groups move toward
higher Power, Danger, and Aggression, coinciding
with increasingly adversarial political
rhetoric~\cite{Piazza2020HateSpeechViolence}.
Liberal-referencing posts shows a particularly
noticeable increase in Danger and decline in
Goodness, followed by partial recovery.
Both trajectories continue to fluctuate
through 2022 rather than consistently
returning to their earlier levels.

These changes coincide with major political
and social developments. In 2012, the
Obama--Romney election, Hurricane Sandy,
and Sandy Hook shooting provided contexts
for heightened political disagreement and
crisis-related posts
\cite{WikipediaSandyHookShooting}.
The 2013 government shutdown, debt-ceiling
disputes, and HealthCare.gov controversies
foregrounded institutional conflict,
accountability, and political blame
\cite{OMB2013ShutdownCosts,HHSOIG2016HealthCareGov}.
In 2014, the Ebola outbreak, ISIS expansion,
and immigration debates brought greater
attention to security and perceived threats
\cite{CDC2014Ebola}.

The most pronounced movements around
2015--2016 coincided with Donald Trump's
presidential campaign, intensified populist
rhetoric, immigration controversies, and
the 2016 election. These developments
foregrounded competing narratives involving
national identity, corruption, political
legitimacy, and ideological opposition.
Subsequent fluctuations occurred alongside
the travel ban, Charlottesville protests,
family separation, Kavanaugh confirmation,
Mueller investigation, and impeachment
proceedings.

During 2020--2022, further changes coincided
with the COVID-19 pandemic
\cite{Hellmeier2023FromMT},
the George Floyd protests
\cite{ACLED2020Summer}, election disputes,
the January 6 Capitol attack
\cite{Britannica2026Jan6}, vaccination
controversies, Russia's invasion of Ukraine,
and the \textit{Dobbs} decision.
Together, these developments provide
historical context for the observed
fluctuations in threat-, dominance-,
and evaluation-related vocabulary.
However, temporal correspondence alone
does not establish event-specific
causal effects.


\begin{table}[h!]
\centering
\small
\setlength{\tabcolsep}{4pt}
\begin{tabular}{lrrr}
\hline
\textbf{Dimension}
& \textbf{Liberal $-$}
& \textbf{95\% CI}
& \textbf{FDR $p$} \\
& \textbf{Conservative} & & \\
\hline

Goodness
& $-0.01284$
& $[-0.02381,-0.00187]$
& $.0273$ \\

Aggression
& $-0.01019$
& $[-0.01630,-0.00408]$
& $.0018$ \\

Structure
& $+0.00859$
& $[0.00670,0.01049]$
& $<.001$ \\

Power
& $-0.01628$
& $[-0.02308,-0.00949]$
& $<.001$ \\

Danger
& $+0.00187$
& $[-0.00869,0.01244]$
& $.7281$ \\

\hline
\end{tabular}
\caption{Mean differences in lexical profiles
between Liberal- and Conservative-referencing
posts across 66 two-month windows
(2012--2022). Positive values indicate higher
scores for Liberals. Confidence intervals
use HAC standard errors, and $p$-values
are FDR-adjusted across five comparisons.}
\label{tab:ousiometric_gap}
\end{table}

Table~\ref{tab:ousiometric_gap} further reveals
statistically significant differences in
four of the five tested lexical dimensions.
Compared with Conservative-referencing
posts, Liberal-referencing posts
exhibits lower Power ($\Delta=-0.0163$), Goodness
($\Delta=-0.0128$), and Aggression
($\Delta=-0.0102$).
Conversely, it exhibits higher Structure
($\Delta=0.0086$).
These results indicate systematic differences
in the evaluative and semantic characteristics
of language associated with the two
political identities.

In contrast, the average difference in
Danger is not statistically significant
($\Delta=0.0019$). This distinction is important
because Figure~\ref{fig:ousiometry} shows
considerable temporal fluctuations in
Danger-related vocabulary. Thus, visible
changes in the individual trajectories
do not necessarily translate into a
persistent average difference between
the two political identities.

The segmented regression analysis further
examined whether the relative lexical
framing changed around the 2016 election.
Despite the pronounced descriptive
fluctuations, neither the immediate
level changes nor the post-2016 slope
changes reached statistical significance
after multiple-testing correction.
For Danger, the estimated level change
in the Liberal--Conservative difference
was $0.0371$ (95\% CI $[-0.0137,0.0880]$,
FDR-adjusted $p=.279$), while the
post-2016 slope change was $0.0062$
per year (95\% CI $[-0.0235,0.0359]$,
FDR-adjusted $p=.684$).
Similarly, the estimated level change
in Power was $-0.0181$
(95\% CI $[-0.0438,0.0076]$,
FDR-adjusted $p=.279$).

These findings indicate that
Liberal- and Conservative-referencing
posts differs in several average
lexical dimensions, but the evidence
does not establish a statistically
significant structural break in their
relative framing at the specified
2016 boundary. Both groups may
experience substantial simultaneous
changes in absolute lexical scores
without corresponding changes
in the between-group gap.

\section*{RQ3: Lexical and Semantic Projections of Social Identities}

\subsection*{Lexical Drivers of Happiness Differences}
\label{sec:rq3_wordshift}

\noindent\textbf{Methodology.}
To identify the lexical contributions underlying
differences in happiness scores, we employed
word shift graphs~\cite{Gallagher2021}.
Dictionary-based sentiment measures can be
sensitive to contextual and temporal variation
in word meaning~\cite{Loughran2011};
word shifts provide an interpretable
decomposition of aggregate happiness differences
into individual word contributions.

We used a 10\% random sample of general
tweets from the DataMountain corpus
(2012--2022) as a reference and compared
its word-frequency distribution with
tweets referencing specific social groups.
Using the top 100,000 ranked words and
the labMT happiness lexicon~\cite{Dodds2011},
we calculated frequency-weighted lexical
happiness, setting the neutral reference
value to 5 and excluding words with
scores between 4 and 6 using a stop lens.

We performed three comparisons:
general Twitter posts versus
Conservative-referencing tweets,
general posts versus
Liberal-referencing tweets, and
Liberal- versus Conservative-referencing
tweets. For each comparison,
word shifts quantify how differences
in word frequencies and happiness
scores contribute to the overall
change in average happiness
($\Delta\Phi_{\mathrm{avg}}$).
Additional group-specific comparisons
are presented in
Appendix~\ref{sec:wordshift_appendix}.

\begin{figure*}[t!]
    \centering

    \begin{minipage}[t]{0.32\linewidth}
        \centering
        \includegraphics[
            width=\linewidth,
            height=0.52\textheight,
            keepaspectratio
        ]
        {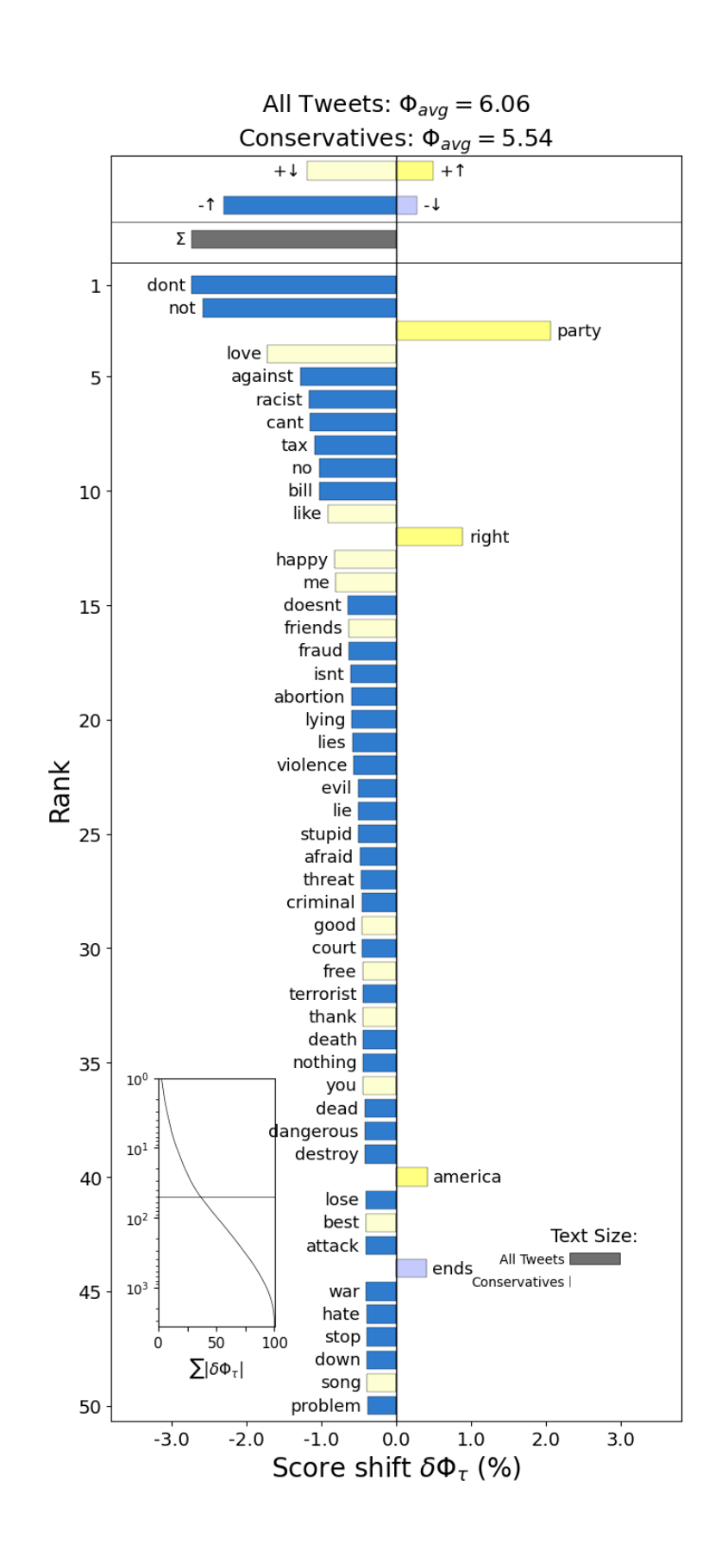}
    \end{minipage}
    \hspace{0.005\linewidth}
    \begin{minipage}[t]{0.32\linewidth}
        \centering
        \includegraphics[
            width=\linewidth,
            height=0.52\textheight,
            keepaspectratio
        ]
        {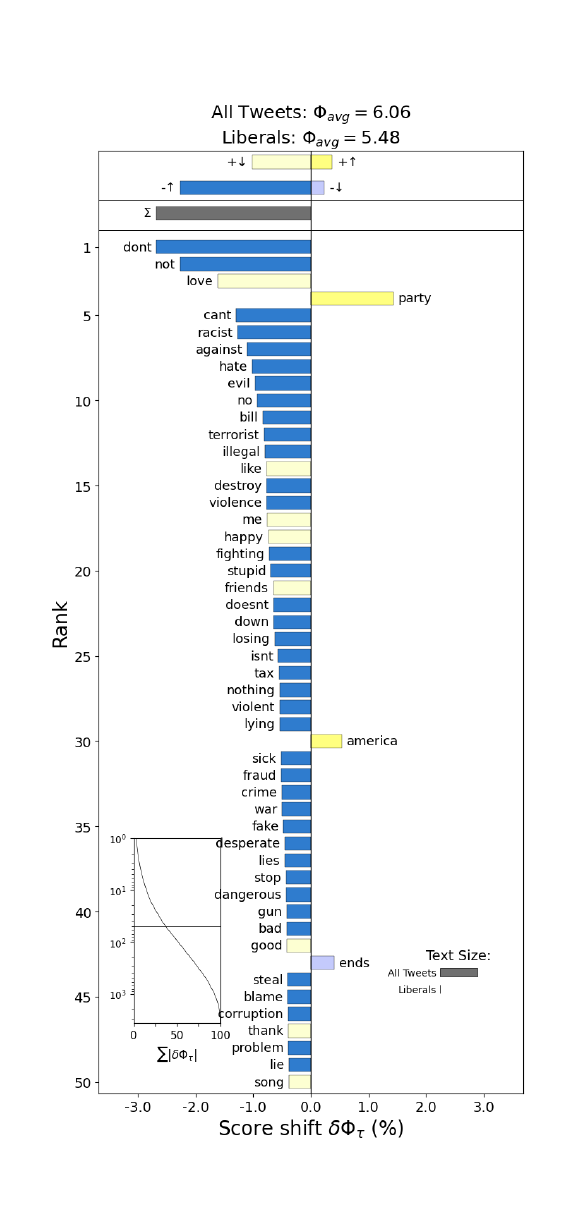}
    \end{minipage}
    \hspace{0.005\linewidth}
    \begin{minipage}[t]{0.32\linewidth}
        \centering
        \includegraphics[
            width=\linewidth,
            height=0.52\textheight,
            keepaspectratio
        ]
        {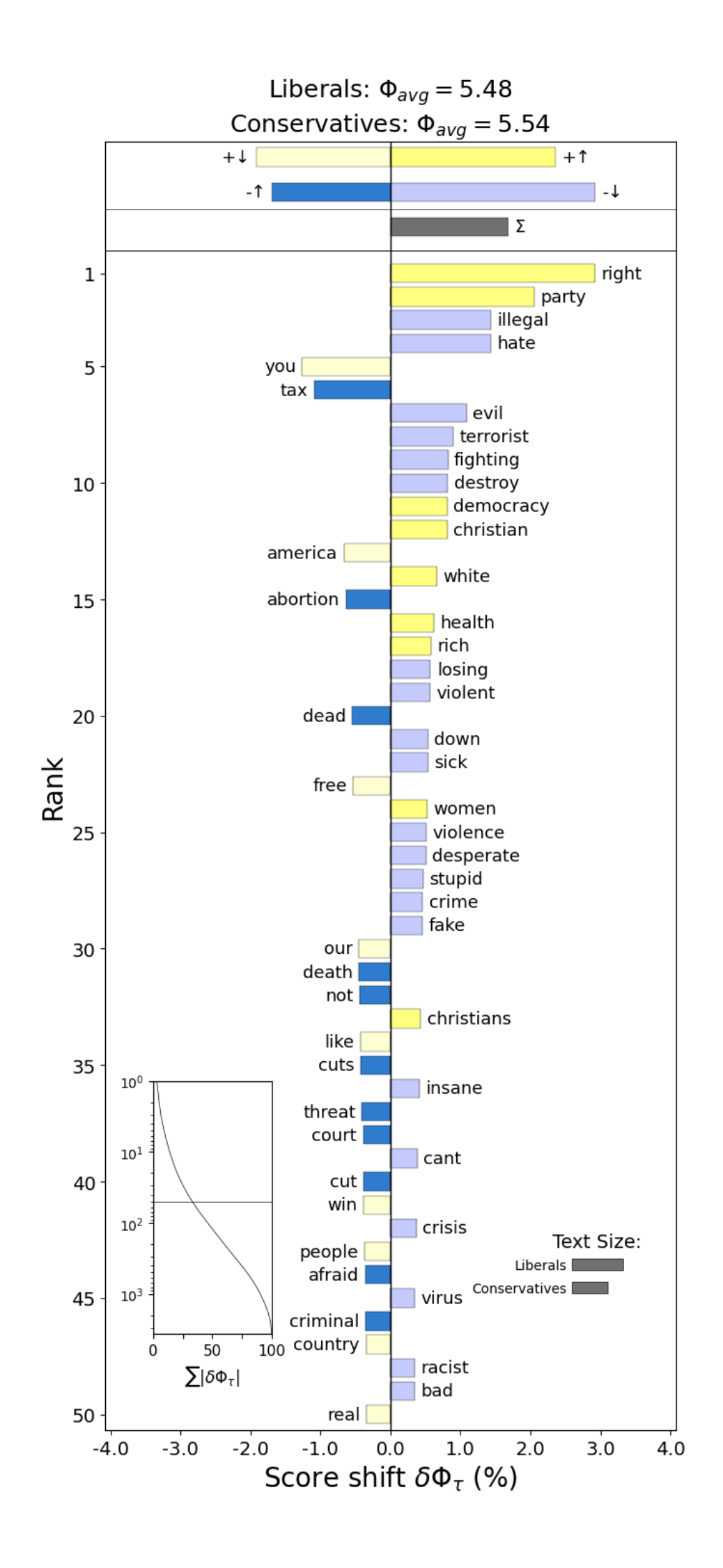}
    \end{minipage}

    \vspace{-0.3cm}

    \caption{Word shift graphs comparing
    general Twitter posts with
    Conservative- and Liberal-referencing
    tweets (left and center), and
    Liberal- with Conservative-referencing
    tweets (right). Words are ranked by
    their contributions to differences
    in average lexical happiness.
    Symbols indicate word valence and
    changes in relative frequency
    \cite{Gallagher2021}.}
    \label{fig:combined_results}
\end{figure*}


\noindent\textbf{Results.}
Figure~\ref{fig:combined_results} reveals
distinct lexical patterns in Conservative-
and Liberal-referencing posts compared
with general Twitter activity. Both political
identity corpora exhibit lower average
lexical happiness than the random Twitter
baseline ($\Phi_{\mathrm{avg}}=6.06$),
with Conservatives scoring $5.54$
and Liberals $5.48$. For Conservative-
referencing tweets (left panel), the
reduction is driven by greater prevalence
of negative-valence words ($-\uparrow$),
including \textit{racist}, \textit{fraud},
\textit{violence}, \textit{evil},
\textit{criminal}, and \textit{terrorist},
alongside reduced frequencies of
positive words ($+\downarrow$), such as
\textit{love}, \textit{happy}, and
\textit{friends}. Similarly,
Liberal-referencing posts
(center panel) exhibits greater
contributions from negative terms
such as \textit{racist}, \textit{hate},
\textit{illegal}, \textit{destroy},
\textit{fraud}, and \textit{corruption}.

The remaining group-specific comparisons
(Appendix~\ref{sec:wordshift_appendix})
also exhibit lower lexical happiness
than the general Twitter baseline.
Refugees have the lowest average
score ($\Phi_{\mathrm{avg}}=4.85$),
followed by Muslims ($5.41$),
Immigrants ($5.54$), Jews ($5.55$),
Black Americans ($5.69$), and
LGBTQ+ individuals ($5.91$).

The underlying lexical contributions
vary across identities. Refugee- and
Muslim-referencing posts feature
prominent contributions from
displacement- and conflict-related
terms such as \textit{refugees},
\textit{death}, \textit{killed},
and \textit{terrorist}. Immigrant-
referencing posts is strongly
influenced by \textit{illegal},
while Jewish-referencing posts
contains substantial contributions
from \textit{holocaust}, \textit{hate},
and violence-related vocabulary.
Black American-referencing posts
is characterized by negative
contributions from \textit{racist},
\textit{slavery}, \textit{killed},
and \textit{violence}, partially
offset by positive contributions
from \textit{americans},
\textit{american}, and \textit{america}.
LGBTQ+-referencing posts shows
positive contributions from
\textit{rights}, \textit{community},
\textit{equality}, and \textit{pride},
partially offsetting negative
terms such as \textit{hate},
\textit{discrimination}, and
\textit{violence}.

The direct political comparison
(right panel) shows slightly higher
lexical happiness for Conservative-
than Liberal-referencing tweets
($\Delta\Phi_{\mathrm{avg}}\approx0.06$).
This difference is associated with
lower relative frequencies of negative
words such as \textit{hate},
\textit{terrorist}, and \textit{destroy},
alongside greater contributions
from positively scored terms
including \textit{right},
\textit{party}, \textit{democracy},
and \textit{Christian}.

Overall, these comparisons demonstrate
that lower lexical happiness arises
from distinct combinations of
identity-specific, political, and
affectively valenced vocabulary.
Word shifts therefore reveal
differences in linguistic framing
that aggregate happiness scores
alone may obscure.

\subsection*{Lexical Differentiation Across Social Groups}
\label{sec:rq3_allotax}

\noindent\textbf{Methodology.}
To examine how vocabulary differs between general
Twitter posts and tweets referencing social
identities, we employed allotaxonometry and
rank-turbulence divergence (RTD)
~\cite{dodds2023allotaxonometry}.
We compared a 10\% random sample of general
tweets with each of the eight group-referencing
corpora (2012--2022), and additionally compared
Liberal- and Conservative-referencing tweets
directly. For each corpus pair, we ranked unigrams by
frequency and constructed allotaxonometric
rank-rank histograms. Words appearing at similar
ranks lie near the central axis, whereas words
farther from the axis exhibit greater differences
in relative prominence. We quantified these
differences using RTD with $\alpha=1/3$ and
identified the leading lexical contributors,
$\delta D^{R}_{1/3,\tau}$. Unlike word-shift
graphs, which explain changes in lexical
happiness, RTD measures differences in word
rankings independently of sentiment.

\begin{figure*}[ht!]
    \centering

    \includegraphics[
        width=\textwidth,
        keepaspectratio
    ]{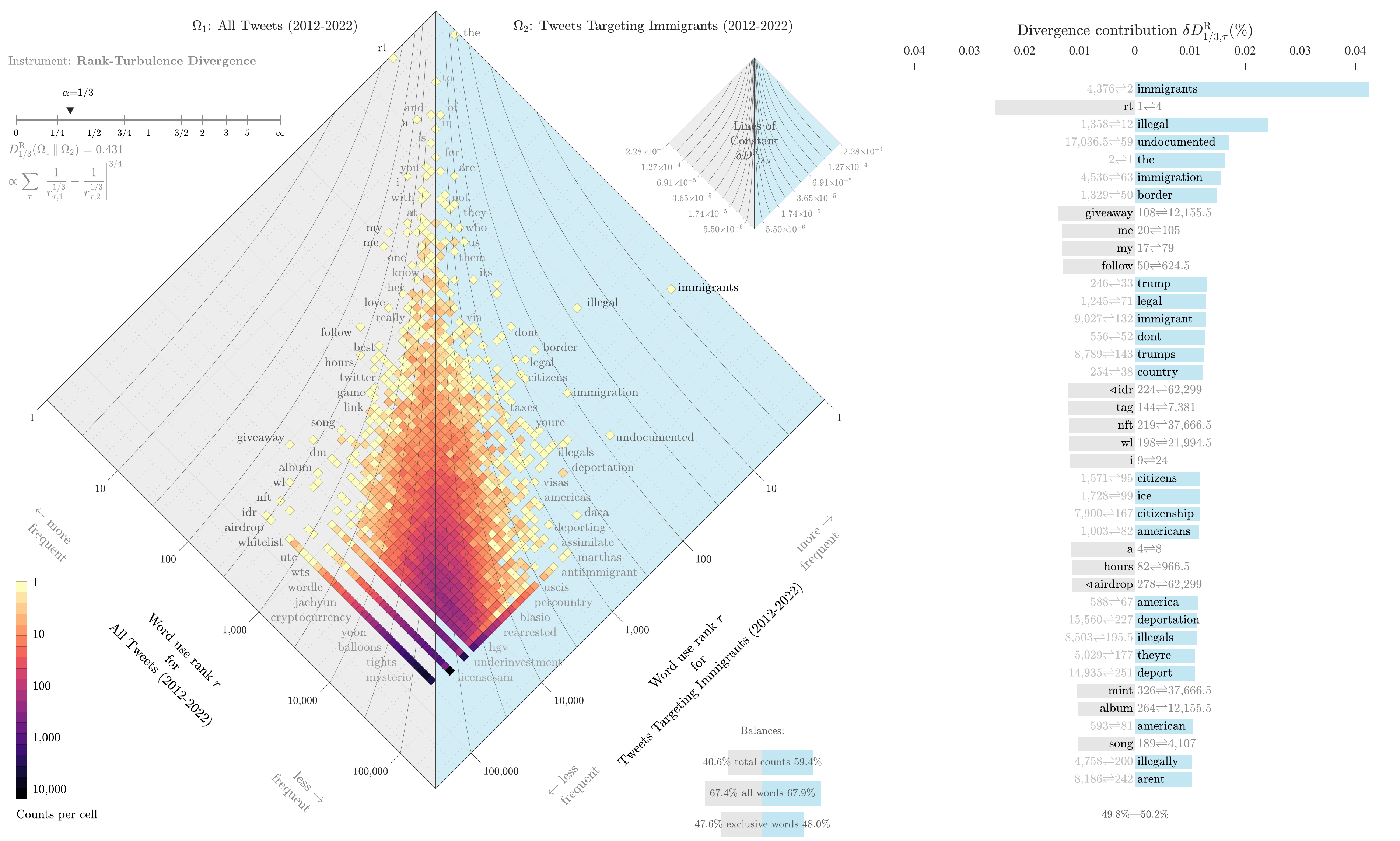}

    \par{\small (a) General Twitter vs. Immigrants}

    \vspace{2mm}

    \includegraphics[
        width=\textwidth,
        keepaspectratio
    ]{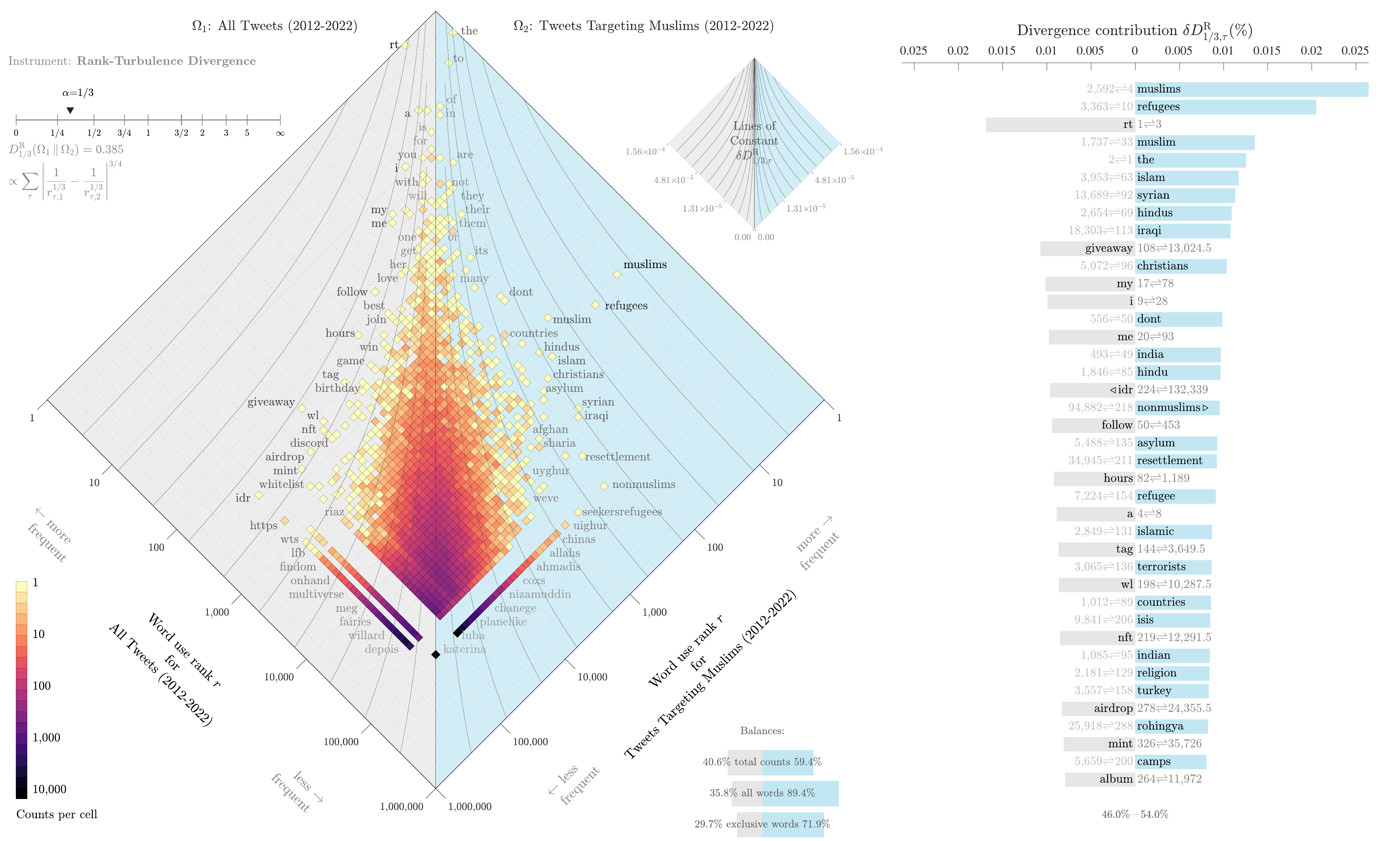}

    \par{\small (b) General Twitter vs. Muslims}

    \caption{Allotaxonometric comparisons of
    general Twitter posts with tweets
    referencing (a) Immigrants and (b) Muslims
    (2012--2022). Rank-rank histograms visualize
    differences in unigram frequency rankings,
    while the accompanying word lists show
    leading contributions to rank-turbulence
    divergence ($\alpha=1/3$).
    Divergence is $0.431$ for Immigrants and
    $0.385$ for Muslims, reflecting distinct
    lexical associations relative to
    general Twitter posts.}

    \label{fig:allotax_main}
\end{figure*}

\noindent\textbf{Results.}
Allotaxonometric comparisons reveal substantial
lexical differentiation between general Twitter
posts, represented by a 10\% random sample
of tweets, and posts referencing specific
social groups. The general Twitter baseline
includes relatively more everyday and
promotional vocabulary, such as
\textit{follow}, \textit{giveaway},
\textit{album}, \textit{song},
\textit{hours}, \textit{airdrop}, and
\textit{nft}. In contrast, group-referencing
tweets exhibit greater relative prominence
of identity-specific, political, religious,
and conflict-related terminology.

The magnitude of lexical differentiation
varies across identities. Refugee-referencing
posts exhibits the highest rank-turbulence
divergence ($D^R_{1/3}=0.613$), followed by
Black Americans ($0.437$), Jews ($0.434$),
Immigrants ($0.431$), Conservatives ($0.428$),
Liberals ($0.419$), LGBTQ+ individuals
($0.397$), and Muslims ($0.385$).
These values indicate different degrees
of departure from general Twitter word
rankings rather than differences in
within-text lexical diversity.

Figure~\ref{fig:allotax_main} illustrates
the lexical distinctions for Immigrant-
and Muslim-referencing posts.
Immigrant-referencing tweets emphasize
\textit{illegal}, \textit{undocumented},
\textit{immigration}, \textit{border},
\textit{citizens}, \textit{citizenship},
\textit{legal}, \textit{deportation},
\textit{deport}, and \textit{ice}.
These terms reflect the prominence of
legal status, immigration enforcement,
border policy, and citizenship debates
in the retrieved posts.

Muslim-referencing tweets exhibit a
different combination of religious,
geopolitical, and migration-related
vocabulary, including \textit{islam},
\textit{muslim}, \textit{hindu},
\textit{hindus}, \textit{christians},
\textit{religion}, \textit{syrian},
\textit{iraqi}, \textit{refugees},
\textit{asylum}, \textit{resettlement},
\textit{rohingya}, and \textit{camps}.
Security-related terms such as
\textit{terrorists} and \textit{isis}
also contribute to lexical divergence.
Their presence indicates the salience
of security narratives in discussions
referencing Muslims, without establishing
whether individual tweets endorse
or criticize such associations.

Additional comparisons
(Appendix~\ref{app:allotax}) reveal
distinct lexical patterns across the
remaining identities. Refugee-referencing
posts is characterized by humanitarian
and displacement-related vocabulary,
including \textit{asylum}, \textit{seekers},
\textit{resettlement}, \textit{fled},
\textit{fleeing}, \textit{afghan},
\textit{iraqi}, \textit{syrian},
\textit{unhcr}, and \textit{welcome}.
Terms such as \textit{death},
\textit{threat}, \textit{forgotten},
and \textit{suffering} further highlight
the prominence of crisis- and
vulnerability-related language (See Figure~\ref{fig:allotax_appendix}a).

Black American-referencing tweets
are distinguished by racial identity,
historical inequality, and political
vocabulary, including \textit{black},
\textit{white}, \textit{african},
\textit{racial}, \textit{racism},
\textit{racist}, \textit{slavery},
\textit{reparations}, \textit{police},
and \textit{democrats}. These terms
reflect the centrality of racial justice,
historical discrimination, and political
debates in the retrieved corpus (See Figure~\ref{fig:allotax_appendix}a).

Jewish-referencing posts features
religious, historical, and geopolitical
terms, including \textit{jewish},
\textit{israel}, \textit{antisemitism},
\textit{antisemitic}, \textit{holocaust},
\textit{nazis}, \textit{hitler},
\textit{synagogue}, \textit{zionism},
\textit{zionist}, \textit{palestinians},
\textit{palestine}, and
\textit{jerusalem}. The prominence
of these terms illustrates the
intersection of Jewish identity
with historical persecution,
religious affiliation, and
Middle Eastern political conflicts (See Figure~\ref{fig:allotax_appendix}c).

LGBTQ+-referencing tweets exhibit
greater relative prominence of
identity and civil-rights vocabulary,
including \textit{lgbtq},
\textit{community}, \textit{rights},
\textit{pride}, \textit{gay},
\textit{queer}, \textit{trans},
\textit{transgender}, \textit{equality},
\textit{protections}, and
\textit{representation}. Terms
such as \textit{discrimination}
and \textit{homophobic} also
contribute to divergence, indicating
that discussions of LGBTQ+ identities
frequently involve questions of
rights, inclusion, and prejudice (See Figure~\ref{fig:allotax_appendix}d).

Political identities exhibit distinct
lexical associations relative to
general Twitter posts.
Conservative-referencing tweets
emphasize \textit{republicans},
\textit{gop}, \textit{republican},
\textit{trump}, \textit{maga},
\textit{senate}, \textit{party},
\textit{right}, \textit{evangelical},
\textit{christians}, and
\textit{democrats} (See Figure~\ref{fig:allotax_appendix}e). Liberal-referencing
tweets feature \textit{democrats},
\textit{dems}, \textit{liberals},
\textit{left}, \textit{antifa},
\textit{libs}, \textit{impeachment},
\textit{republicans}, \textit{trump},
\textit{obama}, and \textit{president}.
These differences reflect the
importance of party affiliation,
political figures, institutional
conflict, and ideological labels
in both posts domains (See Figure~\ref{fig:allotax_appendix}f).

\begin{figure*}[t]
    \centering

    \includegraphics[
        width=\textwidth,
        keepaspectratio
    ]{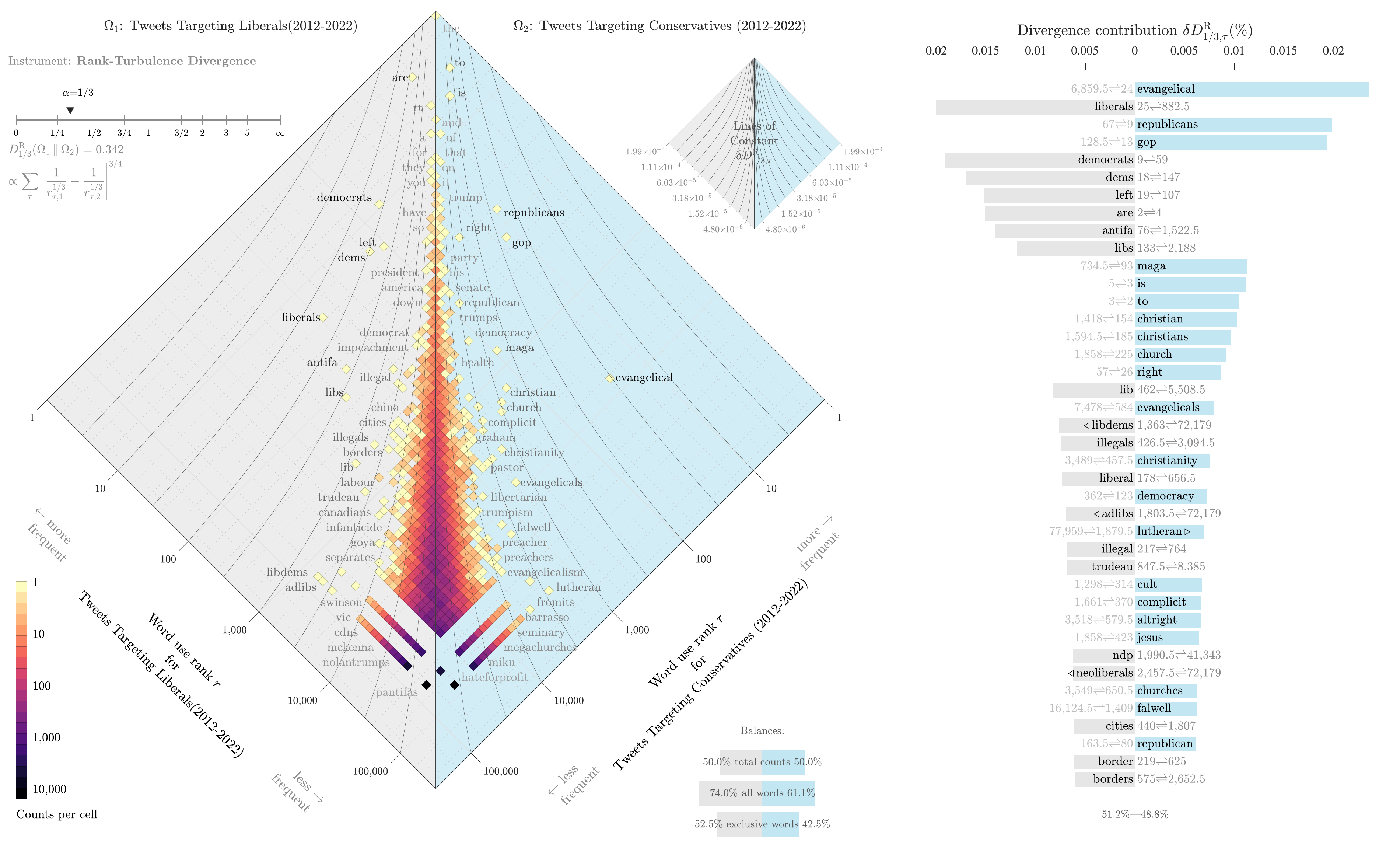}

    \caption{\textbf{Allotaxonometric comparison
    of Liberal- and Conservative-referencing
    tweets (2012--2022).}
    The rank-rank histogram and leading
    divergence contributions reveal
    differences in partisan, ideological,
    and religious vocabulary
    ($D^R_{1/3}=0.342$;
    $\alpha=1/3$).}

    \label{fig:allotax_libscons}
\end{figure*}

Figure~\ref{fig:allotax_libscons} reveals
distinct lexical patterns in posts
referencing Liberals and Conservatives,
with a rank-turbulence divergence of
$D^R_{1/3}=0.342$. The rank-rank histogram
shows a clear separation of politically
associated vocabulary, indicating that
the two corpora differ in the relative
prominence of party affiliations,
ideological labels, and related social
and political identities. Liberal-referencing posts is
characterized by greater relative
prominence of Democratic and
left-associated terminology, including
\textit{democrats}, \textit{dems},
\textit{liberals}, \textit{liberal},
\textit{left}, \textit{libs},
\textit{antifa}, \textit{libdems},
\textit{democracy}, and
\textit{neoliberals}. In contrast,
Conservative-referencing posts
emphasizes Republican and right-associated
terms such as \textit{republicans},
\textit{republican}, \textit{gop},
\textit{maga}, \textit{right}, and
\textit{altright}. These distinctions
demonstrate that the vocabulary of
political posts is strongly
organized around the identities,
institutions, and ideological movements
associated with each political group. Beyond conventional partisan labels,
Conservative-referencing tweets exhibit
greater prominence of religious and
religious-political terminology,
including \textit{evangelical},
\textit{evangelicals}, \textit{christian},
\textit{christians}, \textit{christianity},
\textit{church}, \textit{churches},
\textit{jesus}, \textit{lutheran},
and \textit{falwell}. The contribution
of \textit{evangelical} is particularly
pronounced, suggesting that religious
identity forms an important component
of the vocabulary distinguishing
Conservative-referencing posts.
Terms such as \textit{cult},
\textit{complicit}, and \textit{altright}
further indicate the presence of
evaluative and ideological language
in this corpus. Rank-turbulence divergence reveals distinct
lexical associations between the two political
identities. Liberal-referencing posts
emphasizes Democratic and left-associated
vocabulary, whereas Conservative-referencing
posts features Republican, MAGA-related,
and religious terminology, highlighting
distinct partisan and ideological framing.

\subsection*{Semantic Projections of Social Identities}
\label{sec:semantic_projections}

\noindent\textbf{Methodology.}
To investigate how social identities are represented
along broader semantic dimensions, we projected
corpus-derived word representations onto three
ousiometric axes: \textit{Weak--Powerful},
\textit{Safe--Dangerous}, and \textit{Bad--Good}
~\cite{Dodds2021OusiometricsAT}.
We first transformed the tweet corpus into a
term frequency--inverse document frequency
(TF--IDF) matrix, removing standard English
stop words and terms occurring in fewer than
two documents. We then applied Latent Semantic
Analysis (LSA) using truncated singular value
decomposition (SVD) to obtain 50-dimensional
latent word representations.

For each dimension, we constructed a semantic
axis using the ousiometric lexicon. Words within
the upper and lower 5\% of lexical scores
were selected as anchors, and their mean
embedding vectors defined the corresponding
semantic direction:

\begin{equation}
\mathbf{v}_{\mathrm{axis}}
=
\mathbf{v}_{\mathrm{high}}
-
\mathbf{v}_{\mathrm{low}},
\end{equation}

where $\mathbf{v}_{\mathrm{high}}$ and
$\mathbf{v}_{\mathrm{low}}$ denote the
centroids of the upper and lower lexical
extremes, respectively. Each social identity
was represented by averaging embeddings
of predefined group-related keywords
and synonymous expressions to obtain
a group centroid $\mathbf{v}_{g}$.
We measured its alignment with each
semantic axis using cosine similarity:

\begin{equation}
s(g,L)=
\frac{
\mathbf{v}_{g}\cdot\mathbf{v}_{\mathrm{axis}}
}{
\|\mathbf{v}_{g}\|
\|\mathbf{v}_{\mathrm{axis}}\|
}.
\end{equation}

The resulting scores were min--max normalized
to $[-1,1]$ within each dimension to
visualize relative semantic associations.

To evaluate the stability of these associations,
we conducted a sensitivity analysis across
54 embedding specifications, varying SVD
dimensionality (25, 50, and 100), lexical
anchor thresholds (2.5\%, 5\%, and 10\%),
random seeds, and social-identity synonym
sets. We examined the consistency of
group rankings across specifications
and compared the observed associations
against a randomized-anchor null.
Statistical significance was assessed
using Benjamini--Hochberg false-discovery-rate
correction across 24 group--axis comparisons.

\begin{figure}
    \centering

    \includegraphics[width=0.9\linewidth]
    {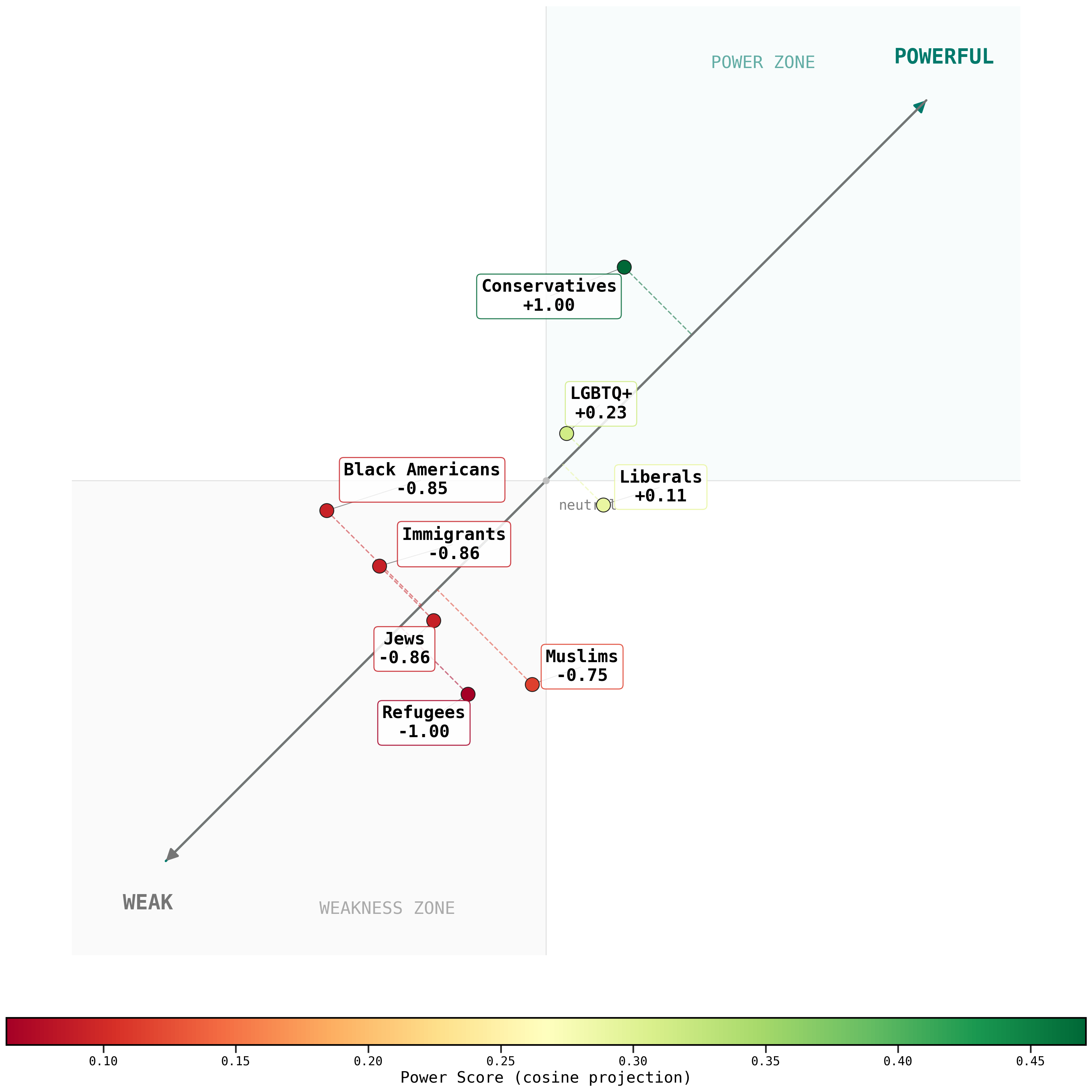}

    \vspace{0.05cm}

    \includegraphics[width=0.9\linewidth]
    {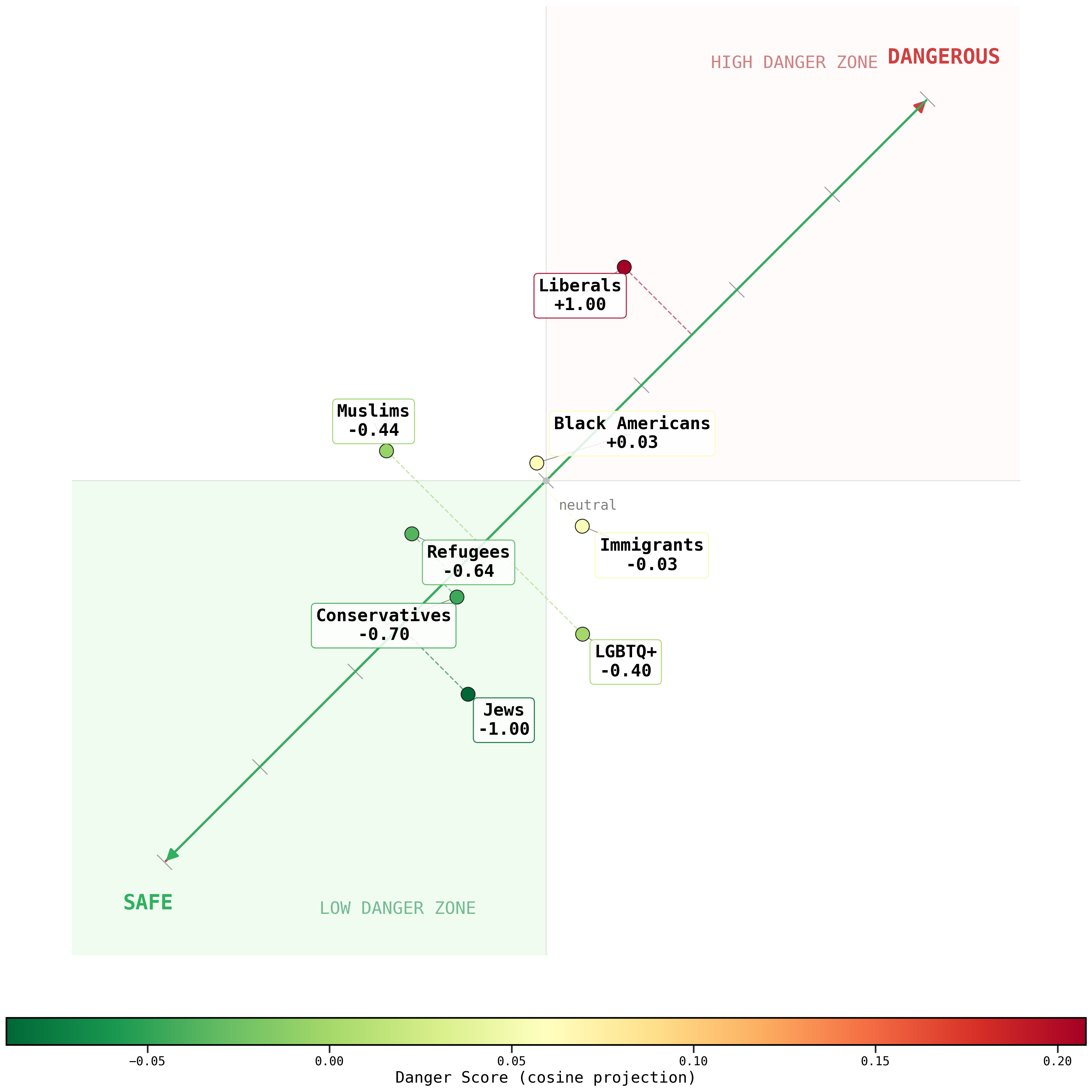}

    \vspace{0.05cm}

    \includegraphics[width=0.9\linewidth]
    {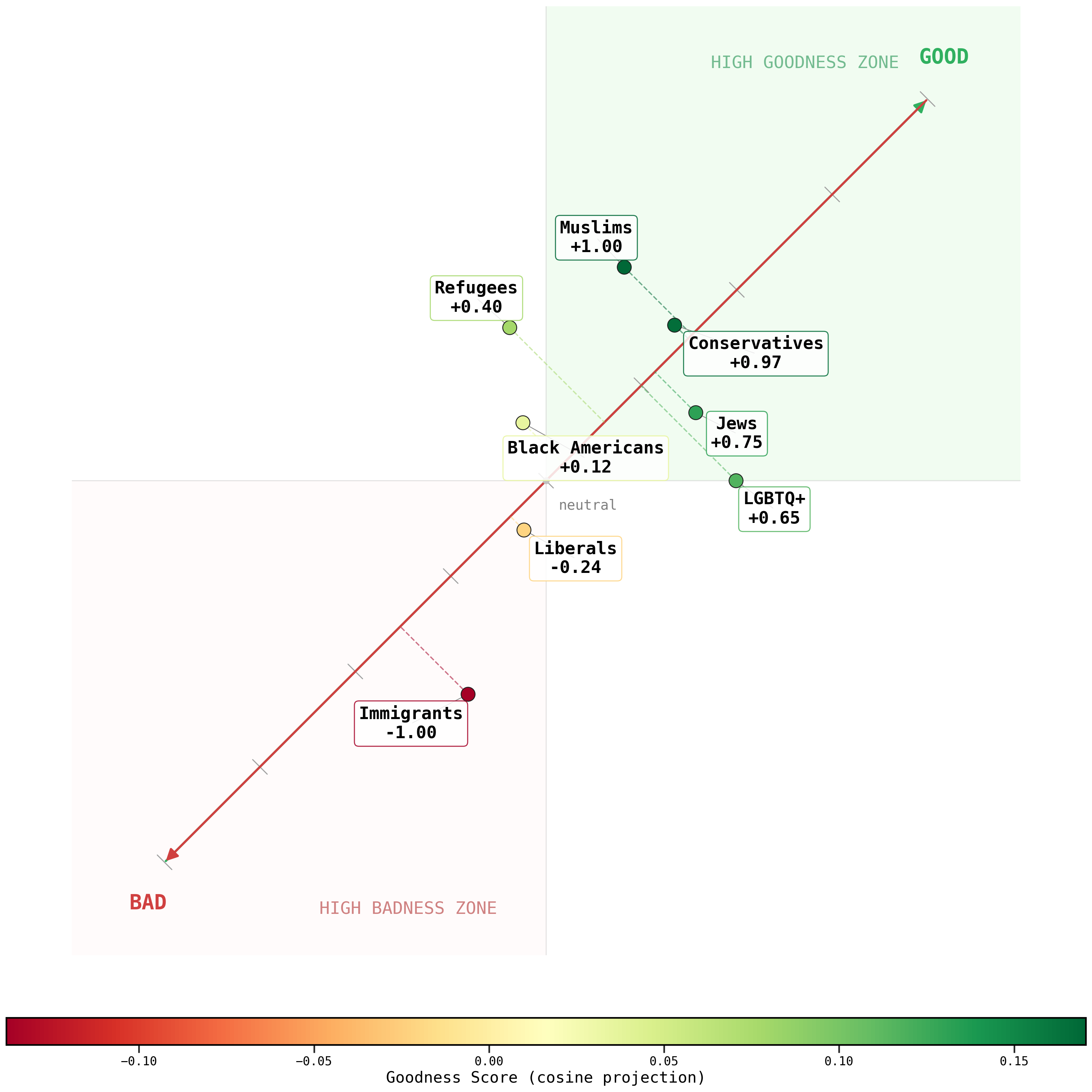}

    \caption{Semantic projections of eight social identities along the Power (top), Danger (middle), and Goodness (bottom) dimensions. Group centroids are projected onto ousiometric lexicon-derived axes in a 50-dimensional TF--IDF/SVD space. Cosine similarity scores are min--max normalized to $[-1,1]$ within each dimension under the baseline specification.}
    \label{fig:emotional_arcs_combined}
\end{figure}

\noindent\textbf{Results.}
Figure~\ref{fig:emotional_arcs_combined}
illustrates differences in the relative
semantic positions of the eight social
identities under the baseline embedding
specification. On the \textit{Weak--Powerful}
axis (Figure~\ref{fig:emotional_arcs_combined} Top), Conservative-related terms occupy
the highest normalized position ($+1.00$),
whereas Refugees ($-1.00$), Immigrants
($-0.86$), and Black Americans ($-0.85$)
appear toward the Weak end. This contrast
indicates differences in the relative
associations of these identity terms
with power-related vocabulary.

On the \textit{Safe--Dangerous} axis  (Figure~\ref{fig:emotional_arcs_combined} middle),
Liberal-related terms occupy the highest
Danger position ($+1.00$), while
Jewish-related terms ($-1.00$),
Conservative-related terms ($-0.70$),
and Refugee-related terms ($-0.64$)
appear toward the Safe end.
The two political identities therefore
occupy contrasting positions in the
baseline representation, with
Liberal-related terms showing
stronger alignment with
Danger-associated vocabulary.

On the \textit{Bad--Good} axis  (Figure~\ref{fig:emotional_arcs_combined} Bottom),
Muslim-related terms ($+1.00$)
and Conservative-related terms
($+0.97$) occupy relatively
high Goodness positions, whereas
Immigrants ($-1.00$) and Liberals
($-0.24$) appear toward the Bad end.
Together, the three projections
illustrate differences in the
relative lexical associations
of social identities with
power, threat, and evaluation.

The sensitivity analysis provides
a complementary comparison of
these associations across modeling
specifications. Across 54 configurations,
Immigrants occupy the highest
Danger position in 55.6\% of cases,
followed by Conservatives (22.2\%)
and Liberals (14.8\%). This differs
from the baseline projection,
where Liberals occupy the highest
position. Similarly, LGBTQ+-related
terms rank highest on the Goodness
and Power axes in 53.7\% and
50.0\% of specifications, respectively.

The ranking differences are
particularly pronounced when
varying lexical anchor thresholds
and identity representations.
Immigrant-related terms occupy
the highest Danger position in
17 of 18 specifications using
the most extreme 2.5\% of
lexical scores as anchors,
compared with 4 of 18
specifications using the
broader 10\% threshold.
Likewise, LGBTQ+-related terms
rank highest on Goodness in
20 of 27 configurations using
core identity terms, compared
with 9 of 27 configurations
using expanded synonym sets.

The relative ordering of
political identities also
varies across specifications.
Liberal-related terms exhibit
higher Danger projections than
Conservative-related terms in
40.7\% of configurations,
whereas Conservative-related
terms exhibit higher Power
projections in 44.4\%.
Furthermore, none of the
24 group--axis associations
remains statistically significant
under the randomized-anchor
null after FDR correction.

Overall, the baseline projections
identify distinct relative
semantic associations across
social identities, while the
sensitivity analysis reveals
substantial variation in group
rankings under alternative
model specifications. These
findings demonstrate that
the observed semantic positions
depend on the embedding
configuration, lexical anchors,
and representation of social
identities, providing a more
comprehensive characterization
of how group-related language
is organized in the corpus.

\section*{RQ4: Thematic Contexts and Affective Variation in Social-Group posts}
\label{sec:rq4}

\subsection*{Thematic Variation Across Social Identities}
\label{sec:rq4_thematic}

\noindent\textbf{Methodology.}
To investigate the thematic contexts in which social
identities are discussed, we applied an unsupervised
clustering-based approach to the group-referencing
tweets. We represented each tweet using term
frequency--inverse document frequency (TF--IDF)
features, incorporating unigrams and bigrams.
Standard English stop words were removed, and
the vocabulary was restricted to 5,000 features,
with a minimum document frequency of 10 and a
maximum document frequency threshold of 0.8.

We applied K-Means clustering with $k=25$,
using a fixed random seed of 42 and 40
initializations. Each tweet was assigned to
one thematic cluster, and descriptive labels
were derived from the highest-weighted terms
in the corresponding cluster centroids.
The resulting clusters capture recurring
lexical and topical contexts across the
eight social identities.

To examine whether thematic distributions
differed systematically across groups, we
constructed an $8 \times 25$ contingency
table of social identities and thematic
clusters. We tested the independence of
group identity and cluster assignment
using Pearson's chi-square test and
quantified the strength of association
using Cram\'er's $V$.

We further calculated adjusted standardized
residuals for each group--topic combination:

\begin{equation}
r_{gk} =
\frac{O_{gk}-E_{gk}}
{\sqrt{E_{gk}(1-p_g)(1-p_k)}},
\end{equation}

where $O_{gk}$ and $E_{gk}$ denote the
observed and expected frequencies for
group $g$ and topic $k$, respectively,
and $p_g$ and $p_k$ represent their
marginal proportions. Positive residuals
indicate topic overrepresentation relative
to independence, whereas negative residuals
indicate underrepresentation. Statistical
significance was evaluated using two-sided
tests of the adjusted residuals, with
Benjamini--Hochberg false-discovery-rate
correction across 200 group--topic comparisons.

\begin{figure}[h!]
    \centering
    \includegraphics[
        width=0.5\textwidth ]{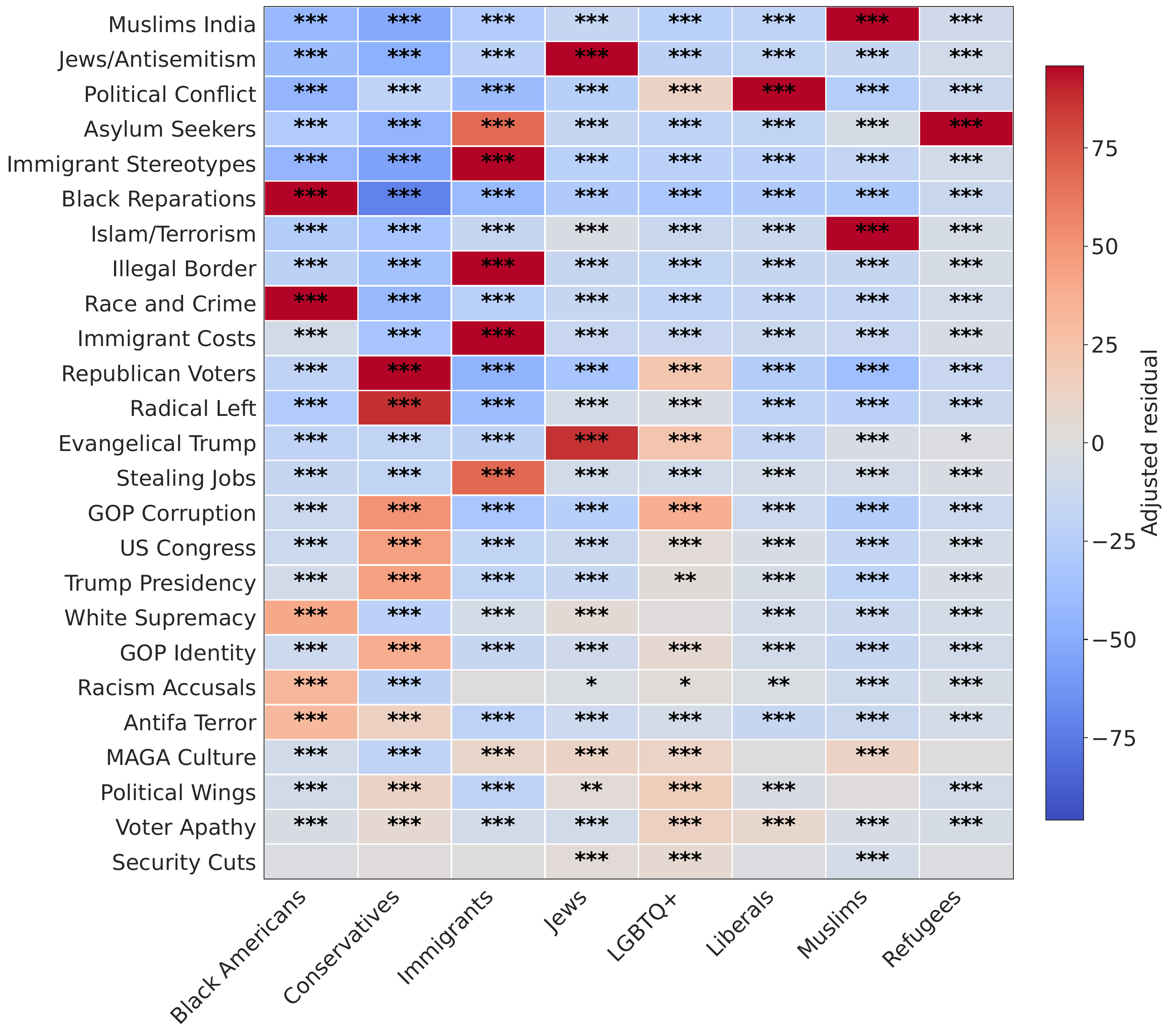}
    \caption{Group--topic enrichment across eight
    social identities and 25 thematic clusters.
    Cell colors represent adjusted standardized
    residuals from the group--topic contingency
    table. Positive values indicate
    overrepresentation, while negative values
    indicate underrepresentation relative to
    independence. Asterisks indicate
    Benjamini--Hochberg FDR-adjusted significance:
    $^{*}p<.05$, $^{**}p<.01$,
    and $^{***}p<.001$.}
    \label{fig:rq4_topic_enrichment}
\end{figure}

\noindent\textbf{Results.}
Figure~\ref{fig:rq4_topic_enrichment} shows
substantial variation in the thematic distribution
of posts referencing different social
identities. The chi-square test identifies a
statistically significant association between
social group and thematic cluster assignment
($\chi^2(168)=384127.71$, $p<.001$),
with a substantial effect size
(Cram\'er's $V=0.599$). All 200 expected
cell counts exceed five, satisfying the
conventional expected-frequency condition
for the chi-square approximation.

The strongest thematic associations are
concentrated around group-specific political,
religious, racial, and migration-related
contexts. Refugee-referencing posts
shows the largest relative concentration:
77.3\% of its tweets are assigned to the
\textit{Asylum Seekers} cluster, compared
with an overall corpus prevalence of 2.9\%.
Similarly, 63.4\% of Liberal-referencing
tweets belong to the \textit{Political Conflict}
cluster, compared with 7.8\% overall.
Both clusters are substantially
overrepresented for their respective groups.

Religious identities exhibit distinct
thematic concentrations. Among
Muslim-referencing tweets, 46.9\% belong
to the \textit{Muslims India} cluster,
compared with an overall prevalence of
3.8\%. An additional 18.2\% are assigned
to \textit{Islam/Terrorism}, relative to
1.6\% overall. For Jewish-referencing
posts, 40.5\% of tweets belong to
\textit{Jews/Antisemitism}, compared
with 3.2\% across the full corpus.
These patterns indicate a pronounced
concentration of religious-group
references within particular
political and religious contexts.

Among Immigrant-referencing tweets,
\textit{Immigrant Stereotypes} represents
31.9\% of observations, followed by
\textit{Illegal Border} (14.0\%),
\textit{Asylum Seekers} (10.4\%),
and \textit{Immigrant Costs} (10.2\%).
For Black American-referencing posts,
\textit{Black Reparations} accounts for
28.2\% of tweets, while
\textit{Race and Crime} accounts for
10.0\%. Conservative-referencing
posts is more distributed across
several political themes, particularly
\textit{Republican Voters} (24.1\%),
\textit{Radical Left} (16.5\%),
and \textit{GOP Corruption} (13.2\%).

The prominent group--topic combinations
remain statistically significant after
FDR correction. Table~\ref{tab:rq4_topic_prevalence}
summarizes the largest positive
prevalence differences for each identity.
Together, these findings show that
social-group references are distributed
unevenly across thematic clusters,
with distinct lexical contexts
characterizing different identities.

\begin{table*}[t]
\centering
\small
\setlength{\tabcolsep}{7pt}
\begin{tabular}{l l c c}
\hline
\textbf{Social group}
& \textbf{Most enriched topic}
& \textbf{Within group (\%)}
& \textbf{Overall (\%)} \\
\hline
Black Americans & Black Reparations & 28.2 & 7.2 \\
Conservatives & Republican Voters & 24.1 & 12.0 \\
Immigrants & Immigrant Stereotypes & 31.9 & 4.5 \\
Jews & Jews/Antisemitism & 40.5 & 3.2 \\
LGBTQ+ & GOP Corruption & 16.1 & 7.9 \\
Liberals & Political Conflict & 63.4 & 7.8 \\
Muslims & Muslims India & 46.9 & 3.8 \\
Refugees & Asylum Seekers & 77.3 & 2.9 \\
\hline
\end{tabular}
\caption{Thematic clusters showing the largest
positive percentage-point enrichment for each
social identity. Within-group percentages
represent the proportion of a group's tweets
assigned to the corresponding cluster,
while overall percentages represent its
prevalence across the full corpus.
All displayed associations remain significant
after FDR correction ($p<.05$).}
\label{tab:rq4_topic_prevalence}
\end{table*}

\subsection*{Thematic Associations with Lexical Happiness}
\label{sec:rq4_topic_happiness}

\noindent\textbf{Methodology.}
To examine whether thematic contexts are associated
with differences in affective language, we
calculated lexical happiness using the labMT
dictionary~\cite{Dodds2011}. Consistent with
the hedonometer analysis in RQ2, we excluded
neutral words with happiness scores between
4 and 6.

For each group--topic combination, we combined
all assigned tweets into a single corpus and
aggregated the frequencies of lexicon-matched
words. We then computed frequency-weighted
happiness from the pooled tokens rather than
averaging individual tweet-level scores.

To examine thematic associations while
accounting for historical variation,
we additionally aggregated tweets into
group--topic--year corpora. For social
group $g$, topic $k$, and year $y$,
pooled lexical happiness was defined as

\begin{equation}
h_{gky} =
\frac{
\sum_{w \in L^*} f_{gky}(w)h(w)
}{
\sum_{w \in L^*} f_{gky}(w)
},
\end{equation}

where $L^*$ denotes the eligible labMT
vocabulary after neutral-word exclusion,
$f_{gky}(w)$ is the frequency of word $w$
within the pooled corpus, and $h(w)$
represents its lexical happiness score.

We subsequently estimated a weighted
least squares regression to assess
the association between thematic cluster
and lexical happiness while controlling
for social-group identity and
calendar-year differences:

\begin{equation}
h_{gky} =
\beta_0+\beta_k+\gamma_g+\delta_y
+\epsilon_{gky},
\label{eq:rq4_happiness}
\end{equation}

where $\beta_k$ captures topic-specific
differences, $\gamma_g$ represents group
fixed effects, and $\delta_y$ represents
calendar-year fixed effects.

Each pooled observation was weighted
by its number of eligible labMT-matched
tokens. Cells containing fewer than
two tweets or fewer than 20 matched
tokens were excluded from the regression.
We used HC3 heteroskedasticity-robust
standard errors to estimate uncertainty.

The final regression included 1,213
pooled group--topic--year observations,
covering eight social groups, 25 topics,
and 11 calendar years (2012--2022).
We used the \textit{Republican Voters}
cluster as the reference category
and evaluated the joint contribution
of topic indicators using a robust
Wald test. The 24 topic contrasts
were adjusted using the
Benjamini--Hochberg procedure.

\begin{figure}[h!]
    \centering
    \includegraphics[
        width=0.5\textwidth]{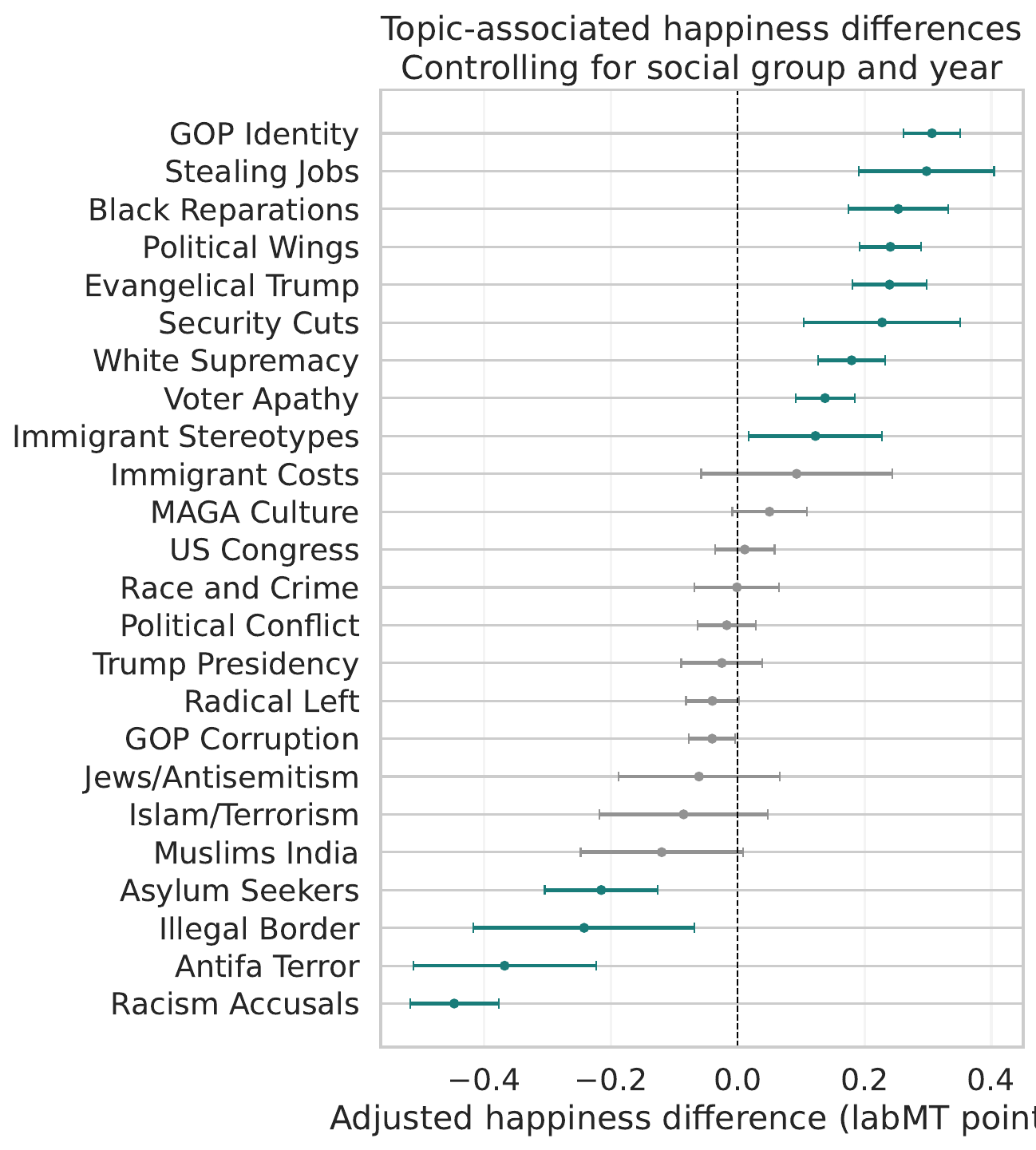}
    \caption{Adjusted differences in lexical
    happiness across thematic clusters.
    Points represent weighted least squares
    coefficients relative to the
    \textit{Republican Voters} reference
    topic, controlling for social group
    and calendar year. Error bars
    indicate HC3 robust 95\% confidence
    intervals. Colored markers identify
    topic contrasts significant after
    Benjamini--Hochberg FDR correction
    ($p<.05$); gray markers indicate
    nonsignificant comparisons.}
    \label{fig:rq4_topic_happiness}
\end{figure}

\noindent\textbf{Results.}
The pooled-corpus analysis reveals considerable
variation in lexical happiness across the
25 thematic clusters. The lowest overall
scores occur for \textit{Racism Accusals}
($h=4.989$), \textit{Antifa Terror}
($h=5.070$), \textit{Asylum Seekers}
($h=5.140$), and \textit{Illegal Border}
($h=5.192$).

Conversely, the highest happiness scores
are observed for \textit{GOP Identity}
($h=5.762$), \textit{Stealing Jobs}
($h=5.735$), \textit{Evangelical Trump}
($h=5.718$), and \textit{Political Wings}
($h=5.695$). These descriptive differences
indicate variation in the affective
vocabulary associated with different
thematic contexts.

The adjusted regression confirms that
thematic differences persist after
accounting for group and calendar year.
The joint Wald test identifies a
statistically significant association
between topic indicators and lexical
happiness ($\chi^2(24)=945.10$,
$p<.001$). The model explains 60.4\%
of the weighted variation in
pooled-cell happiness ($R^2=0.604$).
Of the 24 topic comparisons, 13
remain statistically significant
after FDR correction.

As shown in
Figure~\ref{fig:rq4_topic_happiness},
the largest negative adjusted
difference relative to
\textit{Republican Voters}
occurs for \textit{Racism Accusals}
($\beta=-0.447$,
95\% CI $[-0.517,-0.377]$,
FDR-adjusted $p<.001$).
A similarly negative association
is observed for \textit{Antifa Terror}
($\beta=-0.368$,
95\% CI $[-0.512,-0.224]$,
FDR-adjusted $p<.001$).

Significantly lower adjusted
happiness is also associated with
\textit{Illegal Border}
($\beta=-0.242$,
FDR-adjusted $p=.013$)
and \textit{Asylum Seekers}
($\beta=-0.215$,
FDR-adjusted $p<.001$).
These findings indicate that
the comparatively negative lexical
profiles of these clusters remain
detectable even after controlling
for differences in the social
groups and years represented
within them.

In contrast, \textit{GOP Identity}
exhibits the largest positive
adjusted association
($\beta=0.306$,
95\% CI $[0.262,0.351]$,
FDR-adjusted $p<.001$).
Other significant positive
differences occur for
\textit{Stealing Jobs}
($\beta=0.298$,
FDR-adjusted $p<.001$),
\textit{Black Reparations}
($\beta=0.253$,
FDR-adjusted $p<.001$),
\textit{Political Wings}
($\beta=0.241$,
FDR-adjusted $p<.001$),
and \textit{Evangelical Trump}
($\beta=0.240$,
FDR-adjusted $p<.001$).

Additional significant positive
associations are observed for
\textit{Security Cuts}
($\beta=0.228$),
\textit{White Supremacy}
($\beta=0.180$),
\textit{Voter Apathy}
($\beta=0.138$), and
\textit{Immigrant Stereotypes}
($\beta=0.123$).
The remaining topic contrasts
do not reach statistical
significance after FDR correction.

Taken together, the thematic
analyses reveal two complementary
patterns. First, social-group
references are unevenly distributed
across thematic clusters, indicating
differences in the subjects and
lexical contexts associated with
each identity. Second, the
affective vocabulary of these
clusters differs systematically,
with significant associations
persisting after controlling
for social-group identity
and calendar year.


\section{Discussion}
\label{sec:discussion}

Our findings demonstrate that the linguistic framing
of social identities on Twitter varies across
sociopolitical contexts, affective dimensions, and
thematic associations. The nonlinear trajectories
of group-referencing posts suggest that identity
salience is closely connected to political events
and public controversies rather than continuously
increasing over time. This pattern aligns with
research on event-driven political hostility
~\cite{hebbelstrup2023event} and the heightened
engagement associated with moral-emotional and
out-group language
~\cite{Brady2017EmotionST,Rathje2021OutgroupAD}.

An important finding is that changes in affective
language extend beyond broad sentiment categories.
Muslim- and Jewish-referencing posts exhibits
significant increases in lexical happiness, while
approximately 80\% of the increase for
Muslim-referencing posts is attributable to
vocabulary changes within sentiment categories.
This extends hedonometer-based research
~\cite{Dodds2011TemporalPO} by highlighting
the importance of examining lexical variation
within sentiment classes. It also supports
distinguishing textual sentiment from
target-specific stance
~\cite{mohammad2016semeval,
bestvater2023sentiment}.

Political identities exhibit distinct
multidimensional linguistic profiles.
Liberal- and Conservative-referencing
posts differs significantly in Power,
Goodness, Aggression, and Structure,
although their average Danger difference
is not significant. Moreover, the absence
of a significant structural break in their
relative framing around 2016 suggests that
both political corpora can undergo substantial
changes without increasing their measured
differences. Allotaxonometry further reveals
distinct partisan, ideological, and religious
vocabularies, consistent with theories of
social categorization and political identity
~\cite{Tajfel1979AnIT,Mudde2004ThePZ,
Aslanidis2016IsPA}.

The strong association between social identity
and thematic context (Cram\'er's $V=0.599$),
together with significant topic-related
differences in lexical happiness after
controlling for group and year
($\chi^2(24)=945.10$, $p<.001$),
suggests that affective framing depends
substantially on the issues surrounding
each identity. These patterns are consistent
with theories of linguistic indexicality,
where social meaning emerges through
recurring associations between language,
identity, and context
~\cite{Agha2003sociallife,
silverstein2003indexical,eckert2008variation}.

Finally, the sensitivity of semantic projections
across 54 modeling specifications highlights
the distinction between observable lexical
differences and stable semantic associations.
This finding complements research on the
instability of distributional representations
~\cite{antoniak2018evaluating,
kozlowski2019geometry} and emphasizes the
value of evaluating semantic interpretations
across alternative specifications.

Taken together, our findings provide a
longitudinal, multidimensional account of
how social identities acquire distinct
linguistic associations in online discourse.
These patterns also inform broader
sociological perspectives on the construction
of social boundaries, intergroup perception,
and cohesion~\cite{simmel2016stranger,
goffman1983interaction,Putnam2007EPU}.

\subsection{Limitations and Conclusion}
\label{sec:conclusion}

This study contributes a multidimensional framework
for examining the linguistic representation of
social identities in online discourse. Several
limitations, however, qualify the interpretation
of our findings. Keyword-based retrieval may
exclude implicit references and evolving group
terminology, while uneven sample sizes and
platform-specific communication practices limit
the generalizability of the results. LLM-assisted
annotation also introduces classification
uncertainty. Although human annotators achieved
substantial agreement (Cohen's $\kappa=0.74$),
the selected Llama-3.1-8B-Instant model obtained
weighted F1 scores of 0.62 for target-group
identification and 0.77 for comment-type
classification on the 200-tweet evaluation set.
These moderate performance levels, particularly
for group identification, indicate that
misclassification may affect group-specific
distributions and downstream analyses. Such errors may also be systematically uneven rather than random: prior work shows that LLMs exhibit ingroup--outgroup bias~\cite{prama2025us}, and mechanistic analyses find that this bias is localized in specific model components yet unstable and entangled with other representations~\cite{prama2026localizedunstableentangledexploring}. LLMs also generate personas that diverge from human perceptions in low-resource settings~\cite{prama2025misalignmentllmgeneratedpersonashuman} and show disparities across gender groups in sensitive classification tasks~\cite{prama-etal-2026-gender}, so classification quality may differ across the groups we study.

Moreover, lexical sentiment does not necessarily
reflect attitudes toward referenced groups,
as negative language may also express criticism,
solidarity, or counter-speech
~\cite{mohammad2016semeval,bestvater2023sentiment}.
The absence of user-level information further
prevents distinguishing in-group from out-group
perspectives or inferring authors' beliefs and
intentions. Thematic associations may partly
reflect retrieval vocabulary, while embedding-based
semantic projections are sensitive to modeling
choices~\cite{antoniak2018evaluating}.
Finally, temporal correspondence with
sociopolitical events does not establish
causality. Future research incorporating
broader retrieval strategies, larger human-annotated
evaluation sets, improved contextual classification,
and cross-platform analyses could provide a more
comprehensive understanding of how social identities
are represented in online communication.

\section*{Data and Code Availability}

Code, analysis scripts, and shareable research
data are available in our
\href{https://github.com/TabiaTanzin/When-We-Talk-About-Them-Negativity-and-the-Linguistic-Framing-of-Social-Groups-on-Twitter}
{GitHub repository}.
Twitter (X) data were sourced from DataMountain,
with redistribution subject to applicable
platform policies.

\section*{Generative AI Usage Statement}
Generative AI tools (Claude Sonnet 4.5 and GPT-6) were used solely for grammatical correction and language refinement of the manuscript. Llama-3.1-8B-Instant was employed for LLM-assisted data filtering and annotation, as described in the Methods section. All LLM outputs were reviewed and verified by the authors, who take full responsibility for the content of this paper.

\bibliography{custom}
\newpage
\appendix

\section{Appendix}
\label{sec:appendix}

\subsection{Data Annotation}
\label{appendix:keywords}
We used a keyword-based filtering process to extract relevant tweets. For each group, we created a list of anchor terms to identify targeted references shows in Table \ref{tab:targeted-groups}:

\begin{table*}[h]
\centering
\begin{tabular}{|l|p{10cm}|}
\hline
\textbf{Targeted Group} & \textbf{Keywords/Phrases} \\
\hline
Conservatives & \texttt{Republicans\_are}, \texttt{GOP\_is}, \texttt{MAGA\_is}, \texttt{The\_Right\_is}, \texttt{Alt\_right\_is}, \texttt{Evangelical}, \texttt{Far\_right\_is}, \texttt{Far\_right\_extremists\_are} \\
\hline
Liberals & \texttt{Democrats\_are}, \texttt{Dems\_are}, \texttt{Liberals\_are}, \texttt{Libertarian\_is},\texttt{Libs\_are}, \texttt{The\_Left\_is},  \texttt{Far\_Left\_is}, \texttt{Radical\_left\_is}, \texttt{Antifa\_is} \\
\hline
Muslims & \texttt{muslim is}, \texttt{muslims are}, \texttt{islamics are},\texttt{islamic is} \\
\hline
Immigrants & \texttt{immigrant is}, \texttt{illegals are},\textit{foreigners are}\texttt{immigrants are}, \texttt{migrants are}\\
\hline
Jews & \texttt{jew is}, \texttt{jews are}, \texttt{hebrews are}, \texttt{israelites are} \\
\hline
LGBTQ+ & \textit{bisexual is}, \textit{bisexuals are},
\textit{gay is}, 
\textit{gays are},
\textit{lesbian is}, 
\textit{lesbians are},
\textit{LGBTQ is}, 
\textit{LGBTQ are},
\textit{queer is}, 
\textit{queers are},
\textit{trans are},
\textit{transgender is}, 
\textit{transgenders are},  \\
\hline
Black Americans & \texttt{black american is}, \texttt{blacks are}, \texttt{black americans are} \\
\hline
Refugees & \texttt{refugee is}, \texttt{refugees are} \\
\hline
\end{tabular}
\caption{Keywords used in first phase of our Tweet2Populism filtering process. The use of more emotionally laden terms is justified by their low occurrence compared to more common terms just to ensure a more diverse dataset}
\label{tab:targeted-groups}
\end{table*}

\subsubsection{Prompt Used for Annotation}
\label{appendix:LanguageType}

To determine the stance of the language directed at our target social groups (Muslims, Liberals, Conservatives, Immigrants, Jews, LGBTQ+, Black Americans, and Refugees), we utilized the following prompt. The task required classifying each tweet into one of three categories: Discriminatory, Supportive, or Neutral.

\begin{quote}
    \textit{``You are given a tweet. What kind of language does this tweet contain toward a group (e.g., Muslims, Liberals, Conservatives, Immigrants, Jews, LGBTQ+, Black Americans, or Refugees)?}
    
    \textbf{Choose one of the following options:}
    \begin{itemize}
        \item \textbf{Discriminatory:} Alienates or portrays a group as negative, dangerous, threatening, or worthless.
        \item \textbf{Supportive:} Expresses praise, defense, or support toward a group.
        \item \textbf{Neutral:} Neither praises nor criticizes the group.''
    \end{itemize} 
\end{quote}

\subsubsection{Annotation reliability across categories}
\label{appendix: annotation_reliability}
\begin{table}
\centering
\begin{tabular}{|l|c|}
\hline
\textbf{Annotation Category} & \textbf{Match Accuracy} \\
\hline
Target Group & 82.5\% \\
Comment Type  & 88.3\% \\

\hline
\end{tabular}
\caption{ Accuracy of LLM annotatio with repect to  human annotation across categories}
\end{table}

\subsection{Normalized prevalence of social-group references}
\label{appendix:rq1_normalized}

\begin{figure*}[t]
    \centering
    \includegraphics[width=\textwidth]
    {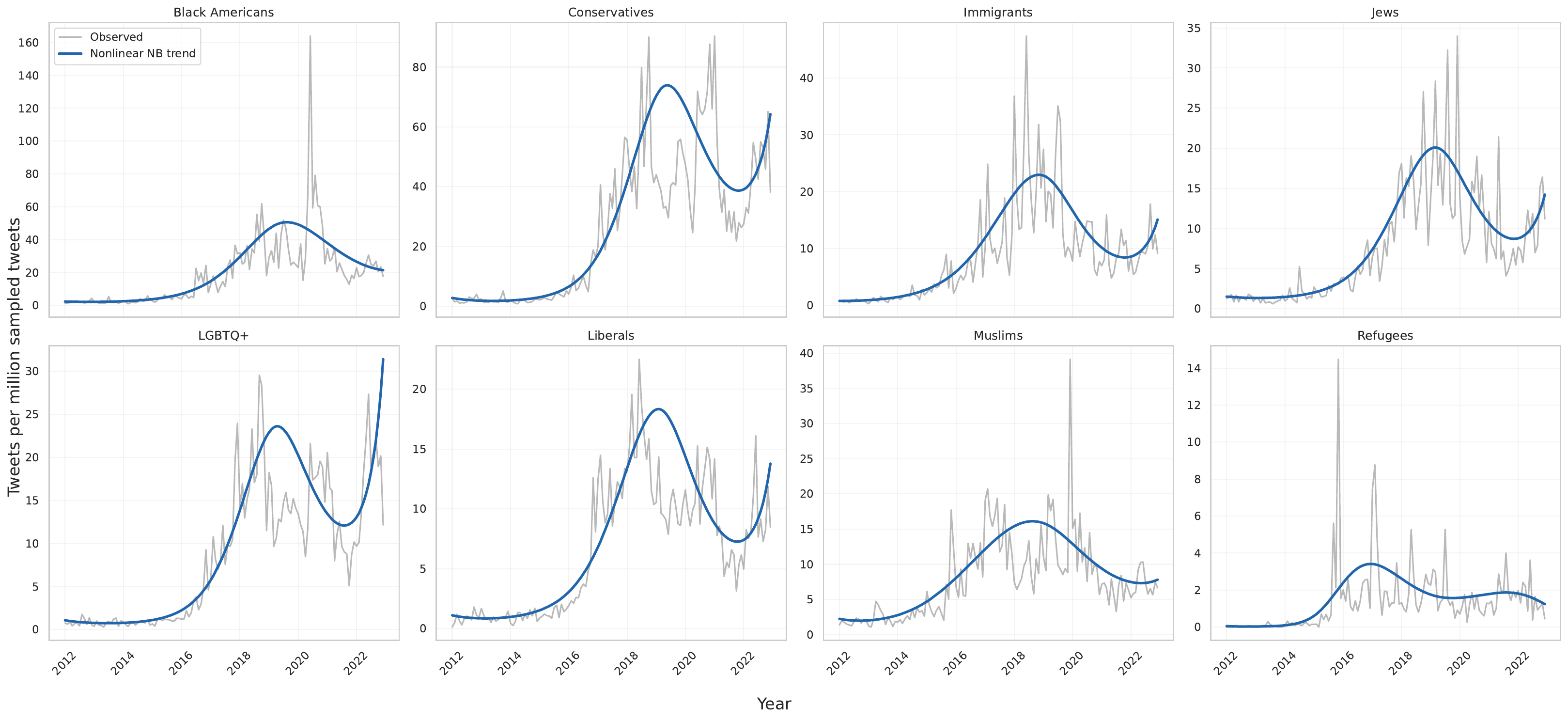}

    \caption{\textbf{Normalized monthly prevalence
    of social-group-referencing tweets (2012--2022).}
    Gray lines represent observed monthly rates per
    million eligible sampled tweets. Blue lines
    indicate fitted group-specific nonlinear
    trajectories obtained from negative binomial
    regression with cubic splines
    (five degrees of freedom).
    Model-adjusted trajectories are evaluated at
    a common calendar month (June) to control
    for seasonal variation. The figure illustrates
    heterogeneous temporal patterns and
    departures from constant annual growth.}

    \label{fig:normalized_prevalence_spline}
\end{figure*}

\subsection{Odds-ratio time series}
\label{sec:odd_ratio}
\begin{figure*}
    \centering
    \includegraphics[width=1\linewidth]{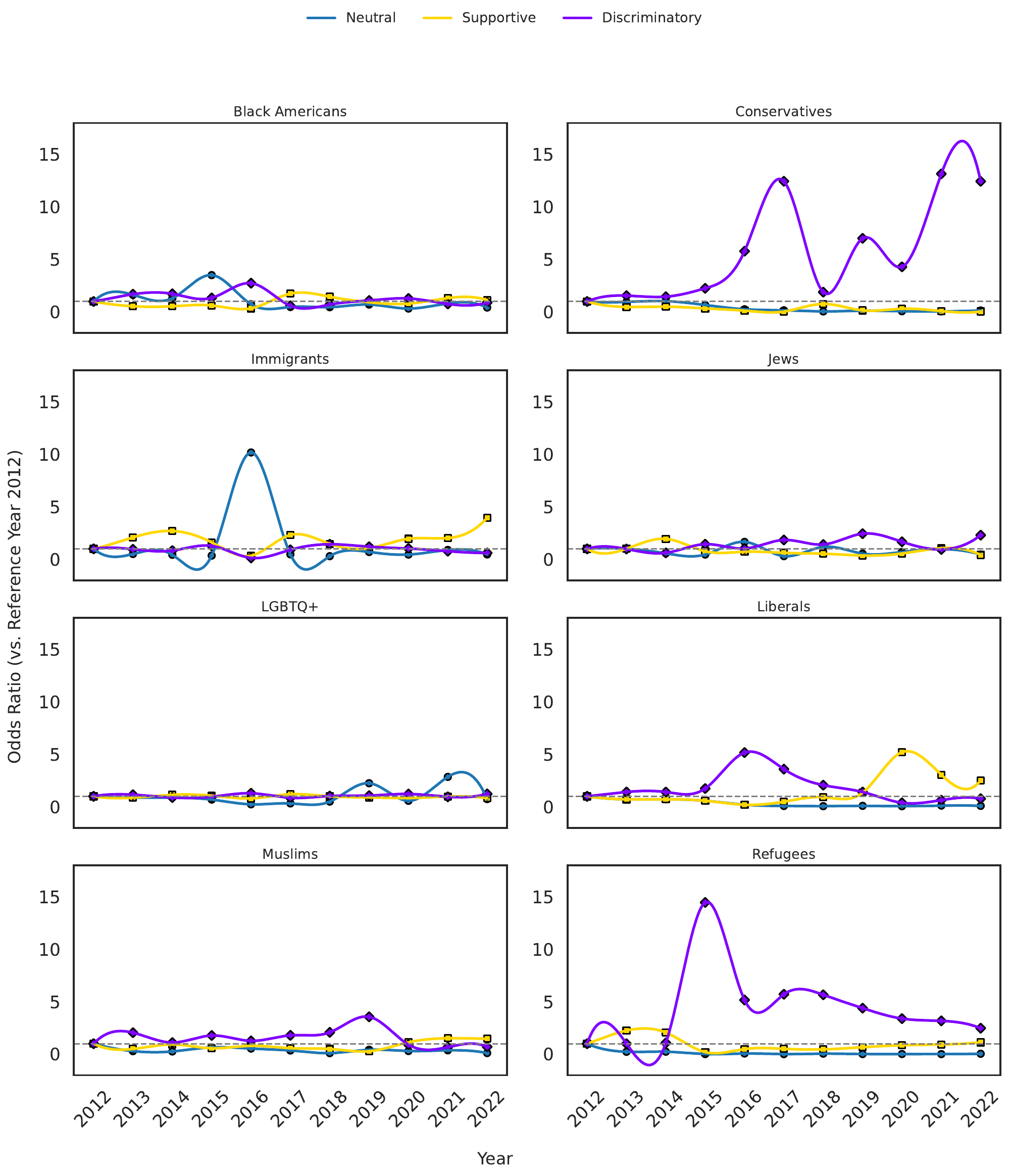}
    \caption{Odds-ratio time series of group-targeted posts composition (baseline = 2012).
Faceted panels show, for each targeted social group, the annual odds ratios (OR) of Supportive (yellow), Discriminatory (purple), and Neutral (blue) content relative to that group’s 2012 baseline (OR = 1; dashed line). Values above 1 indicate the comment type became more likely than in 2012, while values below 1 indicate a decline.}
    \label{fig:odd_Ratio_time_Series}
\end{figure*}

\section{Group wise aggregate happiness scores ($\Phi_{\text{avg}}$) }

\begin{table}
    \centering
    \caption{Average aggregate happiness scores ($\Phi_{\text{avg}}$) and standard deviations for tweets targeting specific social and political identities (2012–2022).}
    \label{tab:happiness_score}
    \begin{tabular}{lrr}
        \hline
        Target Group & $\Phi_{\text{avg}}$ & Std. Dev. \\
        \hline
        Black Americans & 5.53 & 1.72 \\
        Conservatives & 5.48 & 1.74 \\
        Immigrants & 5.44 & 1.73 \\
        Jews & 5.56 & 1.69 \\
        LGBTQ+ & 5.48 & 1.75 \\
        Liberals & 5.43 & 1.78 \\
        Muslims & 5.43 & 1.79 \\
        Refugees & 5.08 & 1.81 \\
        \hline
    \end{tabular}
    \label{tab:happiness_Score}
\end{table}

\subsection{Ousiometrics time series for each social group targeting}
\label{sec:ousiometrics}

\begin{figure}[h]
    \centering
    \includegraphics[width=1\linewidth]{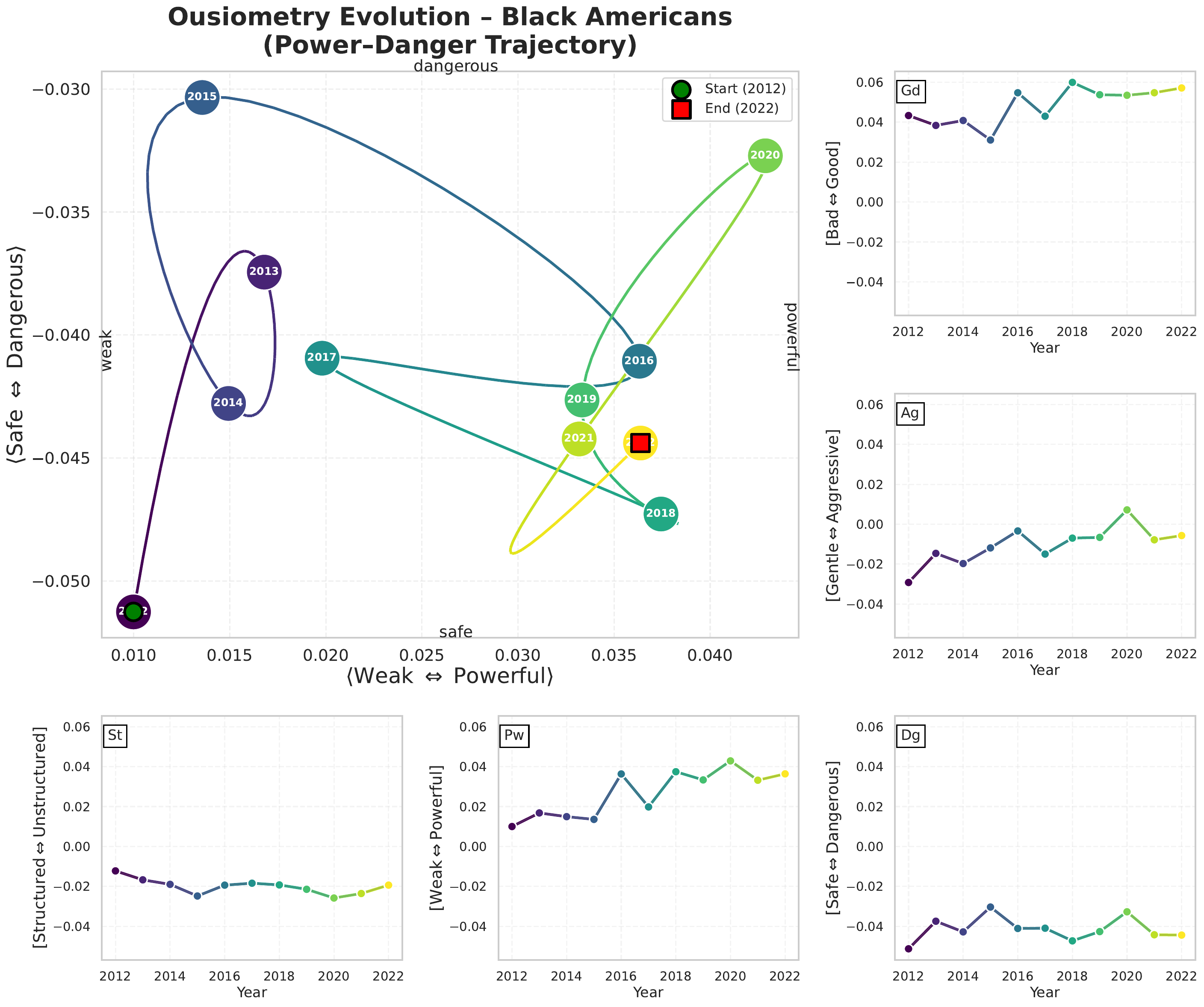}
    \caption{Ousiometrics time series for tweets targeting Black Americans }
    \label{fig:Ousio_black}
\end{figure}

\begin{figure}[h]
    \centering
    \includegraphics[width=1\linewidth]{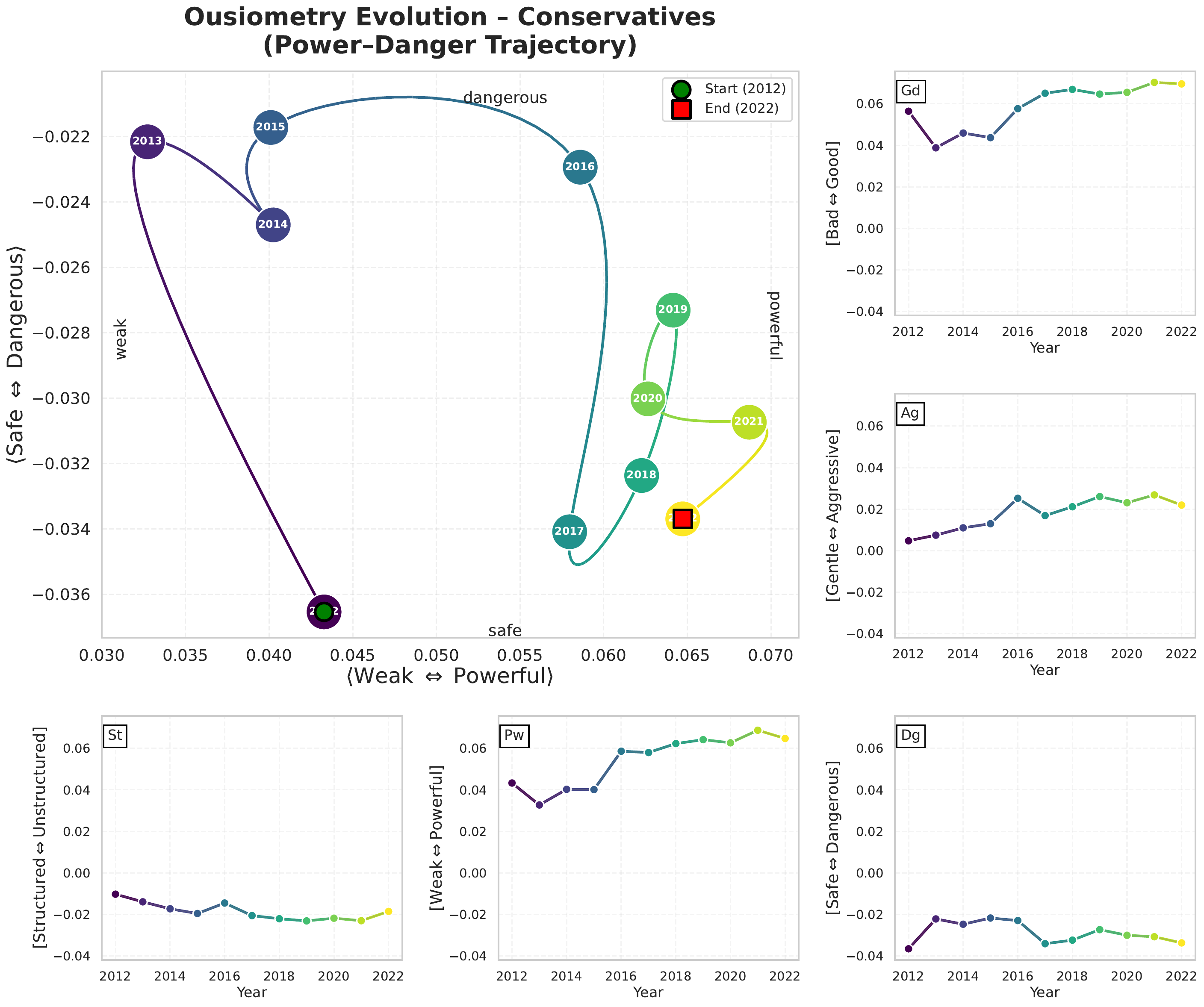}
    \caption{Ousiometrics time series for tweets targeting Conservatives}
    \label{fig:Ousio_con}
\end{figure}

\begin{figure}[h]
    \centering
    \includegraphics[width=1\linewidth]{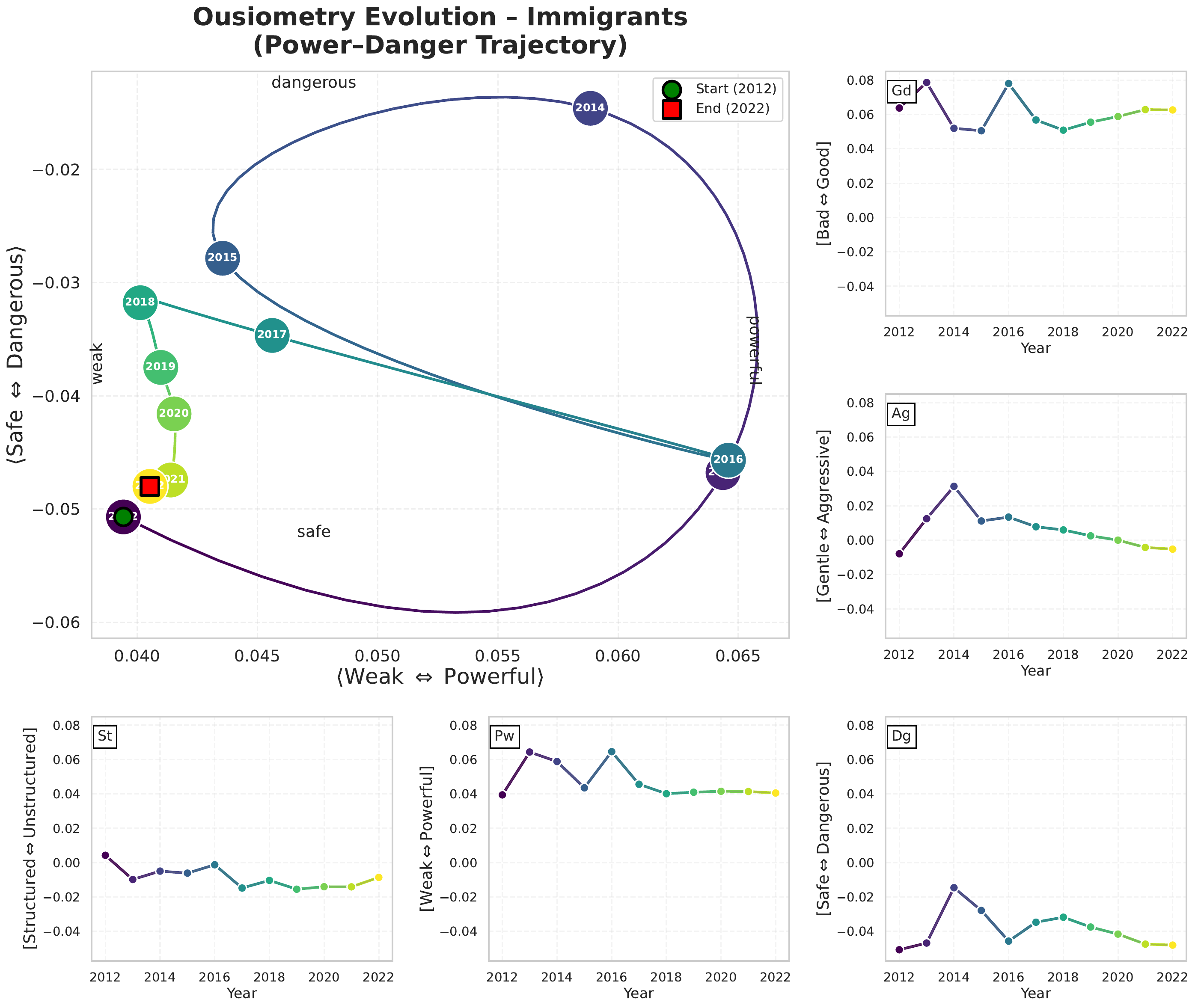}
    \caption{Ousiometrics time series for tweets targeting Immigrants}
    \label{fig:Ousio_immigrants}
\end{figure}

\begin{figure}[h]
    \centering
    \includegraphics[width=1\linewidth]{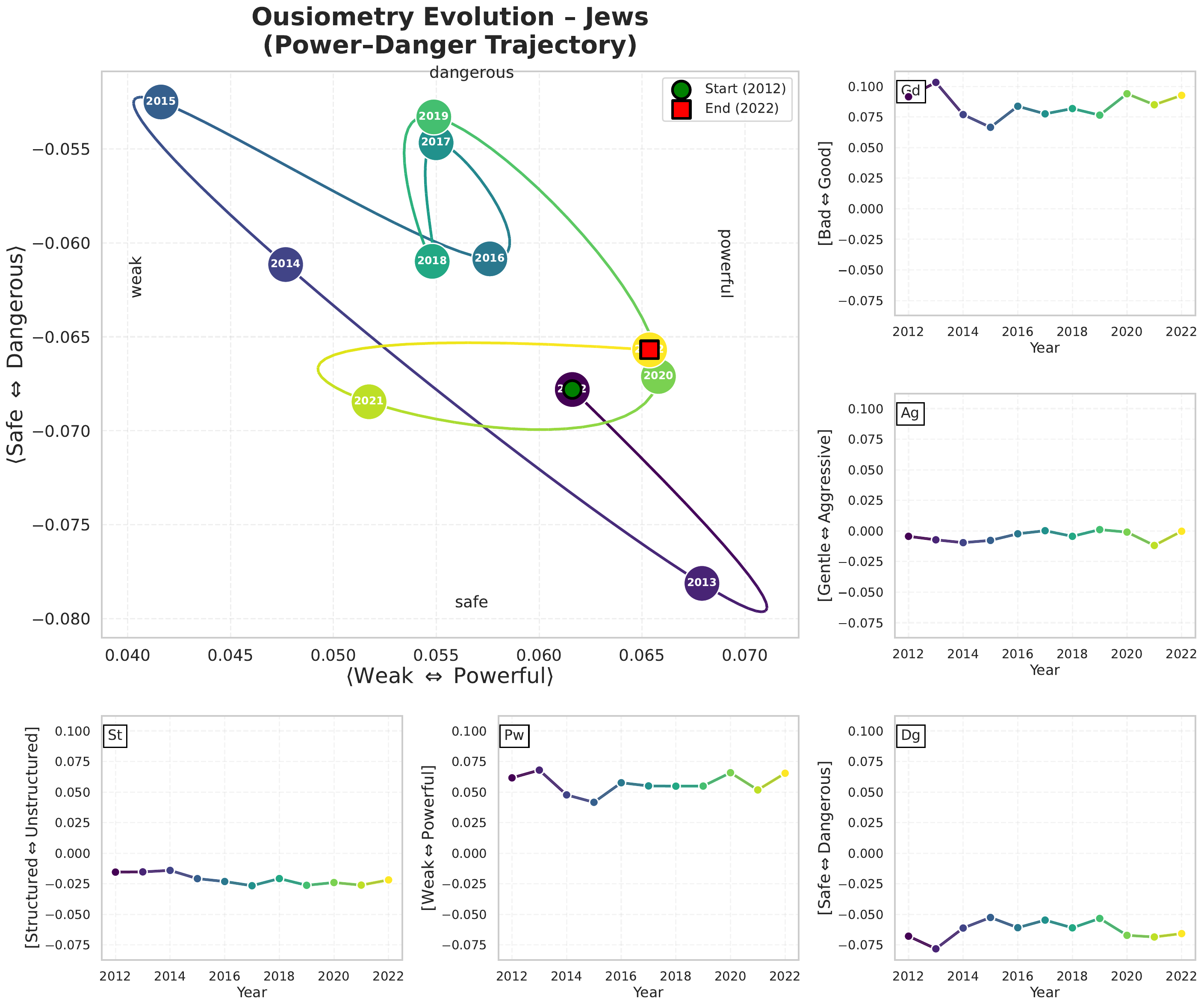}
    \caption{Ousiometrics time series for tweets targeting Jews}
    \label{fig:Ousio_jews}
\end{figure}

\begin{figure}[h]
    \centering
    \includegraphics[width=1\linewidth]{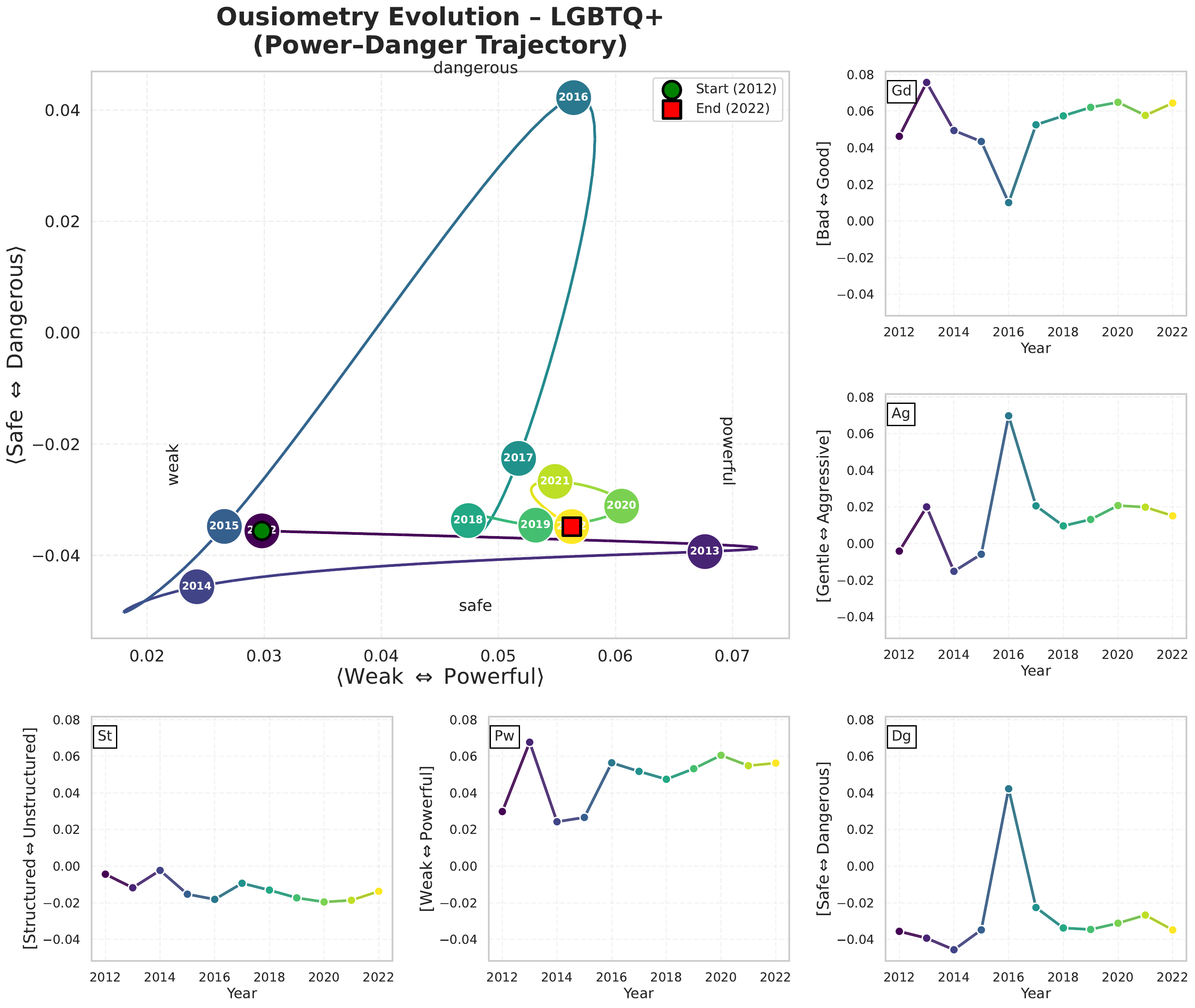}
    \caption{....}
    \label{fig:Ousio_lgbtq}
\end{figure}

\begin{figure}[h]
    \centering
    \includegraphics[width=1\linewidth]{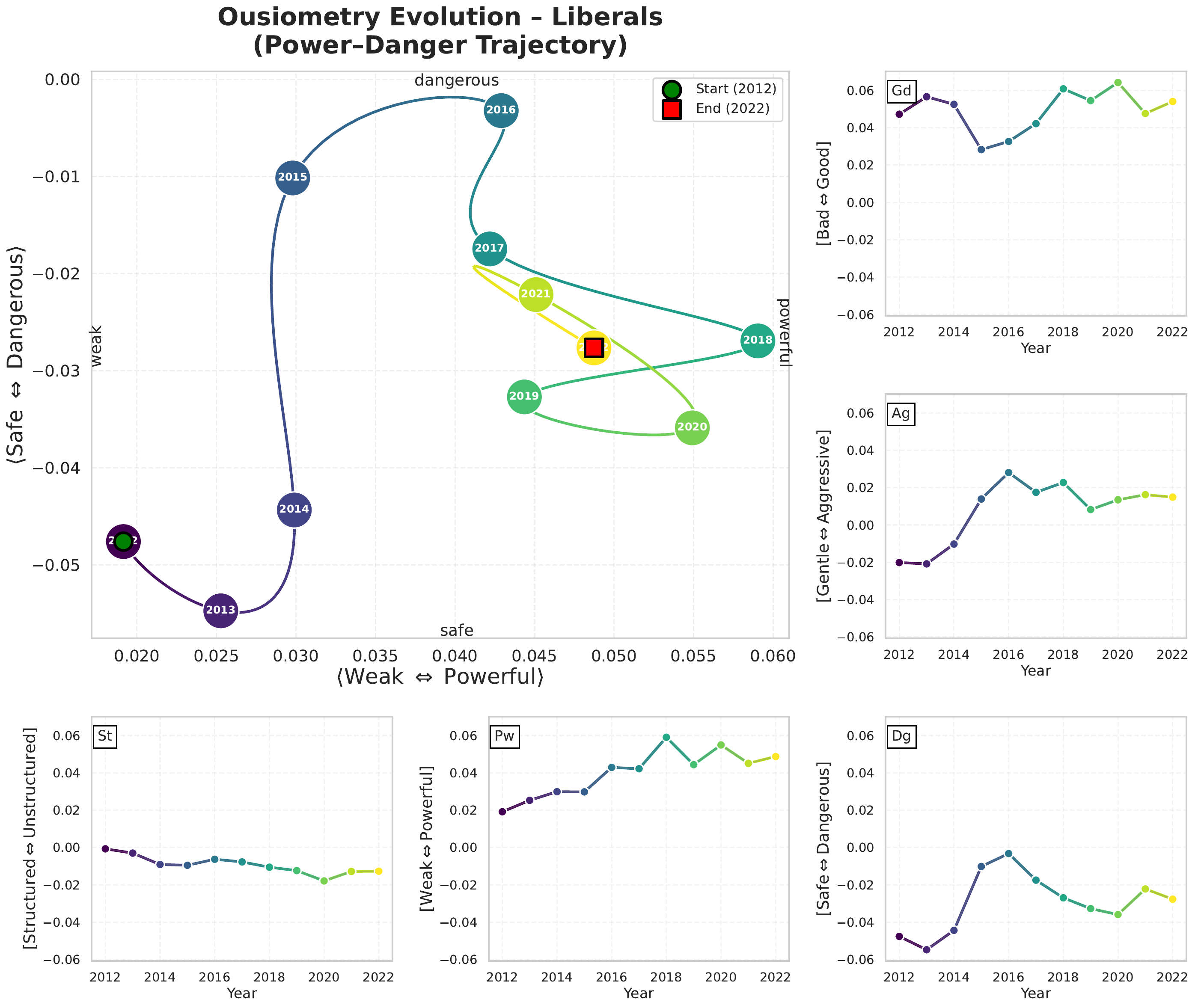}
    \caption{Ousiometrics time series for tweets targeting Liberals}
    \label{fig:Ousio_libs}
\end{figure}

\begin{figure}[h]
    \centering
    \includegraphics[width=1\linewidth]{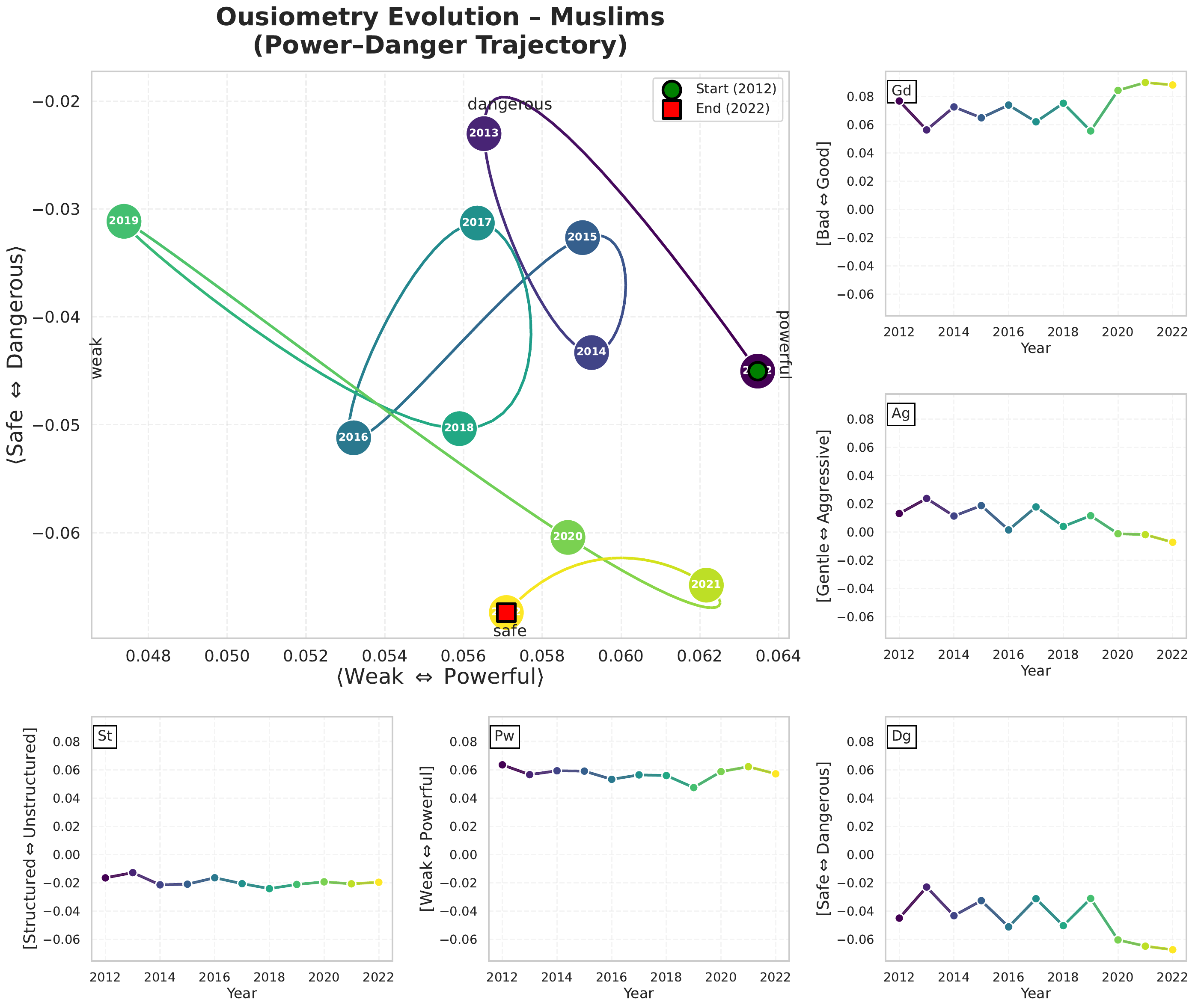}
    \caption{Ousiometrics time series for tweets targeting Muslims}
    \label{fig:Ousio_muslims}
\end{figure}

\begin{figure}[h]
    \centering
    \includegraphics[width=1\linewidth]{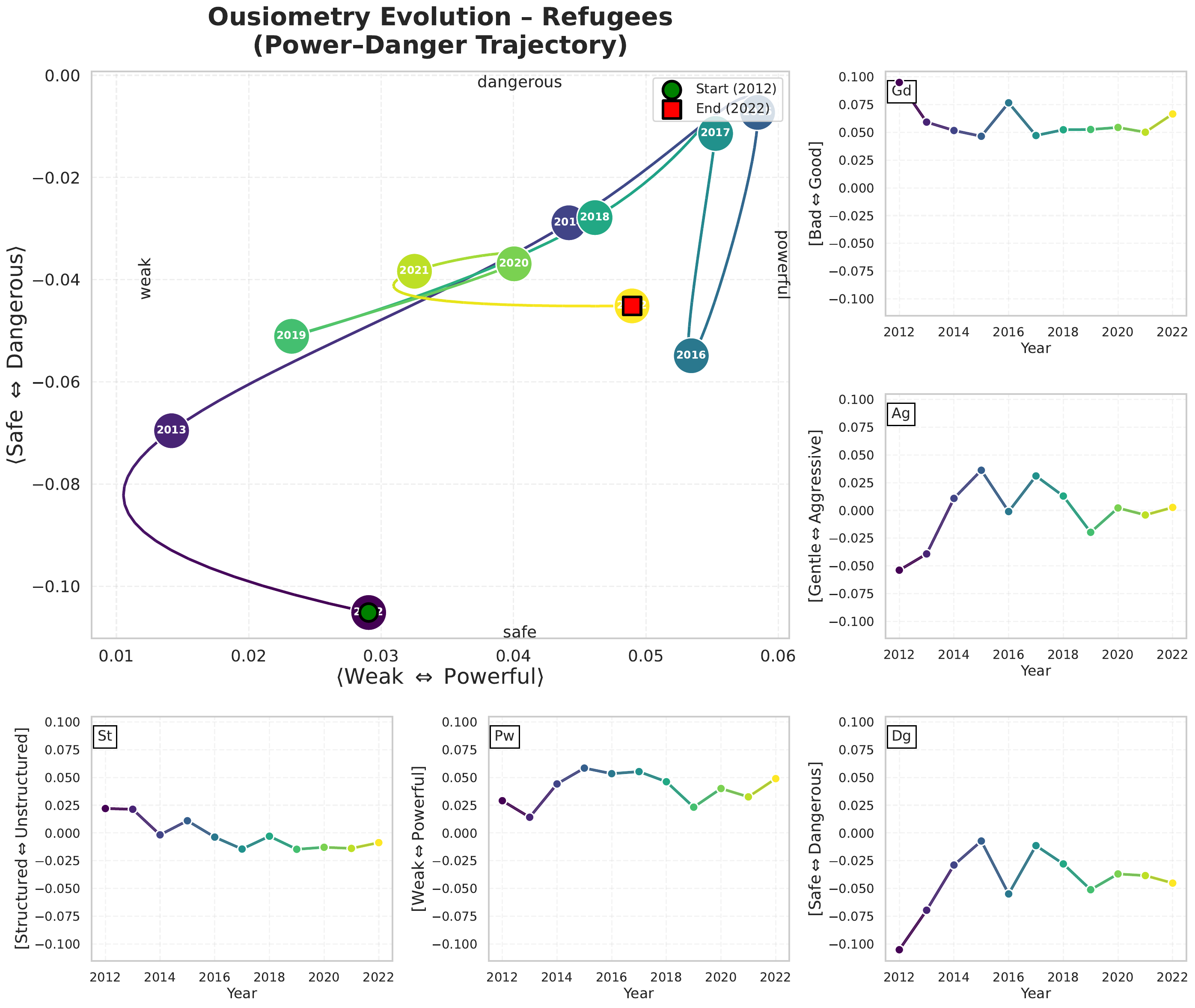}
    \caption{Ousiometrics time series for tweets targeting Refugees}
    \label{fig:Ousio_refugess}
\end{figure}

\subsection{Word Shift Graphs for Targeted Social Groups}
\label{sec:wordshift_appendix}

\begin{figure*}[p]
    \centering

    \begin{minipage}[t]{0.32\textwidth}
        \centering
        \includegraphics[
            width=\linewidth,
            height=0.48\textheight,
            keepaspectratio
        ]{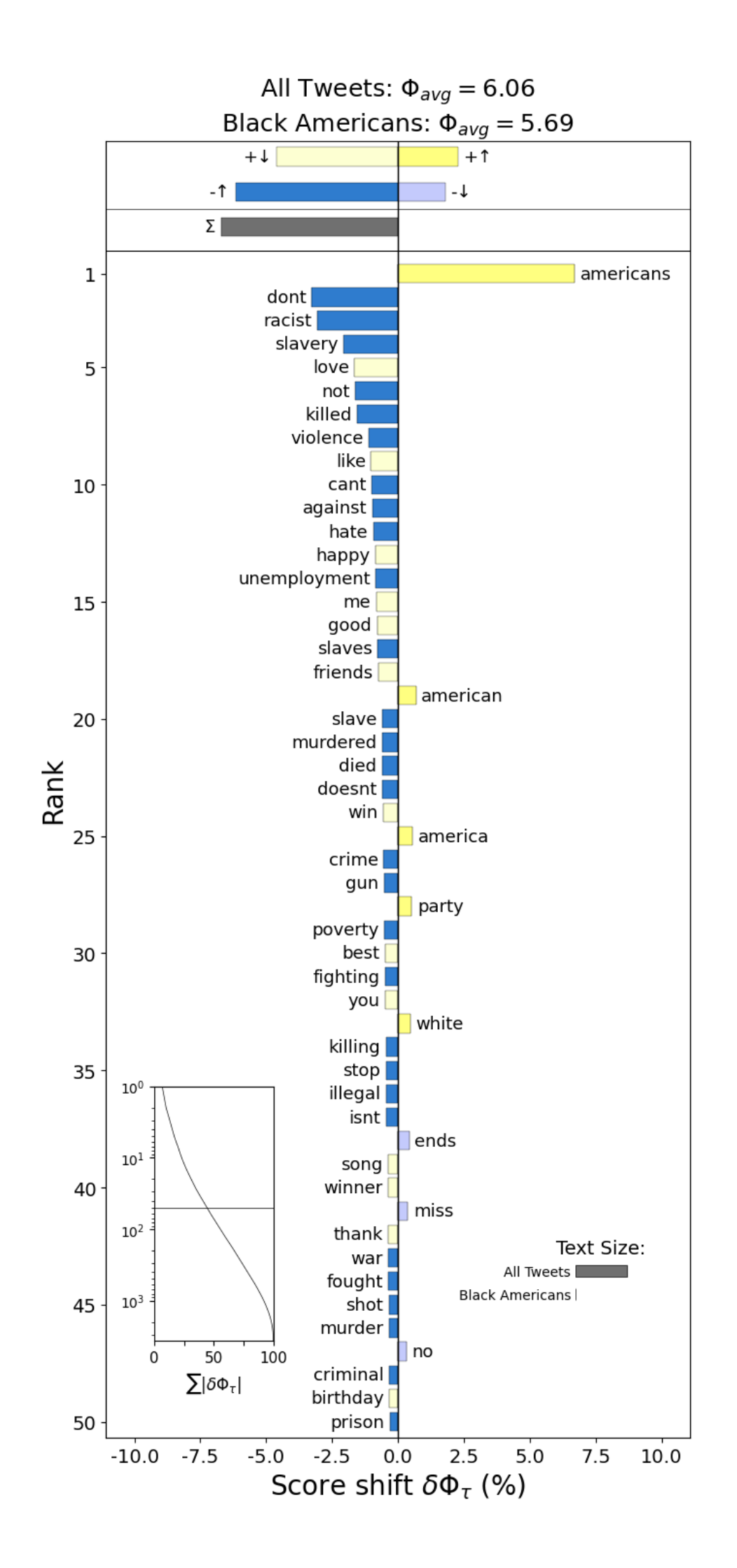}
        \par{\small (a) Black Americans}
    \end{minipage}
    \hfill
    \begin{minipage}[t]{0.32\textwidth}
        \centering
        \includegraphics[
            width=\linewidth,
            height=0.58\textheight,
            keepaspectratio
        ]{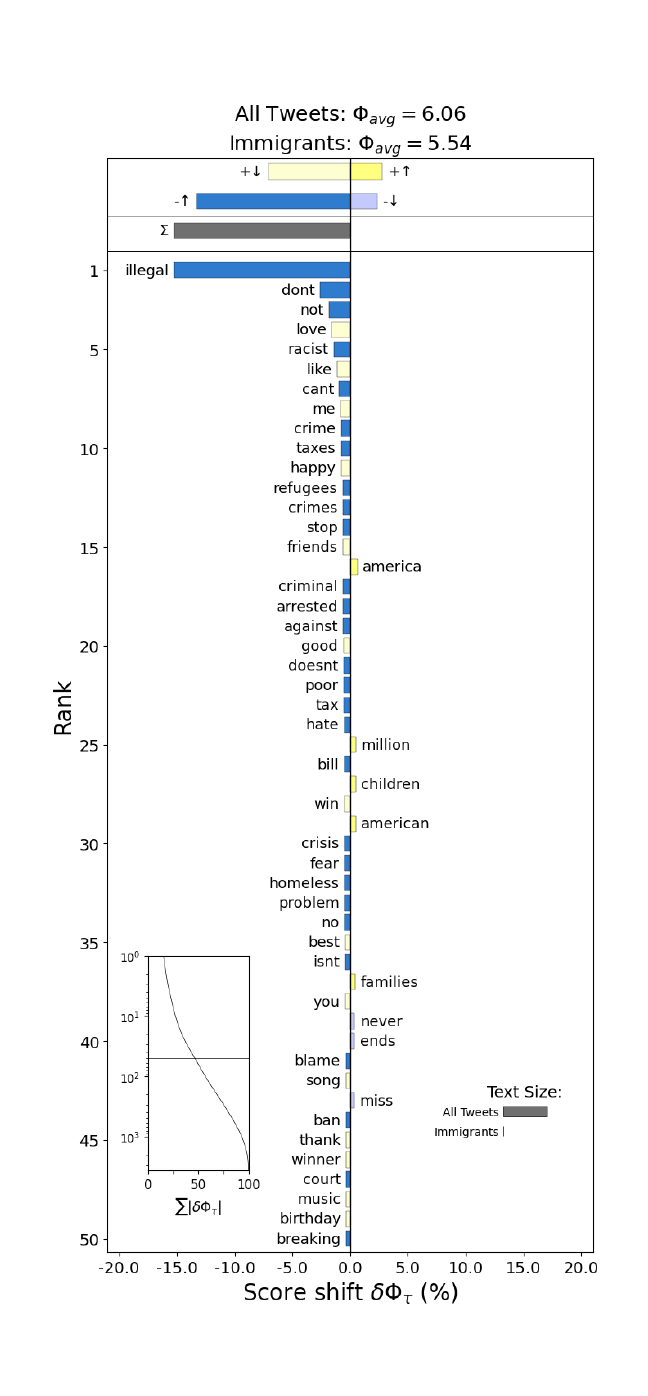}
        \par{\small (b) Immigrants}
    \end{minipage}
    \hfill
    \begin{minipage}[t]{0.32\textwidth}
        \centering
        \includegraphics[
            width=\linewidth,
            height=0.58\textheight,
            keepaspectratio
        ]{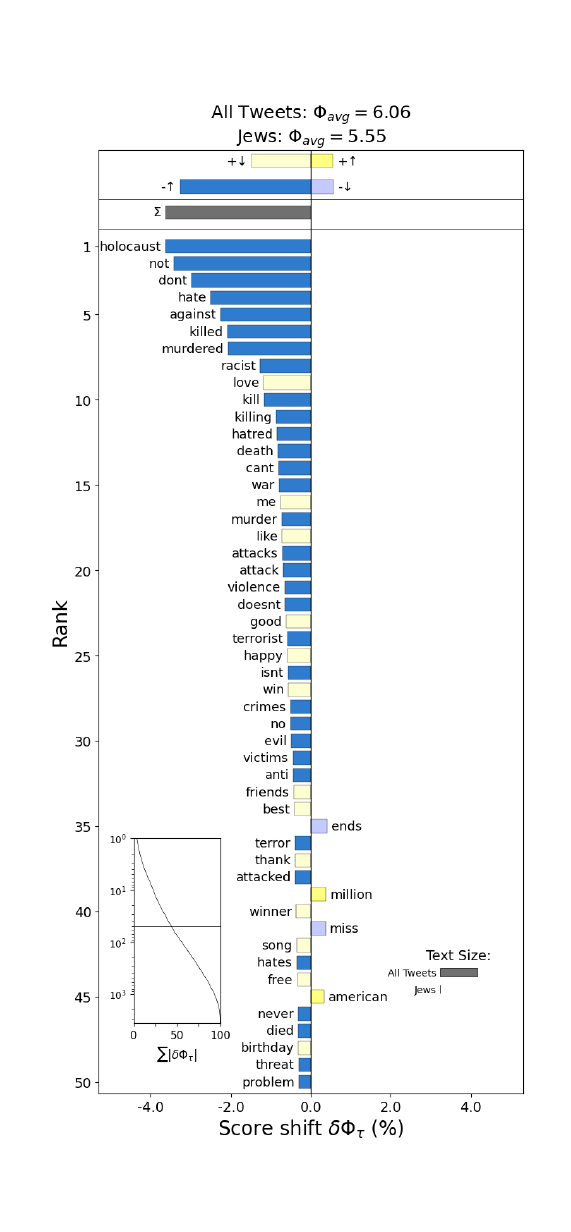}
        \par{\small (c) Jews}
    \end{minipage}

    \vspace{3mm}

    \begin{minipage}[t]{0.32\textwidth}
        \centering
        \includegraphics[
            width=\linewidth,
            height=0.58\textheight,
            keepaspectratio
        ]{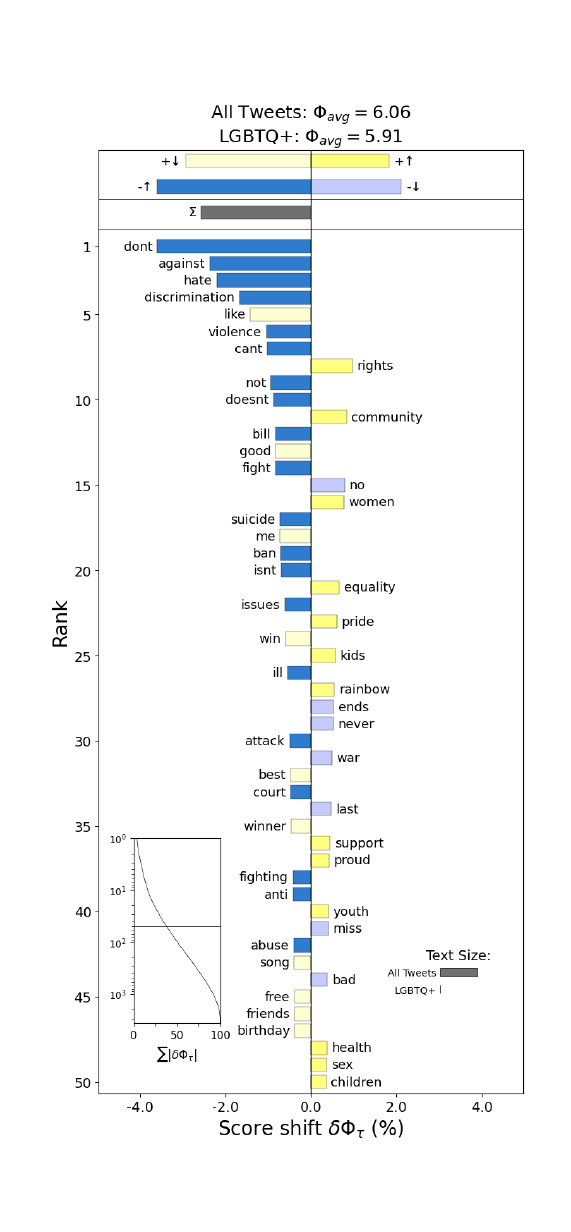}
        \par{\small (d) LGBTQ+}
    \end{minipage}
    \hfill
    \begin{minipage}[t]{0.32\textwidth}
        \centering
        \includegraphics[
            width=\linewidth,
            height=0.58\textheight,
            keepaspectratio
        ]{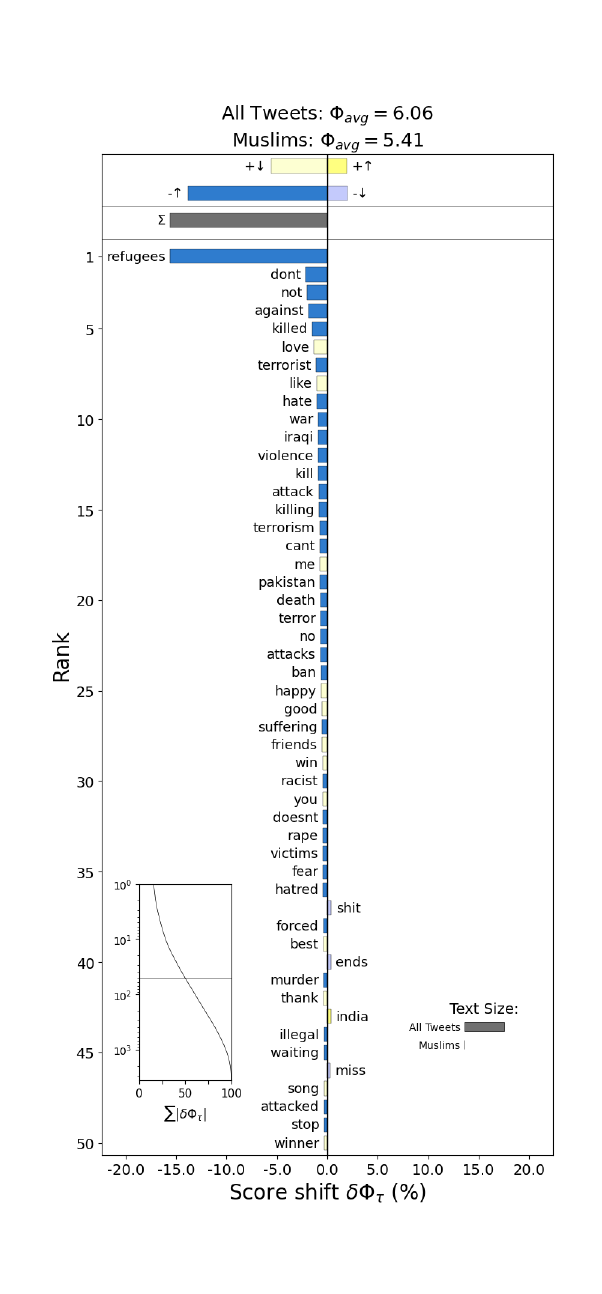}
        \par{\small (e) Muslims}
    \end{minipage}
    \hfill
    \begin{minipage}[t]{0.32\textwidth}
        \centering
        \includegraphics[
            width=\linewidth,
            height=0.58\textheight,
            keepaspectratio
        ]{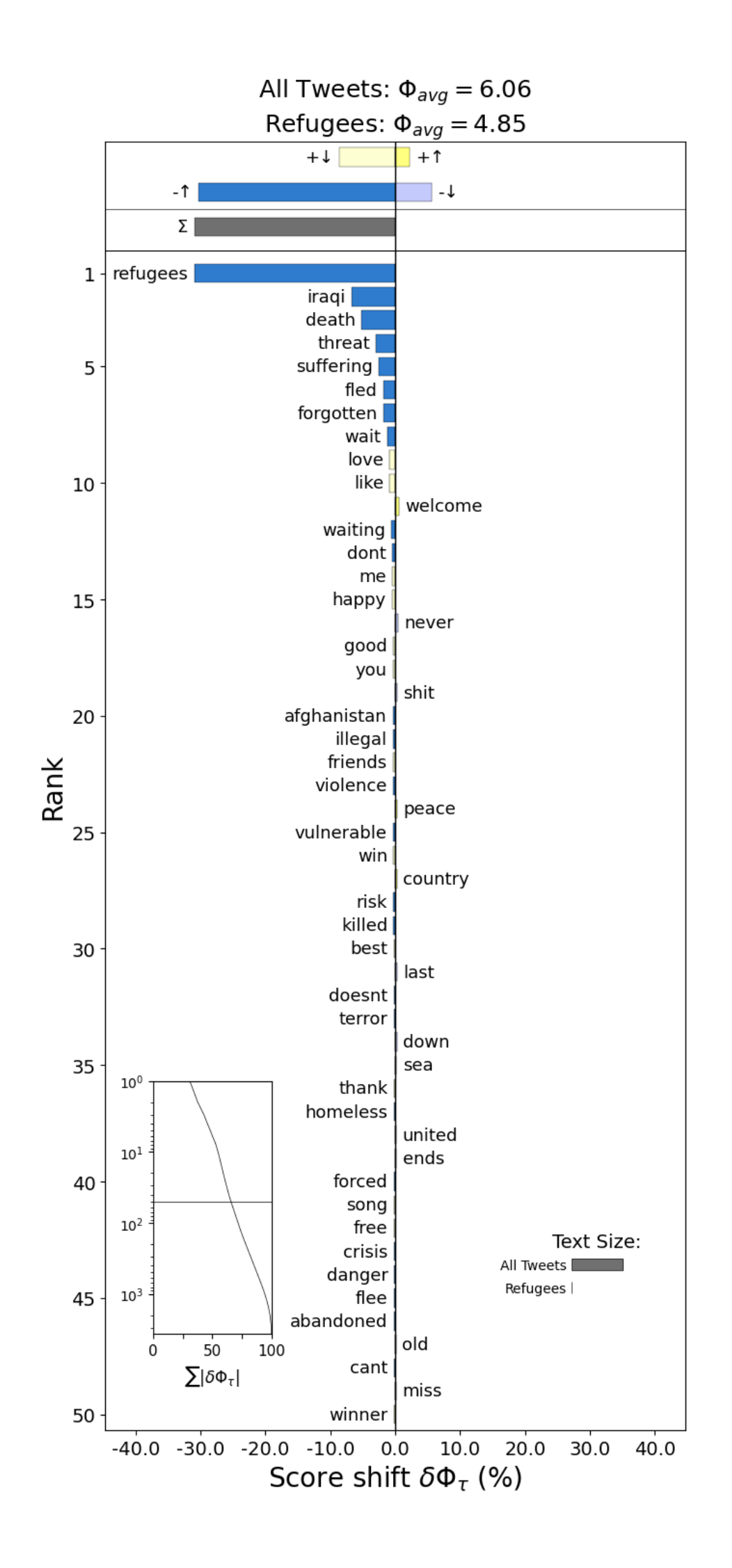}
        \par{\small (f) Refugees}
    \end{minipage}

    \vspace{2mm}

    \caption{\textbf{Word-shift comparisons of social-group-referencing tweets with general Twitter posts (2012--2022).}
    Panels show (a) Black Americans, (b) Immigrants, (c) Jews, (d) LGBTQ+ individuals, (e) Muslims, and (f) Refugees.
    Words are ranked by their contributions to differences in average lexical happiness relative to the random Twitter baseline.}
    \label{fig:wordshift_groups_appendix}
\end{figure*}

Figures~\ref{fig:wordshift_groups_appendix} shows the word shift graphs for all eight social groups. Each figure compares the target-group corpus against the baseline corpus, showing the words contributing most to the change in average happiness score ($h_{avg}$).

\section{Additional Allotaxonometric Comparisons}
\label{app:allotax}

\begin{figure*}[p]
    \centering

    \includegraphics[
        width=0.90\textwidth,
        height=0.35\textheight,
        keepaspectratio
    ]{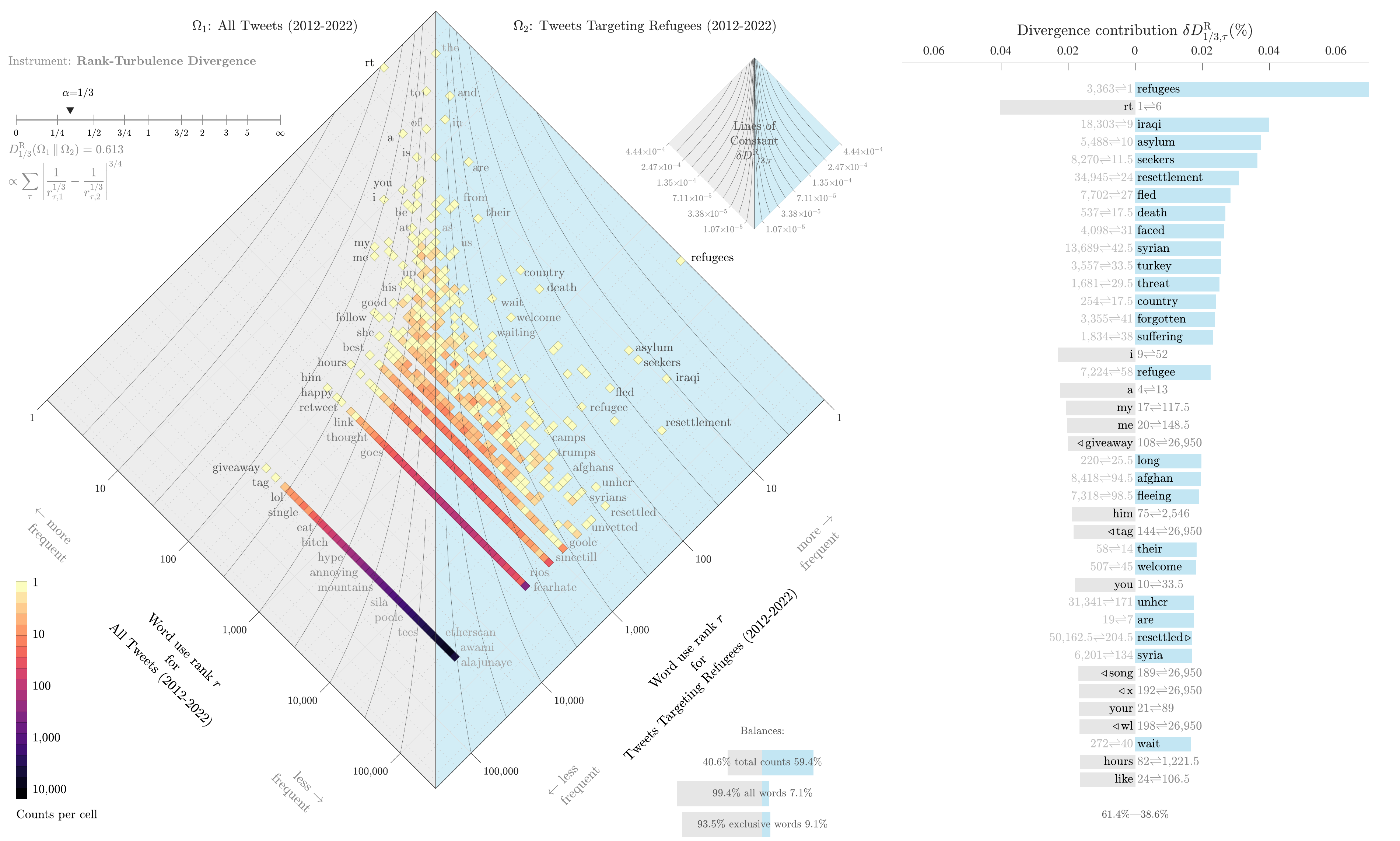}
    \par{\small (a) Refugees}

    \vspace{4mm}

    \includegraphics[
        width=0.90\textwidth,
        height=0.35\textheight,
        keepaspectratio
    ]{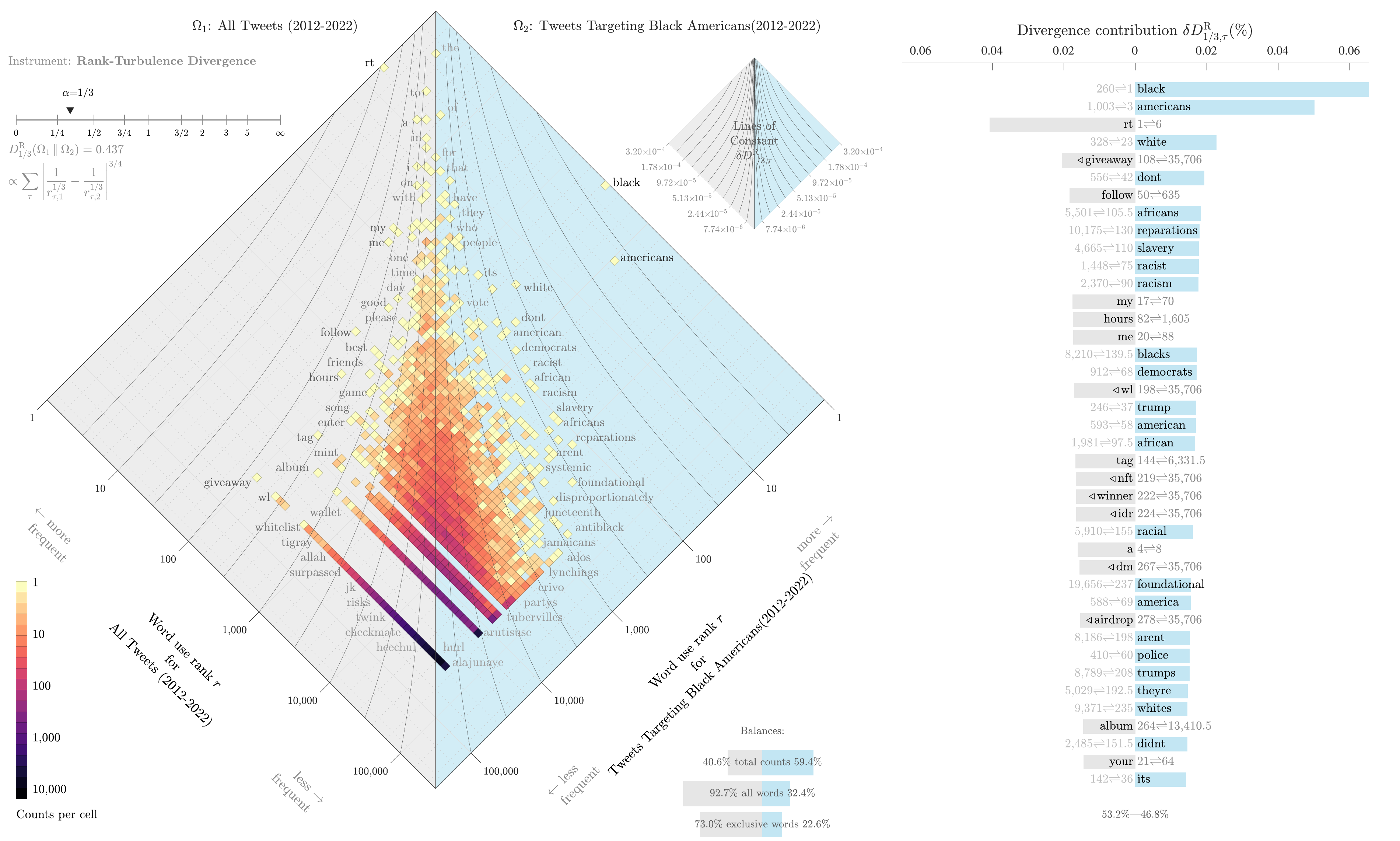}
    \par{\small (b) Black Americans}

\end{figure*}

\clearpage

\begin{figure*}[p]
    \centering

    \includegraphics[
        width=0.90\textwidth,
        height=0.35\textheight,
        keepaspectratio
    ]{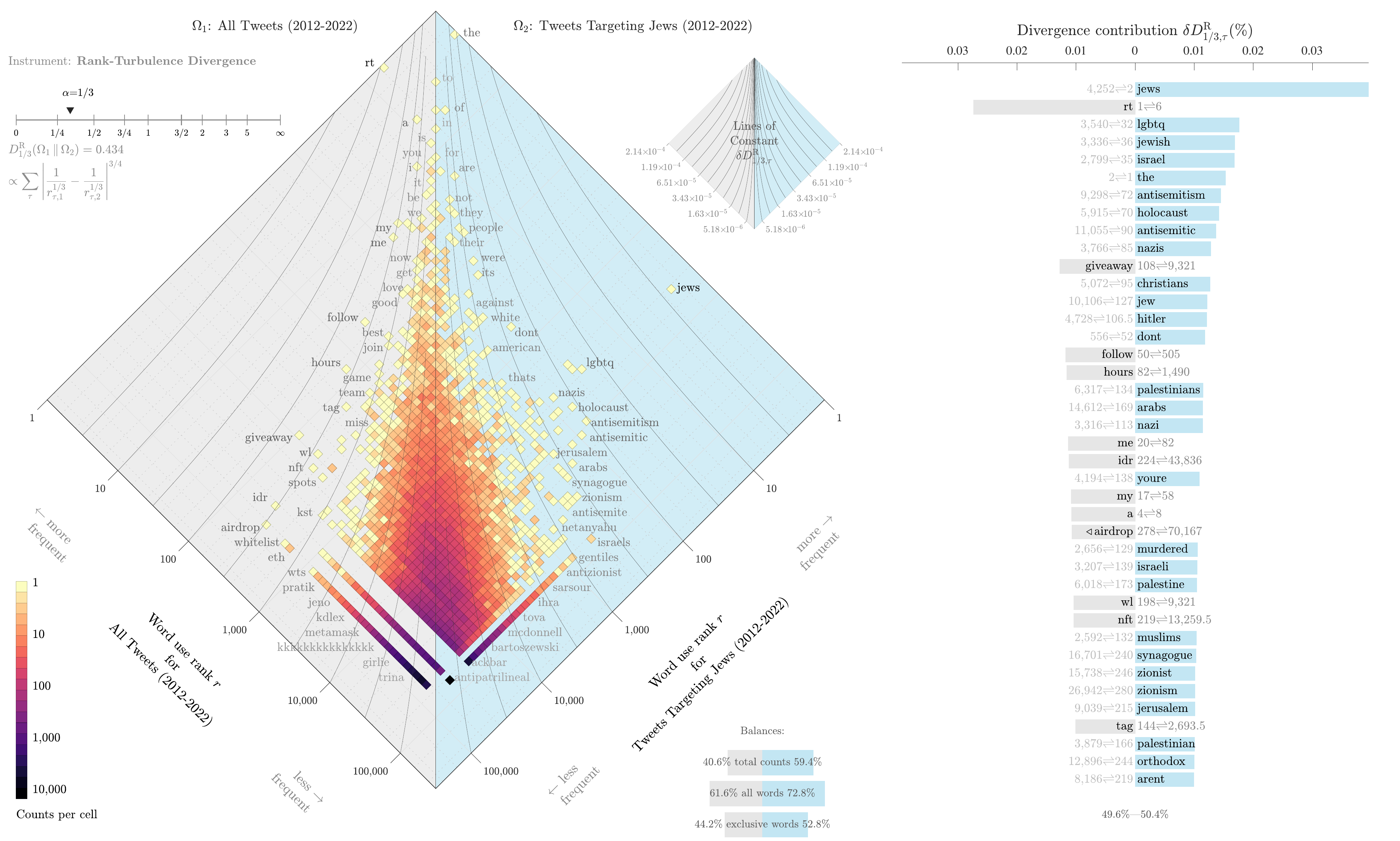}
    \par{\small (c) Jews}

    \vspace{4mm}

    \includegraphics[
        width=0.90\textwidth,
        height=0.35\textheight,
        keepaspectratio
    ]{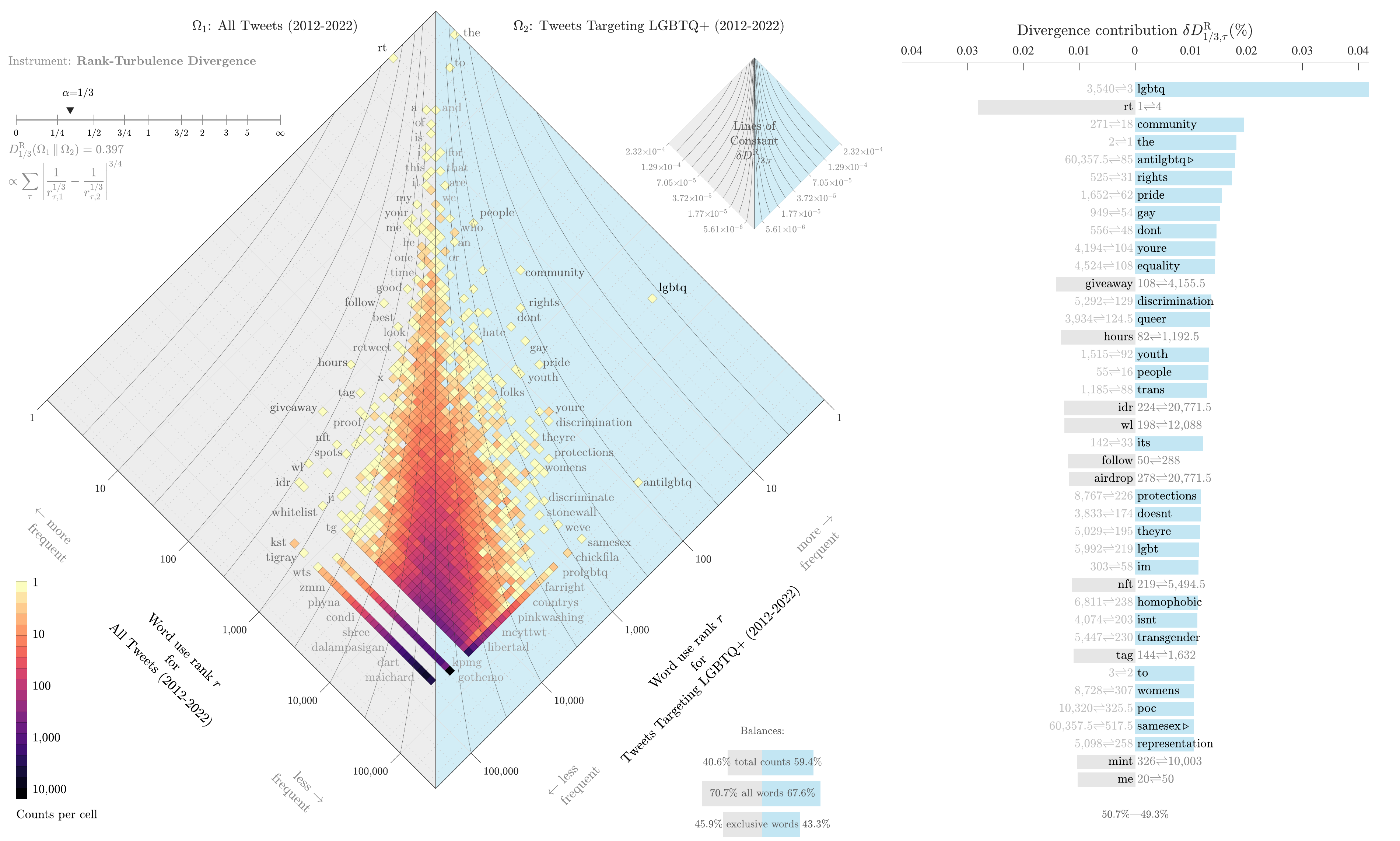}
    \par{\small (d) LGBTQ+}

\end{figure*}

\clearpage

\begin{figure*}[p]
    \centering

    \includegraphics[
        width=0.90\textwidth,
        height=0.35\textheight,
        keepaspectratio
    ]{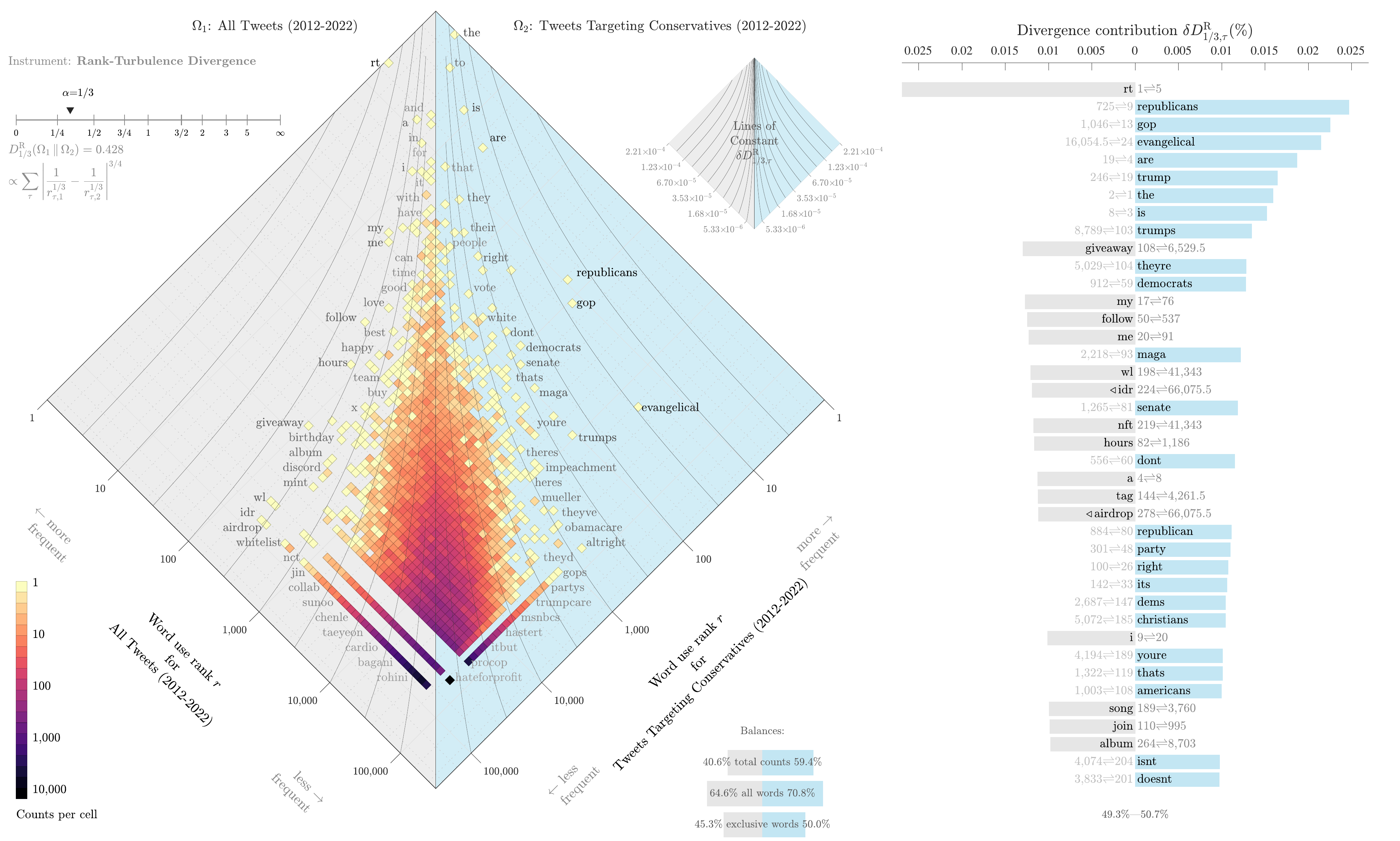}
    \par{\small (e) Conservatives}

    \vspace{4mm}

    \includegraphics[
        width=0.90\textwidth,
        height=0.35\textheight,
        keepaspectratio
    ]{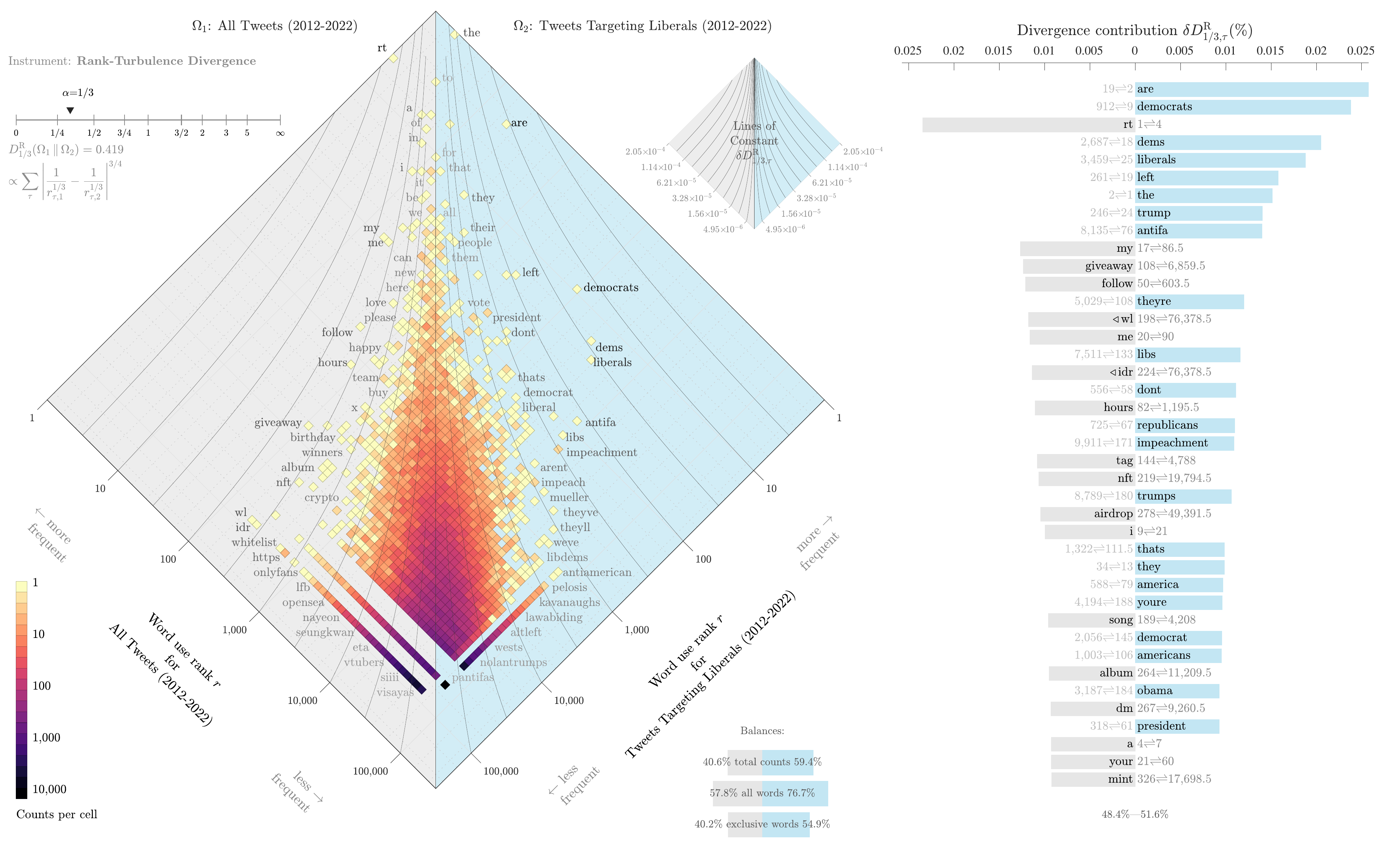}
    \par{\small (f) Liberals}

    \caption{\textbf{Allotaxonometric comparisons
    of general Twitter posts with
    social-group-referencing tweets (2012--2022).}
    Panels show comparisons with
    (a) Refugees ($D^R_{1/3}=0.613$),
    (b) Black Americans ($0.437$),
    (c) Jews ($0.434$),
    (d) LGBTQ+ individuals ($0.397$),
    (e) Conservatives ($0.428$), and
    (f) Liberals ($0.419$).
    Each panel presents a rank-rank histogram
    and the leading word contributions to
    rank-turbulence divergence
    ($\alpha=1/3$).
    These plots illustrate differences in
    unigram frequency rankings between
    the general Twitter baseline and
    group-referencing posts.}

    \label{fig:allotax_appendix}
\end{figure*}

\end{document}